\documentclass[11pt,a4paper]{article}
\usepackage[T1]{fontenc}
\usepackage[utf8]{inputenc}
\usepackage{lmodern}
\usepackage[margin=2.7cm]{geometry}
\usepackage{amsmath,amssymb,amsthm}
\usepackage{xcolor}
\usepackage[colorlinks=true,allcolors=blue!45!black]{hyperref}
\hypersetup{pdftitle={The maximum of the I3322 Bell inequality up to local dimension eleven is 1/4},
            pdfauthor={Maurizio Falconi}}

\newtheorem{theorem}{Theorem}
\newtheorem{corollary}[theorem]{Corollary}
\newtheorem{proposition}[theorem]{Proposition}
\newtheorem{lemma}[theorem]{Lemma}
\newtheorem*{reductionlemma}{Reduction lemma}   
\newtheorem*{maintheorem}{Main theorem}

\newcommand{\Ibell}{I_{3322}}
\newcommand{\ket}[1]{|#1\rangle}
\newcommand{\bra}[1]{\langle #1|}
\newcommand{\mean}[1]{\langle #1\rangle}
\newcommand{\one}{\mathbf{1}}
\newcommand{\HA}{\mathcal{H}_A}
\newcommand{\HB}{\mathcal{H}_B}
\newcommand{\rows}{\mathcal{L}}
\newcommand{\file}[1]{\texttt{#1}}

\title{The maximum of the $\Ibell$ Bell inequality\\ up to local dimension eleven is $1/4$}
\author{Maurizio Falconi\thanks{Independent researcher, Parma, Italy. \texttt{maurizio.falconi47@gmail.com}}}
\date{December 2026}

\begin{document}
\maketitle

\begin{abstract}
The $\Ibell$ inequality is the simplest bipartite Bell inequality after CHSH, and its
maximal quantum value is not attained in finite dimension. Let $\beta_k$ be its maximum when
both local dimensions are at most $k$. Pauwels proved $\beta_2=1/4$ and left $k\ge 3$ open.
We prove that $\beta_k=1/4$ for $2\le k\le11$ and $\beta_k>1/4$ for $k\ge12$, as numerical
results of P\'al and V\'ertesi suggested. So a value above $1/4$ certifies Schmidt number at
least twelve, and twelve is the best possible. More generally, if the first two measurements of
one party are projective and have at most four two-dimensional Jordan blocks, then
$\Ibell\le1/4$ in any finite dimension, for every state and for all other measurements; with
five blocks this holds if the first two measurements of both parties are projective and no
Jordan angle of the other party is larger than all those of this one. The proof uses a matrix
weight that depends on the third observable of one party through the solution of a linear matrix
equation. It leaves inequalities in two real parameters, one for each party, which follow from a
certificate that two independent programs check in integer arithmetic. For qutrits there is a
simpler proof, also with a certificate, and the strategies with value $1/4$ are exactly the known
one-parameter family on a maximally entangled pair of qubits. By another exact certificate, open chains with at most
eleven Schmidt coefficients have value at most $1/4-10^{-4}$. For projective first two
measurements, $\Ibell\le1/4$ also holds in any finite dimension when $\|A_1-A_2\|\le0.6196$ or
$\|B_1-B_2\|\le0.6196$ in operator norm (in the two-qubit strategy these norms are $1/2$), when
$\|A_1-A_2\|$ and $\|B_1-B_2\|$ are at most $0.855$, and when no Jordan angle of one party is
between $24.6^\circ$ and $32^\circ$. The last two conditions are nearly sharp.
\end{abstract}

\section{Introduction}

The $\Ibell$ inequality \cite{Froissart,CollinsGisin} has three two-outcome measurements per
party and is, after the CHSH inequality, the simplest bipartite Bell inequality. In the
normalisation where the local bound is $0$, two qubits reach the value $1/4$
\cite{CollinsGisin}. P\'al and V\'ertesi \cite{PV10} found numerically strategies with
larger values, but only in local dimension twelve or more, with values that converge to
$I^*\approx 0.2508754$ as the dimension grows. They conjectured that this construction is
optimal, so that $I^*$ is the supremum over finite-dimensional strategies and no such
strategy attains it. Pauwels
\cite{Pauwels} proved both statements in 2026; Coladangelo \cite{Coladangelo}, Douglas
\cite{Douglas} and Mghirbi \cite[Theorem~8.4]{Mghirbi} proved independently that no
finite-dimensional strategy attains the value and that an infinite-dimensional one does.
A further proof is in Ref.~\cite{KrohnGrimberghe}, which also characterises $I^*$ exactly. The same
two facts are announced by Connor \cite{Connor}, whose manuscript, dated 1~August 2026, we have not
seen.

These results treat all dimensions together. Here we look at one dimension at a time. Let
$\beta_k$ be the maximum of $\Ibell$ over strategies whose local dimensions are both at most
$k$. It is known that $\beta_k<I^*$ for every $k$ \cite{Pauwels,Coladangelo,Douglas,Mghirbi} and that
$\beta_2=1/4$ \cite[Proposition~1]{Pauwels}. In the words of Ref.~\cite{Pauwels}: ``Exact
thresholds for $k\ge 3$, and their asymptotic approach to $I^*_{3322}$, remain open.''
On the second point, Ref.~\cite[Theorem~6]{Douglas} shows that $I^*-\beta_k$ decays exponentially
in $k$. Numerically the case $k=3$ has been clear for some time. The searches of
Refs.~\cite{PV08,PV09} found nothing above $1/4$ in local dimension up to six with complex
matrices and up to eight with real ones, and that of
Ref.~\cite{PV10} found values above $1/4$ only from dimension $12\times12$ on.
Navascu\'es and V\'ertesi \cite{NV15}, with their hierarchy of semidefinite relaxations for
dimension-bounded correlations, obtained $0.25$ for $\mathbb{C}^3\otimes\mathbb{C}^3$ to seven
significant digits, and later work with relaxations of the same type agrees with this
\cite{NFAV,TRR}; for $\mathbb{C}^4\otimes\mathbb{C}^4$ the upper bound of Ref.~\cite{TRR} is
$0.25088$, as without a limit on the dimension. Moroder \emph{et al.}
\cite{Moroder} found, again by semidefinite programming, that a value above $1/4$ requires
negativity above $1/2$. These are floating-point computations, so the upper bounds they give
are numerical evidence. The value $1/4$ for qutrits is also stated, without proof, in the
repository that accompanies Ref.~\cite{Douglas}. A proved bound for a restricted class of strategies in all dimensions
is due to Vidick and Wehner \cite{VW11}: with a maximally entangled state of any dimension the
value is at most $1/4$.

In this note we prove that the threshold seen in the numerical searches is the exact one.

\begin{maintheorem}
$\beta_k=1/4$ for $2\le k\le11$, and $\beta_k>1/4$ for $k\ge12$.
\end{maintheorem}

What is new is the upper bound for $3\le k\le11$ (Theorem~\ref{thm:dimeleven}). The lower bound is the
standard two-qubit strategy, and strategies in dimension twelve with a value above $1/4$ are given in
Ref.~\cite{MghirbiBounds} and in Theorem~\ref{thm:chains}(b) below.

We begin with $k=3$ (Theorem~\ref{thm:beta3}), where the proof is simpler and gives more than the bound.
There we write the Bell operator in the variables
used in Refs.~\cite{Pauwels,Coladangelo}, decompose each local space with Jordan's lemma and
bound the two terms that contain the third measurements by Cauchy--Schwarz. The result is a
bound by the largest entry of a finite table that depends on the Jordan angles and on one
free multiplier for each two-dimensional Jordan block (Proposition~\ref{prop:bound}). This
is a finite version of the scalar certificate of Coladangelo
\cite[Theorem~7.1]{Coladangelo} and is close to the spectral-weight bound of Pauwels
\cite[Lemma~2]{Pauwels}. What we add is the observation that in $\mathbb{C}^3$ there is at
most one two-dimensional block per party, and the proof that with one block per party the
multipliers can be chosen so that every entry of the table is at most $5/4$
(Lemma~\ref{lem:D}), that is, $\Ibell\le1/4$. For chain strategies whose labels (see Section~\ref{sec:chains}) are all
equal, the bound $1/4$ was noted in Ref.~\cite[Sec.~II\,B]{Pauwels}. Lemma~\ref{lem:D} is an
inequality in two real parameters. It is tight at one point, so interval arithmetic alone
cannot prove it; near that point two of its cases are settled by a closed formula
(Lemma~\ref{lem:V}), which is, up to a factor of two, the inequality that settles the main
case of the two-qubit proof of Ref.~\cite[Appendix~A]{Pauwels}, and all the rest by a
certificate checked in exact rational arithmetic (Section~\ref{sec:cert}).

The hypothesis actually used is that the first two measurements of each party are
projective and have a single Jordan angle. This gives
Theorem~\ref{thm:single} for arbitrary finite dimension and, by compression to the supports
of the reduced states, the statement about Schmidt numbers
(Corollary~\ref{cor:schmidt}). With two different angles for one party, which is possible from
local dimension four on, the table cannot in general be brought to at most $5/4$; we give an explicit
example in Section~\ref{sec:discussion}.

The estimate does extend to any number of Jordan angles if the angles are small enough
(Section~\ref{sec:gap}). Let $A_1,A_2,B_1,B_2$ be projectors on spaces of any finite
dimension. If $\|B_1-B_2\|\le\sin\vartheta_0$ in operator norm, where
$\sin\vartheta_0=(5/4-\sqrt3/2)^{1/2}\approx0.6197$, then $\Ibell\le1/4$ for all
$A_1,A_2,A_3,B_3$ and all states, and the same holds with the parties exchanged
(Theorem~\ref{thm:gap}); two weaker conditions on both parties are also sufficient. Hence
every strategy with projective $A_1,A_2,B_1,B_2$ and value above $1/4$ has
$\|A_1-A_2\|>\sin\vartheta_0$ and $\|B_1-B_2\|>\sin\vartheta_0$
(Corollary~\ref{cor:gap}), whereas the two-qubit strategy has
$\|A_1-A_2\|=\|B_1-B_2\|=1/2$. The proof is by hand and uses no certificate. The multipliers
are given by explicit functions of the label, that is, of the eigenvalue of $A_1+A_2-\one$ or of
$B_1+B_2-\one$. They have the form of the scalar certificate of
Ref.~\cite[Theorem~7.1]{Coladangelo}, but have to work only against labels of the other
party that stay away from $0$. For chains, Ref.~\cite[Sec.~II\,B]{Pauwels} notes that a
value above $1/4$ requires the labels to vary along the chain; Corollary~\ref{cor:gap} says,
for arbitrary strategies, how far from $\pm1$ the labels of each party have to reach.

Section~\ref{sec:labels} gives two more conditions of this kind, with constants that are close to the
best ones. If $A_1,A_2,B_1,B_2$ are projectors, then $\Ibell\le1/4$ if all eigenvalues of
$A_1+A_2-\one$ and of $B_1+B_2-\one$ have absolute value at least $0.518$, and also if one of these two
operators has no eigenvalue of absolute value between $0.849$ and $0.909$ (Theorem~\ref{thm:labels}).
So in every such strategy with a larger value each party has a block whose angle is close to $\pi/6$, the
angle of the two-qubit strategy. For each of the two conditions there is a strategy with value above
$1/4$ that violates it by less than $0.002$ (Proposition~\ref{prop:sharp}).

Section~\ref{sec:fivepairs} contains the proof of the main theorem. We prove that $\Ibell\le1/4$ in any
finite dimension and for every state if the first two measurements of one party are projective and
Jordan's lemma gives at most four two-dimensional blocks for them, with no condition on the other
party. The same holds with five blocks if the first two measurements of both parties are projective and
no Jordan angle of the other party is larger than all those of this one (Theorem~\ref{thm:fivepairs}).
In local dimension at most eleven each party has at most five blocks, and the largest of all the angles
belongs to one of the parties, so $\beta_k=1/4$ for $k\le11$. As for $k=3$, the bound holds for states and
not only for spaces: $\Ibell\le1/4$ for every state of Schmidt number at most eleven
(Theorem~\ref{thm:dimeleven}). By the strategy in dimension twelve of Theorem~\ref{thm:chains}(b) the
numbers four, five and eleven cannot be increased, and the condition on the angles cannot be omitted.

The main tool is a second estimate, which applies the
Cauchy--Schwarz inequality only to the term that contains the third measurement of one party,
and keeps the third observable of the other party as an operator. In place of one multiplier for
each block it has a matrix, which can have elements between different blocks. Without them
the estimate is not always sufficient (Proposition~\ref{prop:diagonal}). The matrix is an explicit
function of the observable that is kept, by means of the solution $\Xi$ of a linear equation
$\Xi=a+V\,\Xi\,V^\dagger$, where $a\ge0$ is diagonal and the contraction $V$ is a part of this observable, multiplied by
weights. With this choice the observable drops out of the conditions. What remains are inequalities that contain one parameter of each
party, and the number of blocks enters only through the sum of one number for each block. These
inequalities follow from a certificate that two independent programs check in integer arithmetic, with all roundings
on the safe side. The principle of the
second estimate is known: it is the easy half of a duality proved in Ref.~\cite{YangQian}.

Two further results concern the value $1/4$ itself. First, the cases of equality in the
argument for $k=3$ give all strategies of qutrits with value $1/4$ (Theorem~\ref{thm:optimal}): the
state is a maximally entangled state of two qubits, the first two measurements of each party
are those of the standard strategy on its support, and the third measurements contain an
angle on which the correlations depend. This one-parameter family is known. It was found in
Ref.~\cite{Goh} for the correlation part of $\Ibell$, that is, for $\Ibell$ without its
one-party terms, and Ref.~\cite{Kaniewski} showed that in any dimension the maximisers of
the correlation part are built from it; see also Ref.~\cite{GigenaKaniewski}. What
Theorem~\ref{thm:optimal} adds is that $\Ibell$ itself has no other maximisers among the
strategies of qutrits (Section~\ref{sec:optimal}). Second, and as a complement, we look at
the strategies of Ref.~\cite{PV10}. They are chains: the state has $n$ Schmidt coefficients,
coupled in a line by the two-dimensional Jordan blocks of the two parties.
Ref.~\cite{PV10} reports that its family of chains that is better in low dimension exceeds
$0.25$ only for $n\ge12$. We give a strategy with rational projectors on
$\mathbb{C}^{12}\otimes\mathbb{C}^{12}$ whose value is larger than $1/4+6\times10^{-5}$, and
we prove that every open chain with at most eleven Schmidt coefficients has value at most
$1/4-10^{-4}$, whatever its parameters and its ends (Theorem~\ref{thm:chains}). The strategy
gives the second part of the main theorem. The bound for open chains is not needed for the first
part; what it adds is the margin $10^{-4}$. Its proof uses another certificate, also
checked in exact arithmetic (Section~\ref{sec:chains}). It does not cover the chains that
close into a cycle, to which the standard two-qubit strategy belongs.

\section{Setting and results}\label{sec:results}

A \emph{strategy} consists of finite-dimensional Hilbert spaces $\HA$ and $\HB$, a density
operator $\rho$ on $\HA\otimes\HB$, and operators $0\le A_x\le\one$ on $\HA$ and
$0\le B_y\le\one$ on $\HB$, for $x,y\in\{1,2,3\}$. Here $A_x$ is the POVM element of one
outcome of the measurement $x$ of Alice, the other being $\one-A_x$, and likewise for Bob.
With $\mean{A_xB_y}=\operatorname{tr}[\rho\,(A_x\otimes B_y)]$,
$\mean{A_x}=\operatorname{tr}[\rho\,(A_x\otimes\one)]$ and
$\mean{B_y}=\operatorname{tr}[\rho\,(\one\otimes B_y)]$, the value of the strategy is
\begin{equation}\label{eq:I}
\begin{aligned}
 \Ibell ={}& -\mean{A_2}-\mean{B_1}-2\mean{B_2}
            +\mean{A_1B_1}+\mean{A_1B_2}+\mean{A_2B_1}+\mean{A_2B_2}\\
          & -\mean{A_1B_3}+\mean{A_2B_3}-\mean{A_3B_1}+\mean{A_3B_2}.
\end{aligned}
\end{equation}
This is the form of Ref.~\cite[Eq.~(1)]{Pauwels}; it is equivalent to the form of Collins
and Gisin \cite{CollinsGisin} under a relabelling of the measurements. Local models satisfy
$\Ibell\le0$. For $k\ge2$ let $\beta_k$ be the maximum of $\Ibell$ over all strategies with
$\dim\HA\le k$ and $\dim\HB\le k$; the maximum exists by compactness.

\begin{theorem}\label{thm:beta3}
$\beta_3=1/4$. In particular $\beta_3=\beta_2$.
\end{theorem}

To state the extension, let $A_1,A_2$ be projectors on a finite-dimensional space and put
$Z_A=A_1+A_2-\one$. The eigenvalues of $Z_A$ lie in $[-1,1]$, and those different from $0$
and $\pm1$ come in pairs $\pm\cos\theta$, where the $\theta\in(0,\pi/2)$ are the angles of
the two-dimensional blocks in Jordan's lemma \cite{Jordan} (see Lemma~\ref{lem:basis}). We
say that the pair $(A_1,A_2)$ has a \emph{single Jordan angle} if the spectrum of $Z_A$ is
contained in $\{0,\pm1,\pm a\}$ for some $a\in[0,1]$. On a space of dimension at most three
every pair of projectors has a single Jordan angle, because only one two-dimensional block
fits.

\begin{theorem}\label{thm:single}
Consider a strategy in arbitrary finite dimensions in which $A_1,A_2,B_1,B_2$ are
projectors, while $A_3$, $B_3$ and the state are arbitrary. If each of the pairs
$(A_1,A_2)$ and $(B_1,B_2)$ has a single Jordan angle, then $\Ibell\le1/4$.
\end{theorem}

\begin{corollary}\label{cor:schmidt}
Let $\rho$ be a state of Schmidt number \cite{TerhalHorodecki} at most three on
$\HA\otimes\HB$, with $\HA$ and $\HB$ of arbitrary finite dimension. Then $\Ibell\le1/4$
for all choices of the six measurements. Consequently a value $\Ibell>1/4$ certifies that
the state has Schmidt number at least four, and in particular that both local dimensions
are at least four.
\end{corollary}

Bell inequalities whose maximal value depends on the dimension are dimension witnesses
\cite{Brunner}. In this language Ref.~\cite{Pauwels} shows that a value above $1/4$ excludes
qubits, and Corollary~\ref{cor:schmidt} shows that it excludes qutrits as well, for the
Schmidt number and not only for the dimension of the local spaces. In Section~\ref{sec:fivepairs}
the number four becomes twelve: $\beta_k=1/4$ for $k\le11$, and a value above $1/4$ certifies
Schmidt number at least twelve (Theorem~\ref{thm:dimeleven}). This is the best possible, because in dimension twelve
Ref.~\cite{MghirbiBounds} gives a rational strategy of value larger than $1/4+6.4\times10^{-5}$, and
Theorem~\ref{thm:chains}(b) gives another, of chain type. In larger dimensions, Ref.~\cite[Appendix~C]{Pauwels} gives a rational
chain with $29$ Schmidt coefficients and value $1/4+2853/245181820$,
Ref.~\cite[Lemma~10.2]{Coladangelo} proves that a chain with $46$ has value above $1/4$,
Ref.~\cite[Remark~7]{Douglas} reports
rigorous lower bounds above $1/4$ for strategies in local dimensions $24$ and $33$, and
Ref.~\cite[Section~8]{Mghirbi} gives a rational strategy with value above $1/4$ in local
dimension $25$.

Theorems~\ref{thm:beta3} and~\ref{thm:single} and Corollary~\ref{cor:schmidt} are proved in
Sections~\ref{sec:lower} and~\ref{sec:upper}. The proofs rest on
Lemma~\ref{lem:D}, whose proof is computer-assisted and is described in
Section~\ref{sec:cert}. Section~\ref{sec:optimal} determines the strategies with value
$1/4$ in dimension three (Theorem~\ref{thm:optimal}), and Section~\ref{sec:chains} treats
the chain strategies of Ref.~\cite{PV10} (Theorem~\ref{thm:chains}).
Section~\ref{sec:gap} proves the bound $1/4$ for strategies with a spectral gap
(Theorem~\ref{thm:gap}); its proof is by hand and needs only Proposition~\ref{prop:bound}.
Section~\ref{sec:labels} gives two more conditions on the spectra of $Z_A$ and $Z_B$ that are sufficient
for this bound.
Section~\ref{sec:fivepairs} proves the bound $1/4$ if one party has at most four two-dimensional Jordan
blocks, and with a condition on the angles if it has five, and obtains $\beta_k=1/4$ for $k\le11$.
This contains Theorem~\ref{thm:beta3} and
Corollary~\ref{cor:schmidt}, and the proof does not use them. From the other sections the upper bound needs only
the reductions, the identity \eqref{eq:identity} and the canonical basis of Section~\ref{sec:upper}, the
compressions in the proof of Corollary~\ref{cor:schmidt} and the identities \eqref{eq:J1} and \eqref{eq:J2}; it has a
certificate of its own. The separate argument for qutrits is
simpler, and it gives in addition Theorem~\ref{thm:single}, which allows any number of blocks with the
same angle, and Theorem~\ref{thm:optimal}.

\section{Lower bound}\label{sec:lower}

Let $\ket{\psi}=(\ket{00}+\ket{11})/\sqrt2$ and, with the Pauli matrices $\sigma_x$ and
$\sigma_z$,
\begin{equation}\label{eq:strategy}
\begin{gathered}
 A_1=B_1=\tfrac12\Bigl(\one+\tfrac{\sqrt3}{2}\sigma_z-\tfrac12\sigma_x\Bigr),\qquad
 A_2=B_2=\tfrac12\Bigl(\one+\tfrac{\sqrt3}{2}\sigma_z+\tfrac12\sigma_x\Bigr),\\
 A_3=B_3=\tfrac12(\one+\sigma_x).
\end{gathered}
\end{equation}
These are rank-one projectors. Since $\bra{\psi}\sigma_i\otimes\sigma_j\ket{\psi}=\delta_{ij}$
for $i,j\in\{x,z\}$ and all one-party expectation values of $\sigma_x,\sigma_z$ vanish,
inserting \eqref{eq:strategy} into \eqref{eq:I} gives $\Ibell=1/4$; the computation is
shortest with the identity \eqref{eq:identity} below, where it reads
$\tfrac34+\tfrac14+\tfrac14-1$. The same operators, extended by zero to a third level, form
a strategy on $\mathbb{C}^3\otimes\mathbb{C}^3$. Hence $\beta_3\ge\beta_2\ge1/4$. All matrix
entries lie in $\mathbb{Q}(\sqrt3)$, and the program \file{verify\_strategy.py} checks in
exact arithmetic that the six matrices are projectors and that \eqref{eq:I} equals $1/4$.

\section{Upper bound}\label{sec:upper}

\subsection{Reductions}\label{sec:reductions}

For fixed spaces the value \eqref{eq:I} is affine in each of the six operators separately,
and the extreme points of the convex compact set $\{E:0\le E\le\one\}$ are the projectors.
An affine function on a convex compact set attains its maximum at an extreme point, so the
operators can be replaced one after the other by projectors without decreasing the value.
The value is linear in $\rho$, so a pure state does at least as well as $\rho$. To bound
$\beta_k$ it is therefore enough to consider pure states and projectors.

\subsection{Operator form and a canonical basis}

For projectors $A_x,B_y$ put
\begin{align*}
 Z_A&=A_1+A_2-\one, & X_A&=A_2-A_1, & W_A&=2A_3-\one,\\
 Z_B&=B_1+B_2-\one, & X_B&=B_2-B_1, & W_B&=2B_3-\one .
\end{align*}
Substituting $A_1=\tfrac12(\one+Z_A-X_A)$, $A_2=\tfrac12(\one+Z_A+X_A)$,
$A_3=\tfrac12(\one+W_A)$ and the analogous expressions for Bob into \eqref{eq:I} gives
\begin{equation}\label{eq:identity}
 1+\Ibell=\mean{Z_AZ_B}+\tfrac12\mean{Z_A}-\tfrac12\mean{Z_B}
          +\tfrac12\mean{X_AW_B}+\tfrac12\mean{W_AX_B},
\end{equation}
and $A_1^2=A_1$, $A_2^2=A_2$ give
\begin{equation}\label{eq:anticomm}
 Z_A^2+X_A^2=\one,\qquad Z_AX_A+X_AZ_A=0,
\end{equation}
and the same for Bob. Identity \eqref{eq:identity} is Lemma~4.1 of Ref.~\cite{Coladangelo}
and, in other variables, Eq.~(12) of Ref.~\cite{Pauwels}. It holds also when $A_3$ and
$B_3$ are not projectors, and then $-\one\le W_A,W_B\le\one$.

\begin{lemma}[canonical basis]\label{lem:basis}
Let $Z$ and $X$ be Hermitian operators on a finite-dimensional Hilbert space with
$Z^2+X^2=\one$ and $ZX+XZ=0$. Then there is an orthonormal basis $(e_i)$ of eigenvectors of
$Z$, with $Ze_i=u_ie_i$, whose index set is partitioned into pairs $\{i,i'\}$ and
singletons, such that
\begin{itemize}
\item for a pair, $u_i=a$ and $u_{i'}=-a$ with $0<a<1$, and $Xe_i=s_ae_{i'}$,
      $Xe_{i'}=s_ae_i$, where $s_a=\sqrt{1-a^2}$;
\item for a singleton, $u_i\in\{1,-1,0\}$ and $Xe_i=x_ie_i$ with $|x_i|=1-|u_i|$.
\end{itemize}
The parameters $a$ of the pairs are the eigenvalues of $Z$ in $(0,1)$, with multiplicity.
\end{lemma}

\begin{proof}
$Z^2$ commutes with $Z$, and with $X$ because $Z^2X=-ZXZ=XZ^2$. Each eigenspace $E_\lambda$
of $Z^2$, with eigenvalue $\lambda^2$ and $0\le\lambda\le1$ (because $Z^2=\one-X^2\le\one$), is
therefore invariant under
$Z$ and $X$, and it is enough to construct the basis inside each $E_\lambda$.
On $E_1$ we have $X^2=0$, hence $X=0$, and any eigenbasis of $Z$ consists of singletons with
$u_i=\pm1$, $x_i=0$. On $E_0$ we have $Z=0$ and $X^2=\one$, and an eigenbasis of $X$
consists of singletons with $u_i=0$, $x_i=\pm1$. Let now $0<\lambda<1$ and let $E_\pm$ be
the eigenspaces of $Z$ in $E_\lambda$ for the eigenvalues $\pm\lambda$. If $e\in E_+$ then
$ZXe=-XZe=-\lambda Xe$, so $X$ maps $E_+$ into $E_-$, and in the same way $E_-$ into $E_+$.
Since $X^2=(1-\lambda^2)\one$ on $E_\lambda$, the map $X/s_\lambda$ is an isometry from
$E_+$ onto $E_-$ whose inverse is again $X/s_\lambda$. Take an orthonormal basis $(e_i)$ of
$E_+$ and put $e_{i'}=Xe_i/s_\lambda$. Then $(e_{i'})$ is an orthonormal basis of $E_-$, which
is orthogonal to $E_+$, and $Xe_{i'}=X^2e_i/s_\lambda=s_\lambda e_i$.
\end{proof}

We call $u_i$ the \emph{label} of $e_i$. For $Z=Z_A$ and $X=X_A$ the lemma is Jordan's lemma for the
projectors $A_1$ and $A_2$: every
pair spans a two-dimensional block with angle $\theta$, $a=\cos\theta$, and the singletons
are the one-dimensional blocks. A pair takes two dimensions, so on $\mathbb{C}^3$ there is
at most one.

\subsection{The Cauchy--Schwarz bound}

Throughout, $w(u,v)=uv+\tfrac12(u-v)$.

\begin{proposition}\label{prop:bound}
Let $\ket\psi$ be a unit vector in $\HA\otimes\HB$, let $A_1,A_2,B_1,B_2$ be projectors and
$0\le A_3,B_3\le\one$. Let $(e_i)$, $(u_i)$ be given by Lemma~\ref{lem:basis} for
$(Z_A,X_A)$ and $(f_j)$, $(v_j)$ for $(Z_B,X_B)$. Put
$p_{ij}=|\langle e_i\otimes f_j|\psi\rangle|^2$, $R_i=\sum_jp_{ij}$ and $C_j=\sum_ip_{ij}$.
Then
\begin{equation}\label{eq:Phi}
\begin{aligned}
 1+\Ibell\;\le\;\Phi:={}&\sum_{i,j}p_{ij}\,w(u_i,v_j)
   +\sum_{\{i,i'\}}s_{u_i}\sqrt{R_iR_{i'}}+\tfrac12\sum_{i\ \mathrm{singleton}}(1-|u_i|)R_i\\
  &+\sum_{\{j,j'\}}s_{v_j}\sqrt{C_jC_{j'}}+\tfrac12\sum_{j\ \mathrm{singleton}}(1-|v_j|)C_j ,
\end{aligned}
\end{equation}
where the sums over $\{i,i'\}$ and $\{j,j'\}$ run over the pairs of Alice and of Bob.
Moreover, attach a number $t>0$ to every pair of Alice and a number $r>0$ to every pair of
Bob, and define the weights
\begin{equation}\label{eq:weights}
 \alpha_i=\begin{cases}
   s_at/2 & \text{if $i$ is in a pair with multiplier $t$ and $u_i=a>0$,}\\
   s_a/(2t) & \text{if $i$ is in a pair with multiplier $t$ and $u_i=-a<0$,}\\
   (1-|u_i|)/2 & \text{if $i$ is a singleton,}
 \end{cases}
\end{equation}
and $\gamma_j$ in the same way from $v_j$ and $r$. Then
\begin{equation}\label{eq:dual}
 \Phi\;\le\;\sum_{i,j}p_{ij}\bigl[w(u_i,v_j)+\alpha_i+\gamma_j\bigr]
     \;\le\;\max_{i,j}\bigl[w(u_i,v_j)+\alpha_i+\gamma_j\bigr].
\end{equation}
\end{proposition}

\begin{proof}
The operators $Z_A\otimes Z_B$, $Z_A\otimes\one$ and $\one\otimes Z_B$ are diagonal in the
basis $e_i\otimes f_j$, so the first three terms of \eqref{eq:identity} sum to
$\sum_{ij}p_{ij}w(u_i,v_j)$. Write $\ket\psi=\sum_ie_i\otimes\varphi_i$ with
$\varphi_i\in\HB$, so that $\|\varphi_i\|^2=R_i$. By Lemma~\ref{lem:basis},
\begin{equation*}
 \mean{X_AW_B}=\sum_{i,k}\langle e_i|X_Ae_k\rangle\,\langle\varphi_i|W_B\varphi_k\rangle
  =\sum_{\{i,i'\}}2s_{u_i}\operatorname{Re}\langle\varphi_i|W_B\varphi_{i'}\rangle
   +\sum_{i\ \mathrm{singleton}}x_i\langle\varphi_i|W_B\varphi_i\rangle .
\end{equation*}
Since $\|W_B\|\le1$, the Cauchy--Schwarz inequality gives
$|\langle\varphi_i|W_B\varphi_k\rangle|\le\sqrt{R_iR_k}$, and $|x_i|=1-|u_i|$. Hence
$\tfrac12\mean{X_AW_B}$ is at most the two sums over Alice's indices in \eqref{eq:Phi}. The
term $\tfrac12\mean{W_AX_B}$ is bounded in the same way with the vectors
$\chi_j\in\HA$ defined by $\ket\psi=\sum_j\chi_j\otimes f_j$, for which $\|\chi_j\|^2=C_j$.
This proves \eqref{eq:Phi}. For \eqref{eq:dual} use
$\sqrt{R_iR_{i'}}\le\tfrac12(tR_i+R_{i'}/t)$ for every pair, which gives
$s_{u_i}\sqrt{R_iR_{i'}}\le\alpha_iR_i+\alpha_{i'}R_{i'}$ when $u_i>0$, then
$R_i=\sum_jp_{ij}$, $C_j=\sum_ip_{ij}$ and $\sum_{ij}p_{ij}=1$.
\end{proof}

The weights satisfy $\alpha_i\alpha_{i'}=(1-u_i^2)/4$ on pairs and
$\alpha_i^2=(1-u_i^2)/4$ on singletons. This is the condition $H(x)H(-x)\ge(1-x^2)/4$ of the
scalar certificate of Ref.~\cite[Theorem~7.1]{Coladangelo}, here on a finite set of labels
and with separate multipliers for the two parties.

\subsection{The two-parameter inequality}

For $a\in[0,1]$ and $t>0$ let
\begin{equation}\label{eq:rows}
 \rows_a(t)=\bigl\{(a,\,s_at/2),\ (-a,\,s_a/(2t)),\ (1,0),\ (-1,0),\ (0,\tfrac12)\bigr\},
 \qquad s_a=\sqrt{1-a^2}.
\end{equation}
These are the pairs (label, weight) that can occur in \eqref{eq:dual} for a party whose
pairs all have the parameter $a$ and the multiplier $t$.

\begin{lemma}\label{lem:V}
For $a,b\in[0,1]$,
\begin{equation}\label{eq:V}
 V(a,b):=ab+\tfrac12\sqrt{(s_a+s_b)^2+(a-b)^2}\;\le\;\tfrac54 ,
\end{equation}
with equality only for $a=b=\sqrt3/2$.
\end{lemma}

\begin{proof}
Write $a=\cos\mu$ and $b=\cos\nu$ with $\mu,\nu\in[0,\pi/2]$, so that $s_a=\sin\mu$ and
$s_b=\sin\nu$. Then $(s_a+s_b)^2+(a-b)^2=2-2\cos(\mu+\nu)=4\sin^2\frac{\mu+\nu}{2}$ and
$ab=\tfrac12\cos(\mu+\nu)+\tfrac12\cos(\mu-\nu)
   =1-\sin^2\frac{\mu+\nu}{2}-\sin^2\frac{\mu-\nu}{2}$. Therefore
\begin{equation*}
 V(a,b)=\tfrac54-\Bigl(\sin\tfrac{\mu+\nu}{2}-\tfrac12\Bigr)^2-\sin^2\tfrac{\mu-\nu}{2},
\end{equation*}
and equality in \eqref{eq:V} requires $\mu=\nu=\pi/6$.
\end{proof}

The inequality \eqref{eq:V} is not new. Up to a factor of two it appears in the proof of
$\beta_2=1/4$ in Ref.~\cite[Appendix~A]{Pauwels}, where it is obtained with the same
substitution and settles the main case of that proof. The same expression occurs in
Ref.~\cite[Eq.~(6.1)]{KrohnGrimberghe}. The inequality, with its case of equality, is also
Proposition~8.1 of Ref.~\cite{Mghirbi}.

\begin{lemma}\label{lem:D}
For every $(a,b)\in[0,1]^2$ there are $t,r>0$ such that
\begin{equation}\label{eq:cells}
 w(u,v)+\alpha+\gamma\;\le\;\tfrac54
 \qquad\text{for all }(u,\alpha)\in\rows_a(t)\text{ and }(v,\gamma)\in\rows_b(r).
\end{equation}
\end{lemma}

We call the $25$ inequalities in \eqref{eq:cells} \emph{cells} and name them by their
labels $(u,v)$. At $a=b=\sqrt3/2$ the cells $(a,b)$ and $(-a,-b)$ are
$\tfrac34+\tfrac14(t+r)$ and $\tfrac34+\tfrac14(1/t+1/r)$. They are at most $5/4$ only if
$t+r\le2$ and $1/t+1/r\le2$, that is, only for $t=r=1$, because $(t+r)(1/t+1/r)\ge4$ with
equality only for $t=r$; and then both equal $5/4$. The lemma is therefore tight at this
point. It is the only such point: everywhere else the multipliers used in
Section~\ref{sec:cert} make all $25$ cells strictly smaller than $5/4$. The link with
Lemma~\ref{lem:V} is the following. If $s_a+s_b>0$, put
\begin{equation}\label{eq:tau}
 z=\frac{a-b}{s_a+s_b},\qquad \tau(a,b)=\sqrt{1+z^2}-z,\qquad\text{so that}\qquad
 \frac1{\tau(a,b)}=\sqrt{1+z^2}+z .
\end{equation}
With $t=r=\tau(a,b)$ the cells $(a,b)$ and $(-a,-b)$ are
\begin{equation}\label{eq:diag}
 ab+\tfrac12(a-b)+\tfrac12(s_a+s_b)\,\tau=V(a,b),\qquad
 ab-\tfrac12(a-b)+\tfrac12(s_a+s_b)\,\tau^{-1}=V(a,b),
\end{equation}
because
\begin{equation*}
 (s_a+s_b)\,\tau^{\pm1}=\sqrt{(s_a+s_b)^2+(a-b)^2}\mp(a-b).
\end{equation*}
Both cells are at most $5/4$ by Lemma~\ref{lem:V}. This choice of multipliers does not work on the whole square (for
instance, at $a=0$, $b=1$ the cell $(a,0)$ equals $(2+\sqrt2)/2$), and the proof of
Lemma~\ref{lem:D} in Section~\ref{sec:cert} uses it only near the point where the inequality
is tight.

\subsection{Proofs of the theorems}

\begin{proof}[Proof of Theorem~\ref{thm:single}]
The value is linear in the state and the hypothesis concerns only the measurements, so we
may assume that the state is pure. By Lemma~\ref{lem:basis} and the hypothesis, all pairs of
Alice have the same parameter $a$ and all pairs of Bob the same parameter $b$; if a party
has no pair, put $a=0$ or $b=0$. Take $t$ and $r$ from Lemma~\ref{lem:D} and attach $t$ to
every pair of Alice and $r$ to every pair of Bob. Then $(u_i,\alpha_i)\in\rows_a(t)$ for
every $i$ and $(v_j,\gamma_j)\in\rows_b(r)$ for every $j$, so the maximum in \eqref{eq:dual}
is at most $5/4$, and Proposition~\ref{prop:bound} gives $1+\Ibell\le5/4$.
\end{proof}

\begin{proof}[Proof of Theorem~\ref{thm:beta3}]
Section~\ref{sec:lower} gives $\beta_3\ge1/4$. For the upper bound, by
Section~\ref{sec:reductions} it is enough to consider projectors on spaces of dimension at
most three. There every pair of projectors has a single Jordan angle, and
Theorem~\ref{thm:single} applies.
\end{proof}

\begin{proof}[Proof of Corollary~\ref{cor:schmidt}]
By linearity it is enough to consider a pure state $\ket\psi$ of Schmidt rank at most three.
Let $P_A$ and $P_B$ be the projectors onto the supports of its reduced states; their ranks
are at most three and $(P_A\otimes P_B)\ket\psi=\ket\psi$. Hence
$\bra\psi A_x\otimes B_y\ket\psi=\bra\psi (P_AA_xP_A)\otimes(P_BB_yP_B)\ket\psi$, and the
same holds for the one-party terms. The operators $P_AA_xP_A$ and $P_BB_yP_B$, restricted to
the supports, satisfy $0\le E\le\one$ on spaces of dimension at most three. The value is
therefore that of a strategy counted in $\beta_3$, and Theorem~\ref{thm:beta3} applies. The
last assertion holds because the Schmidt number of a state is at most
$\min(\dim\HA,\dim\HB)$.
\end{proof}

\section{Proof of Lemma~\ref{lem:D}: the first certificate}\label{sec:cert}

\begin{figure}[t]
\centering
\input{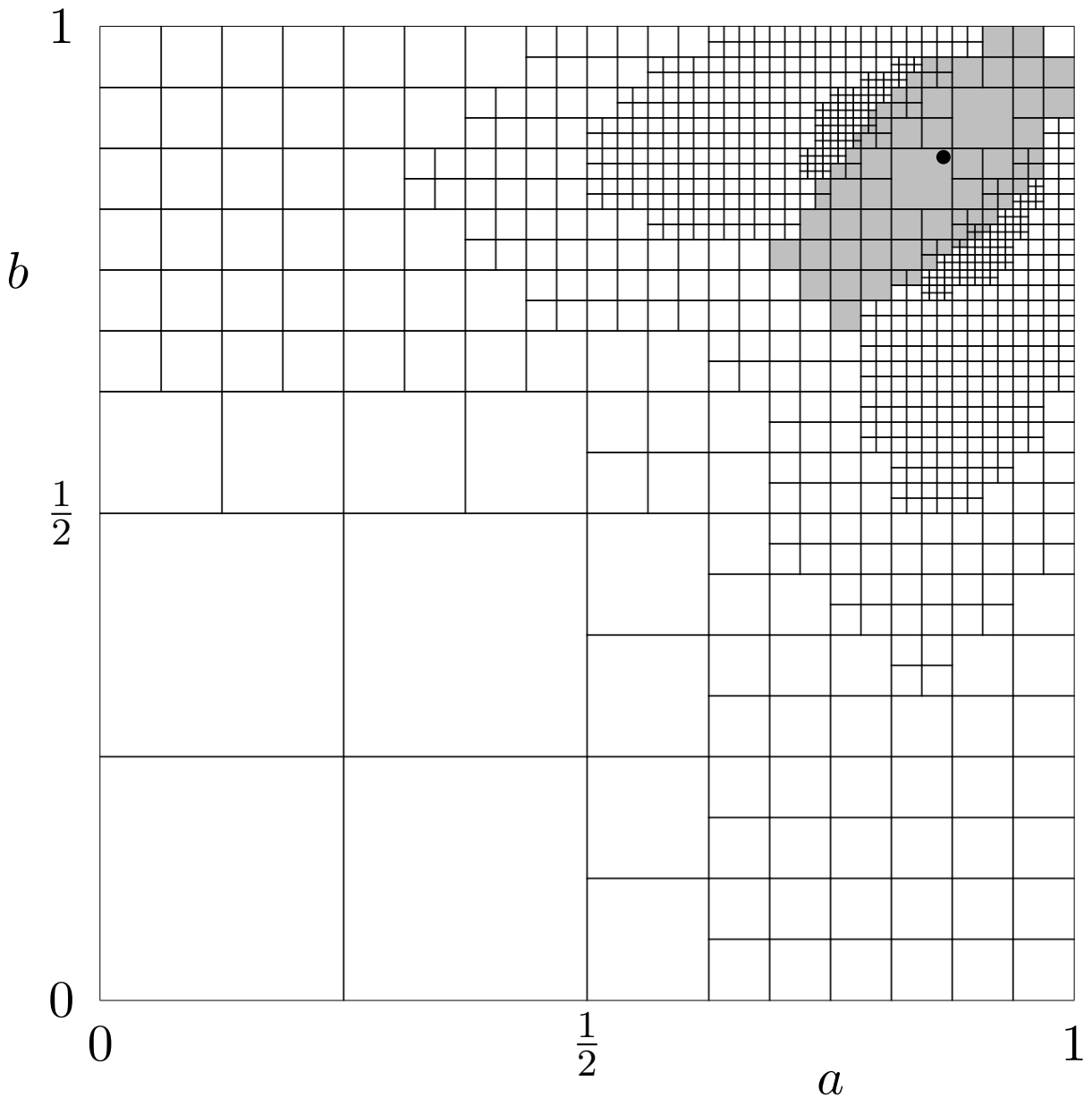}
\caption{The $904$ dyadic squares of the certificate of Lemma~\ref{lem:D} in the plane of
the parameters $(a,b)$. White squares are of type~C (constant rational multipliers), grey
squares of type~S (the multiplier $\tau(a,b)$ of \eqref{eq:tau}, with Lemma~\ref{lem:V} for
two of the cells). The dot is the point $a=b=\sqrt3/2$, where the inequality is tight.}
\label{fig:tiling}
\end{figure}

The file \file{upper\_bound\_d3.json} lists $904$ closed dyadic squares
$Q=[a_-,a_+]\times[b_-,b_+]$ with $a_-=i\,2^{-\ell}$, $a_+=(i+1)2^{-\ell}$,
$b_-=j\,2^{-\ell}$, $b_+=(j+1)2^{-\ell}$ and $2\le\ell\le7$ (Fig.~\ref{fig:tiling}). Each
square has one of two types.

\emph{Type C} ($821$ squares). The square carries two positive rational numbers $t$ and $r$
with denominator $2^{12}$, used for all $(a,b)\in Q$. The claim is that all $25$ cells are
at most $5/4$ on $Q$.

\emph{Type S} ($83$ squares, all inside $[11/16,1]^2$). The multipliers are
$t=r=\tau(a,b)$. The cells $(a,b)$ and $(-a,-b)$ are covered by \eqref{eq:diag} and
Lemma~\ref{lem:V}. The claim is that $s_a+s_b>0$ on $Q$ and that the other $23$ cells are at
most $5/4$ on $Q$.

Lemma~\ref{lem:D} follows if the squares cover $[0,1]^2$ and the claim holds for each of
them. The program \file{verify\_upper\_cert.py} checks both facts. It uses only integers and
rational numbers of unbounded size from the Python standard library; no floating-point
number enters a comparison.

\emph{Covering.} The program checks that $0\le i,j<2^\ell$ for every square, that no square
coincides with or is contained in another one (for each square it looks for its dyadic
ancestors in the list), and that the areas sum to exactly $1$. Two dyadic squares are either
nested or have disjoint interiors. The squares are thus closed subsets of $[0,1]^2$ with
disjoint interiors and total area $1$, so they cover $[0,1]^2$.

\emph{Cells.} Each label is one of $a,-a,1,-1,0$ for Alice and $b,-b,1,-1,0$ for Bob, so
$w(u,v)$ is affine in $a$ for fixed $b$ and affine in $b$ for fixed $a$. Its maximum over
$Q$ is attained at a corner and is computed exactly. The weights are bounded from above on
$Q$ as follows. Since $s_a$ is decreasing, $s_a\le\sqrt{1-a_-^2}$, and the square root is
replaced by a rational upper bound obtained from an integer square root with $30$ decimal
digits; the same is done for $s_b$. For type~C this bounds the four weights that depend on
$(a,b)$. For type~S the program first checks $\sqrt{1-a_+^2}+\sqrt{1-b_+^2}>0$, then
encloses $z$ of \eqref{eq:tau} in an interval $[z_-,z_+]$ from $a_--b_+\le a-b\le a_+-b_-$
and the bounds on $s_a+s_b$, and uses that $\tau$ is decreasing and $\tau^{-1}$ increasing
in $z$: $\tau\le\sqrt{1+z_-^2}-z_-$ and $\tau^{-1}\le\sqrt{1+z_+^2}+z_+$, with the square
roots rounded up. For every cell the sum of the corner maximum of $w$ and of the two weight
bounds is compared with $5/4$ as an exact fraction, and it must be smaller.

\emph{Result.} All squares pass. The largest value of the bound minus $5/4$ is
$-1.07\times10^{-5}$ over the type~C squares and $-1.91\times10^{-4}$ over the $23$ cells of
the type~S squares. The check takes about one second.

The certificate was produced by a separate program, \file{gen\_upper\_cert.py}, which
bisects the unit square and looks for the multipliers of each square in floating-point
arithmetic. The verifier imports nothing from it, and nothing in the proof depends on it.
The SHA-256 digest of the certificate file ($26\,638$ bytes) is
\begin{center}
\texttt{71df1e3f11852f67a3266198b3c356d4d02dab358dc38173ebd0b33087969fdd}.
\end{center}
The three certificates, their verifiers and the other files and programs named in this note are
distributed with it as ancillary files.

As a check that plays no role in the proof, a see-saw optimisation in floating point with
$300$, $600$ and $300$ random starts in local dimension $2$, $3$ and $4$ returned
$0.250000000000$ as its best value in each of the three cases.

\section{The strategies with value \texorpdfstring{$1/4$}{1/4}}\label{sec:optimal}

The cases of equality in Proposition~\ref{prop:bound} and Lemma~\ref{lem:D} determine the
strategies that reach the value $1/4$. Put $a_*=\sqrt3/2$, so that $s_{a_*}=1/2$.

\begin{proposition}\label{prop:equality}
Consider a strategy as in Theorem~\ref{thm:single} with a pure state $\ket\psi$. Let
$\mathcal K\subset\HA\otimes\HB$ be the span of the vectors $e\otimes f$ with $Z_Ae=a_*e$
and $Z_Bf=a_*f$, together with those with $Z_Ae=-a_*e$ and $Z_Bf=-a_*f$. Then $\Ibell=1/4$
if and only if
\begin{equation}\label{eq:equality}
 \ket\psi\in\mathcal K,\qquad (2X_A\otimes W_B)\ket\psi=\ket\psi,\qquad
 (W_A\otimes2X_B)\ket\psi=\ket\psi .
\end{equation}
\end{proposition}

\begin{proof}
Let \eqref{eq:equality} hold. Then $(Z_A\otimes Z_B)\ket\psi=\tfrac34\ket\psi$ and
$(Z_A\otimes\one)\ket\psi=(\one\otimes Z_B)\ket\psi$, so the first three terms of
\eqref{eq:identity} sum to $3/4$, and each of the last two equals $1/4$. Hence
$1+\Ibell=5/4$.

Conversely, let $\Ibell=1/4$, and let $a$ and $b$ be the parameters of the pairs of Alice
and of Bob as in the proof of Theorem~\ref{thm:single}, with $a=0$ or $b=0$ for a party
without pairs. Suppose $(a,b)\ne(a_*,a_*)$. With the multipliers of a square of
Section~\ref{sec:cert} that contains $(a,b)$, all $25$ cells are smaller than $5/4$: on a
square of type~C because the verifier requires every bound to be smaller than $5/4$, and on
a square of type~S because the same holds for $23$ cells and the other two are equal to $V(a,b)$, which is smaller than $5/4$ by Lemma~\ref{lem:V}. Then \eqref{eq:dual} gives $1+\Ibell<5/4$, a contradiction.
Hence both parties have pairs, and $a=b=a_*$. Take $t=r=1$. The cells $(a_*,a_*)$ and
$(-a_*,-a_*)$ are equal to $5/4$, and evaluating the other $23$ cells one finds that the
largest of them is $(3+\sqrt3)/4<5/4$. In the chain
\begin{equation*}
 \tfrac54=1+\Ibell\;\le\;\Phi\;\le\;\sum_{i,j}p_{ij}\bigl[w(u_i,v_j)+\alpha_i+\gamma_j\bigr]
 \;\le\;\tfrac54
\end{equation*}
of Proposition~\ref{prop:bound} all inequalities are therefore equalities. The last one
shows that $p_{ij}=0$ unless $(u_i,v_j)$ is $(a_*,a_*)$ or $(-a_*,-a_*)$, that is,
$\ket\psi\in\mathcal K$; in particular $R_i=0$ for the singletons of Alice. The middle one
requires $\sqrt{R_iR_{i'}}=\tfrac12(R_i+R_{i'})$, that is, $R_i=R_{i'}$, for every pair of
Alice. The first one requires equality in the bound of $\tfrac12\mean{X_AW_B}$ in the proof
of Proposition~\ref{prop:bound}, because the two terms that contain the third measurements
were bounded separately. Since $2s_{a_*}=1$ and the singletons do not contribute, this
equality reads
$\sum_{\{i,i'\}}\operatorname{Re}\langle\varphi_i|W_B\varphi_{i'}\rangle=\sum_{\{i,i'\}}R_i$,
while each term on the left is at most $\|\varphi_i\|\,\|\varphi_{i'}\|=R_i$. Hence
$\operatorname{Re}\langle\varphi_i|W_B\varphi_{i'}\rangle=\|\varphi_i\|^2=\|\varphi_{i'}\|^2$
for every pair, and with $\|W_B\|\le1$
\begin{equation*}
 \|\varphi_i-W_B\varphi_{i'}\|^2=\|\varphi_i\|^2
   -2\operatorname{Re}\langle\varphi_i|W_B\varphi_{i'}\rangle+\|W_B\varphi_{i'}\|^2\;\le\;0 .
\end{equation*}
So $W_B\varphi_{i'}=\varphi_i$, and in the same way $W_B\varphi_i=\varphi_{i'}$, because
$W_B$ is Hermitian. For the pairs $2X_Ae_i=e_{i'}$ and $2X_Ae_{i'}=e_i$, and
$\ket\psi=\sum_{\{i,i'\}}(e_i\otimes\varphi_i+e_{i'}\otimes\varphi_{i'})$, so that
\begin{equation*}
 (2X_A\otimes W_B)\ket\psi
 =\sum_{\{i,i'\}}\bigl(e_{i'}\otimes W_B\varphi_i+e_i\otimes W_B\varphi_{i'}\bigr)=\ket\psi .
\end{equation*}
The third relation in \eqref{eq:equality} follows in the same way from the vectors $\chi_j$.
\end{proof}

\begin{theorem}\label{thm:optimal}
A strategy with $\dim\HA\le3$ and $\dim\HB\le3$ has the value $\Ibell=1/4$ if and only if
there are an angle $\theta\in[0,2\pi)$ and orthonormal vectors $e_+,e_-\in\HA$ and
$f_+,f_-\in\HB$ with the following two properties.
\begin{itemize}
\item[(a)] The state is the projector onto
$\ket{\psi_\theta}=\tfrac1{\sqrt2}\bigl(e_+\otimes f_++e^{i\theta}\,e_-\otimes f_-\bigr)$.
\item[(b)] The span $S_A$ of $e_+,e_-$ is invariant under $A_1,A_2,A_3$, the span $S_B$ of
$f_+,f_-$ is invariant under $B_1,B_2,B_3$, and in the bases $(e_+,e_-)$ and $(f_+,f_-)$ the
restrictions of the operators to these subspaces are
\begin{equation}\label{eq:family}
\begin{gathered}
 A_1=B_1=\tfrac12\Bigl(\one+\tfrac{\sqrt3}{2}\sigma_z-\tfrac12\sigma_x\Bigr),\qquad
 A_2=B_2=\tfrac12\Bigl(\one+\tfrac{\sqrt3}{2}\sigma_z+\tfrac12\sigma_x\Bigr),\\
 A_3=B_3=\tfrac12\bigl(\one+\cos\theta\,\sigma_x+\sin\theta\,\sigma_y\bigr).
\end{gathered}
\end{equation}
\end{itemize}
For such a strategy $\mean{A_1B_1}=(7+\cos\theta)/16$.
\end{theorem}

For $\theta=0$ this is the strategy \eqref{eq:strategy}. The orthogonal complements of
$S_A$ and $S_B$ are invariant as well, and there the operators are arbitrary effects; the
state has no component on them. Apart from this freedom
and from the choice of the bases, the strategies with value $1/4$ thus form a one-parameter
family: the state is a maximally entangled state of two qubits, the first two measurements of each party are
fixed on its support, and the third measurements contain the angle $\theta$. Since
$\mean{A_1B_1}$ depends on $\theta$, strategies with different values of $\cos\theta$ produce
different correlations, so among the correlations of qutrits the maximum of $\Ibell$ is not
attained at a single point. In higher dimension Proposition~\ref{prop:equality} still
describes the strategies with value $1/4$ under the hypothesis of
Theorem~\ref{thm:single}; there the Schmidt rank of the state can be larger than two, as
for a superposition of two copies of $\ket{\psi_\theta}$ in orthogonal subspaces.

\emph{Relation to earlier work.} The family \eqref{eq:family} is not new. By
\eqref{eq:identity},
\begin{equation}\label{eq:corpart}
 4(1+\Ibell)=2\mean{Z_A}-2\mean{Z_B}+\mean{\mathcal C},\qquad
 \mathcal C=4Z_A\otimes Z_B+2X_A\otimes W_B+2W_A\otimes X_B ,
\end{equation}
and $\mathcal C$ is, up to the names of the measurements, the Bell operator of the correlation
part of $\Ibell$, that is, of $\Ibell$ without its one-party terms. Ref.~\cite{Goh} proved
that the largest value of $\mean{\mathcal C}$ is $5$, by a sum-of-squares identity for
observables that square to the identity \cite[Appendix~I]{Goh}, and gave a one-parameter
family of two-qubit strategies that attain it. Ref.~\cite{Kaniewski} proved the bound
without assuming projective measurements
and showed that every strategy with $\mean{\mathcal C}=5$ is built from this family on a
maximally entangled pair of qubits, so that the correlations with $\mean{\mathcal C}=5$ form
a line segment; Ref.~\cite{GigenaKaniewski} treats functionals with one-party terms, and
$\Ibell$ belongs to the part of its family that is studied numerically. For the strategies
\eqref{eq:family} the one-party terms in \eqref{eq:corpart} vanish and $\mean{\mathcal C}=5$,
so they are the family of Refs.~\cite{Goh,Kaniewski}. The strategy with which
Ref.~\cite[Appendix~A]{Pauwels} attains $\beta_2$ is a member with $\cos\theta=0$. In the
other direction, \eqref{eq:corpart} and $\mathcal C\le5$ give
$\Ibell\le\tfrac14+\tfrac12(\mean{Z_A}-\mean{Z_B})$ in every dimension, which does not bound
$\Ibell$ by $1/4$, and a strategy with $\Ibell=1/4$ could have $\mean{Z_A}>\mean{Z_B}$ and
$\mean{\mathcal C}<5$. Theorem~\ref{thm:optimal} shows that in dimension at most three this
does not happen: there $\Ibell$ and its correlation part have the same maximisers.

The proof of the theorem treats projectors and pure states first. The passage to effects and
mixed states uses the following lemma.

\begin{reductionlemma}
Consider a strategy with $\dim\HA\le3$, $\dim\HB\le3$ and $\Ibell=1/4$. Write each of the six
effects as a convex combination, with positive weights, of projectors, and the state as a
convex combination, with positive weights, of projectors onto unit vectors. Then every
strategy that consists of one projector from the decomposition of each effect and of one of
these unit vectors has the value $1/4$.
\end{reductionlemma}

\begin{proof}
Such decompositions exist. If $E=\sum_{k=1}^d\mu_k\ket{g_k}\bra{g_k}$ with an orthonormal
basis $(g_k)$ and $1\ge\mu_1\ge\dots\ge\mu_d\ge0$, put $\mu_0=1$, $\mu_{d+1}=0$ and
$\Pi_j=\sum_{k\le j}\ket{g_k}\bra{g_k}$, so that $\Pi_0=0$. Then
$E=\sum_{j=0}^d(\mu_j-\mu_{j+1})\,\Pi_j$, the weights $\mu_j-\mu_{j+1}$ are non-negative and
their sum is $1$; the terms with weight $0$ are dropped. For the state one takes its spectral
decomposition. The value \eqref{eq:I} is affine in each of the six operators and in the
state. Inserting the seven decompositions therefore writes $1/4$ as a convex combination,
with positive weights, of the values of the strategies of the statement. Each of them
consists of projectors and a pure state on spaces of dimension at most three, so by
Theorem~\ref{thm:beta3} its value is at most $1/4$. Hence all these values are equal to
$1/4$.
\end{proof}

\begin{proof}[Proof of Theorem~\ref{thm:optimal}]
\emph{Sufficiency.} The state lies in $S_A\otimes S_B$ and these subspaces are invariant, so
the value is that of the two-qubit strategy formed by the restrictions \eqref{eq:family}
and the state $\ket{\psi_\theta}$. For this strategy $Z_A=Z_B=a_*\sigma_z$,
$2X_A=2X_B=\sigma_x$ and $W_A=W_B=\sigma_\theta:=\cos\theta\,\sigma_x+\sin\theta\,\sigma_y$,
and $\sigma_\theta$ maps the first basis vector to $e^{i\theta}$ times the second and the
second to $e^{-i\theta}$ times the first. Hence $\ket{\psi_\theta}\in\mathcal K$,
\begin{equation*}
 (\sigma_x\otimes\sigma_\theta)\ket{\psi_\theta}
 =\tfrac1{\sqrt2}\bigl(e_-\otimes e^{i\theta}f_-+e^{i\theta}e_+\otimes e^{-i\theta}f_+\bigr)
 =\ket{\psi_\theta},
\end{equation*}
and likewise $(\sigma_\theta\otimes\sigma_x)\ket{\psi_\theta}=\ket{\psi_\theta}$, so
Proposition~\ref{prop:equality} gives $\Ibell=1/4$. Moreover
$A_1\otimes B_1=\tfrac14(\one+Z_A-X_A)\otimes(\one+Z_B-X_B)$. In the state
$\ket{\psi_\theta}$ the expectation values of $Z_A$, $Z_B$, $X_A$, $X_B$, $Z_A\otimes X_B$
and $X_A\otimes Z_B$ vanish, $\mean{Z_AZ_B}=3/4$ and
$\mean{X_AX_B}=\tfrac14\mean{\sigma_x\otimes\sigma_x}=\tfrac14\cos\theta$, which gives
$\mean{A_1B_1}=\tfrac14\bigl(1+\tfrac34+\tfrac14\cos\theta\bigr)$.

\emph{Necessity for projectors and a pure state.} Let the six operators be projectors and
let the state be a unit vector $\ket\psi$, with $\Ibell=1/4$. In dimension at most three the
hypothesis of Theorem~\ref{thm:single} holds, so \eqref{eq:equality} holds. Since
$\ket\psi\in\mathcal K$, the space $\mathcal K$ is not zero, so $a_*$ or $-a_*$ is an
eigenvalue of $Z_A$ and of $Z_B$: each party has a pair with parameter $a_*$, and only one,
because the dimension is at most three. Let $e_+,e_-$ be the vectors of Alice's pair, with
$Z_Ae_\pm=\pm a_*e_\pm$ and $2X_Ae_\pm=e_\mp$, and $f_+,f_-$ those of Bob's pair. Then
$\mathcal K$ is spanned by $e_+\otimes f_+$ and $e_-\otimes f_-$, and
$\ket\psi=\zeta_+\,e_+\otimes f_++\zeta_-\,e_-\otimes f_-$. The second relation in
\eqref{eq:equality} reads
\begin{equation*}
 \zeta_+\,e_-\otimes W_Bf_++\zeta_-\,e_+\otimes W_Bf_-
 =\zeta_+\,e_+\otimes f_++\zeta_-\,e_-\otimes f_- ,
\end{equation*}
that is, $\zeta_+W_Bf_+=\zeta_-f_-$ and $\zeta_-W_Bf_-=\zeta_+f_+$. Since $\|W_B\|\le1$,
this gives $|\zeta_-|\le|\zeta_+|\le|\zeta_-|$, so $|\zeta_+|=|\zeta_-|=1/\sqrt2$, and up to a
phase factor $\ket\psi=\ket{\psi_\theta}$ with $e^{i\theta}=\zeta_-/\zeta_+$. Moreover
$W_Bf_+=e^{i\theta}f_-$ and $W_Bf_-=e^{-i\theta}f_+$: the subspace $S_B$ is invariant under
$W_B$, which acts on it as $\sigma_\theta$. It is also invariant under $Z_B$ and $X_B$, which
act on it as $a_*\sigma_z$ and $\tfrac12\sigma_x$. Since $B_1=\tfrac12(\one+Z_B-X_B)$,
$B_2=\tfrac12(\one+Z_B+X_B)$ and $B_3=\tfrac12(\one+W_B)$, this is (b) for Bob. The third
relation in \eqref{eq:equality} gives in the same way $W_Ae_+=e^{i\theta}e_-$ and
$W_Ae_-=e^{-i\theta}e_+$, hence (b) for Alice.

\emph{The state is determined by the projectors.} In the situation just described, $e_+$ and
$e_-$ are determined by $A_1$ and $A_2$ up to a common phase factor, because the eigenspaces
of $Z_A$ for $\pm a_*$ are one-dimensional and $e_-=2X_Ae_+$. The same holds for $f_\pm$, and
$e^{i\theta}=\langle f_-|W_Bf_+\rangle$ does not depend on these phase factors. So for given
projectors $\ket{\psi_\theta}$ is, up to a phase factor, the only unit vector with value
$1/4$.

\emph{General case.} Let the effects and the state be arbitrary, with $\Ibell=1/4$, and fix
decompositions as in the reduction lemma. By the lemma, each choice of one projector from
the decomposition of each effect, together with each of the unit vectors in the
decomposition of the state, is a strategy with value $1/4$ that consists of projectors and
a pure state, and the previous two steps apply to it. We use this three times.

\emph{(i) The state is pure.} Fix one projector from the decomposition of each of the six
effects. By the previous step all unit vectors with value $1/4$ for these projectors
coincide up to phase factors. Hence all the unit vectors in the decomposition of the state
coincide up to phase factors, and the state is the projector onto a unit vector $\ket\psi$.

\emph{(ii) Property (b) for Alice.} Fix one projector from the decomposition of each of
$B_1,B_2,B_3$. These three projectors determine the vectors $f_\pm$ of Bob's pair up to a
common phase factor, which we fix, and the angle $\theta$ through
$e^{i\theta}=\langle f_-|W_Bf_+\rangle$. Now let $(Q_1,Q_2,Q_3)$ run over all triples with
$Q_x$ in the decomposition of $A_x$. For each triple, the step for projectors gives the
vectors $e_\pm$ of the pair of $(Q_1,Q_2)$ and shows that $\ket\psi=\ket{\psi_\theta}$ up to
a phase factor, which we absorb in $e_\pm$. Then
\begin{equation*}
 e_+=\sqrt2\,(\one\otimes\bra{f_+})\ket\psi,\qquad
 e_-=\sqrt2\,e^{-i\theta}(\one\otimes\bra{f_-})\ket\psi ,
\end{equation*}
so $e_\pm$ are the same for all triples. By (b) for projectors, the span $S_A$ of $e_\pm$ is
invariant under $Q_1,Q_2,Q_3$, and in the basis $(e_+,e_-)$ their restrictions to $S_A$ are
given by \eqref{eq:family}. Every projector of the decomposition of $A_x$ occurs in some
triple. So all of them leave $S_A$ invariant and have the same restriction to it, and the
same holds for their convex combination $A_x$. This is (b) for Alice, with the angle
$\theta$.

\emph{(iii) Property (b) for Bob.} Exchange the roles of the parties: fix one projector
from the decomposition of each of $A_1,A_2,A_3$, and let the projectors of Bob run over all
triples from his decompositions. By (ii) the vectors $e_\pm$ found there satisfy
$Z_Ae_\pm=\pm a_*e_\pm$, $2X_Ae_+=e_-$ and $W_Ae_+=e^{i\theta}e_-$ for the fixed projectors
of Alice. They are therefore the vectors of the pair of these projectors, and the angle
that these projectors determine is the same $\theta$. As in (ii), for every triple of Bob
the step for projectors gives vectors $f'_\pm$ of his pair with
$\ket\psi=\tfrac1{\sqrt2}(e_+\otimes f'_++e^{i\theta}e_-\otimes f'_-)$, so that
$f'_+=\sqrt2\,(\bra{e_+}\otimes\one)\ket\psi=f_+$ and
$f'_-=\sqrt2\,e^{-i\theta}(\bra{e_-}\otimes\one)\ket\psi=f_-$ for all triples. The span $S_B$
of $f_\pm$ is invariant under every projector of the decompositions of $B_1,B_2,B_3$, with
the restrictions \eqref{eq:family}, and this passes to $B_1,B_2,B_3$. Together with (i)
this gives (a) and (b).
\end{proof}

\section{Open chains}\label{sec:chains}

\subsection{Aligned states and the result}

In the strategies with which P\'al and V\'ertesi exceeded $1/4$ \cite{PV10}, and in the
chains of Ref.~\cite{Pauwels}, the Schmidt vectors of the state are vectors of canonical
bases in the sense of Lemma~\ref{lem:basis}. Let $A_1,A_2,B_1,B_2$ be projectors and let
$(e_i)$, $(f_j)$ be canonical bases for $(Z_A,X_A)$ and $(Z_B,X_B)$. We call a unit vector
$\ket\psi$ \emph{aligned} with these bases if
\begin{equation}\label{eq:aligned}
 \ket\psi=\sum_{k=1}^n\lambda_k\,e_{i_k}\otimes f_{j_k},\qquad\lambda_k\neq0,
\end{equation}
where $i_1,\dots,i_n$ are distinct and $j_1,\dots,j_n$ are distinct. The \emph{graph} of
$\ket\psi$ has the vertices $1,\dots,n$; two vertices $k\ne l$ are joined by an edge of Alice
if $\{i_k,i_l\}$ is a pair of Alice, and by an edge of Bob if $\{j_k,j_l\}$ is a pair of Bob.
A vertex lies on at most one edge of each kind, so a connected component is a path, a
cycle, or two vertices joined by two edges. We call $\ket\psi$ an \emph{open chain state}
if every component is a path, a single vertex being a path, and we call the largest number
of vertices of a component its \emph{length}. In Ref.~\cite{PV10} the graph is one path
through all $n$ vertices, and $n$ is the local dimension. The state of the strategy
\eqref{eq:strategy} is aligned as well, but its two vertices are joined by two edges.

\begin{theorem}\label{thm:chains}
\begin{itemize}
\item[(a)] Consider a strategy in which $A_1,A_2,B_1,B_2$ are projectors and the state is an
open chain state of length at most $11$, aligned with canonical bases for these projectors.
Then $\Ibell\le\tfrac14-10^{-4}$.
\item[(b)] There is a strategy on $\mathbb{C}^{12}\otimes\mathbb{C}^{12}$, with six
projectors with rational entries and an open chain state of length $12$, whose value is
larger than $\tfrac14+6\times10^{-5}$.
\end{itemize}
\end{theorem}

\begin{corollary}\label{cor:threshold}
$\beta_k>1/4$ for every $k\ge12$.
\end{corollary}

This follows from part~(b), because $\beta_k$ does not decrease with $k$. By
Theorem~\ref{thm:dimeleven} in Section~\ref{sec:fivepairs}, $\beta_k=1/4$ for $2\le k\le11$, so twelve is the
smallest dimension with a larger value. Ref.~\cite{PV10}
observed numerically that the one of its two families of chains that is better in low
dimension, the one whose last label is $0$ ($c_n=0$ in the notation of Ref.~\cite{PV10}), exceeds the two-qubit value only for $n\ge12$. Part~(a) proves this
with a margin and for all open chains, that is, for all values of the parameters and for
all the ends that a chain can have; part~(b) confirms the value at $n=12$ with exact data.
The proof of part~(a) does not use Section~\ref{sec:fivepairs}. Alone it does not bound $\beta_k$, because a
state need not be aligned and because the graph of an aligned state may contain cycles.

\subsection{The matrix of a chain}

For an aligned state the matrix $p$ of Proposition~\ref{prop:bound} has the entries
$\omega_k:=|\lambda_k|^2$ at the positions $(i_k,j_k)$ and zeros elsewhere, so
$R_{i_k}=C_{j_k}=\omega_k$, and \eqref{eq:Phi} becomes
\begin{equation}\label{eq:Phichain}
 \Phi=\sum_{k}\omega_k\Bigl[w(u_{i_k},v_{j_k})+\tfrac12h_k\Bigr]
      +\sum_{\{k,l\}}s_{kl}\sqrt{\omega_k\omega_l}.
\end{equation}
Here $h_k\in\{0,1,2\}$ is the number of singletons with label $0$ among $i_k$ and $j_k$, the
second sum runs over the edges of the graph, and $s_{kl}=s_a$ for the parameter $a$ of the
pair that gives the edge. A pair with only one member among the indices of
\eqref{eq:aligned} contributes nothing, because $R$ or $C$ vanishes for its other member.

Consider a component that is a path through the vertices $k_1,\dots,k_m$, in this order. Its
edges alternate between Alice and Bob. Let $u^{(r)}$ and $v^{(r)}$ be the labels of Alice's
and of Bob's index at the vertex $k_r$, and define numbers $c_0,\dots,c_m$ as follows:
\begin{itemize}
\item for $1\le r\le m-1$, $c_r=v^{(r)}=-v^{(r+1)}$ if the edge between $k_r$ and $k_{r+1}$
is of Bob, and $c_r=u^{(r+1)}=-u^{(r)}$ if it is of Alice;
\item $c_0=u^{(1)}$ if the first edge is of Bob or if $m=1$, and $c_0=-v^{(1)}$ if it is of
Alice;
\item $c_m=v^{(m)}$ if the last edge is of Alice or if $m=1$, and $c_m=-u^{(m)}$ if it is of
Bob.
\end{itemize}
Table~\ref{tab:wchain} lists $c_{r-1}$ and $c_r$ for the possible positions of a vertex
$k_r$ on the path. In every case the pair $(c_{r-1},c_r)$ is either
$\bigl(u^{(r)},v^{(r)}\bigr)$ or $\bigl(-v^{(r)},-u^{(r)}\bigr)$, and $w(-v,-u)=w(u,v)$.
Hence, for every $r$,
\begin{equation}\label{eq:wchain}
 w\bigl(u^{(r)},v^{(r)}\bigr)=c_{r-1}c_r+\tfrac12(c_{r-1}-c_r).
\end{equation}
\begin{table}[t]
\centering
\begin{tabular}{llllll}
\hline
vertex & edge before $k_r$ & edge after $k_r$ & $c_{r-1}$ & $c_r$ & from\\
\hline
\rule{0pt}{2.7ex}$r=1=m$     & none  & none  & $u^{(1)}$  & $v^{(1)}$  & second and third item\\
$r=1<m$     & none  & Bob   & $u^{(1)}$  & $v^{(1)}$  & second and first item\\
$r=1<m$     & none  & Alice & $-v^{(1)}$ & $-u^{(1)}$ & second and first item\\
$1<r<m$     & Alice & Bob   & $u^{(r)}$  & $v^{(r)}$  & first item, twice\\
$1<r<m$     & Bob   & Alice & $-v^{(r)}$ & $-u^{(r)}$ & first item, twice\\
$r=m>1$     & Alice & none  & $u^{(m)}$  & $v^{(m)}$  & first and third item\\
$r=m>1$     & Bob   & none  & $-v^{(m)}$ & $-u^{(m)}$ & first and third item\\
\hline
\end{tabular}
\caption{The numbers $c_{r-1}$ and $c_r$ at the vertex $k_r$ of a path with $m$ vertices,
in terms of the labels $u^{(r)}$ of Alice's index and $v^{(r)}$ of Bob's index at this
vertex. The edges of a path alternate between the parties, so these are all the cases. The
last column names the items of the definition of $c_0,\dots,c_m$ that are used. For an edge
of Bob between $k_{r-1}$ and $k_r$ the first item gives $c_{r-1}=v^{(r-1)}=-v^{(r)}$, and
for an edge of Alice between $k_r$ and $k_{r+1}$ it gives $c_r=u^{(r+1)}=-u^{(r)}$.}
\label{tab:wchain}
\end{table}%
The numbers $c_1,\dots,c_{m-1}$ are labels of pairs
and lie in $(-1,1)$. The number $c_0$ is, up to the sign, the label of an index at the first
vertex that is either a singleton, and then $c_0\in\{1,0,-1\}$, or a member of a pair whose
other member is not among the indices of \eqref{eq:aligned}, and then $0<|c_0|<1$; the same
holds for $c_m$ at the last vertex. With $y_r=\sqrt{\omega_{k_r}}$, the part of
\eqref{eq:Phichain} that belongs to the component is $\sum_ry_r^2+y^{\mathsf T}Ty$, where
$T$ is the real symmetric tridiagonal $m\times m$ matrix with
\begin{equation}\label{eq:T}
\begin{gathered}
 T_{rr}=c_{r-1}c_r+\tfrac12(c_{r-1}-c_r)-1+\tfrac12[r=1,\,c_0=0]+\tfrac12[r=m,\,c_m=0],\\
 T_{r,r+1}=\tfrac12\sqrt{1-c_r^2},
\end{gathered}
\end{equation}
and a bracket is $1$ if the conditions in it hold and $0$ otherwise. This is the matrix of
Ref.~\cite[Eq.~(23) of the arXiv version]{PV10}, where $c_0=1$ and $c_m\in\{0,-1\}$; for these two values their
term $\tfrac12(c_m+1)$ at the last vertex equals our $\tfrac12[c_m=0]$. Since $\sum_k\omega_k=1$,
Proposition~\ref{prop:bound} gives for an open chain state
\begin{equation}\label{eq:chainbound}
 \Ibell\;\le\;\Phi-1\;\le\;\max\,\lambda_{\max}(T),
\end{equation}
where $\lambda_{\max}$ is the largest eigenvalue and the maximum is over the components of
the graph.

\begin{lemma}\label{lem:chains}
Let $1\le m\le11$, $c_0,c_m\in\{1,0,-1\}$ and $c_1,\dots,c_{m-1}\in[-1,1]$. Then every
eigenvalue of the matrix $T$ of \eqref{eq:T} is at most $\eta:=\tfrac14-10^{-4}$.
\end{lemma}

\begin{proof}[Proof of Theorem~\ref{thm:chains}(a)]
By \eqref{eq:chainbound} it is enough to show $\lambda_{\max}(T)\le\eta$ for a path with
$m\le11$ vertices. If $c_0$ and $c_m$ are in $\{1,0,-1\}$, this is Lemma~\ref{lem:chains}.
If $0<|c_0|<1$, note that $c_0$ enters $T$ only through $T_{11}$, where the first bracket
vanishes, and that $T_{11}$ is then an affine function of $c_0$. So $T$ is a convex
combination of the two matrices with $c_0=1$ and $c_0=-1$. The same holds for $c_m$, and
the largest eigenvalue of a convex combination of symmetric matrices is at most the largest
of their largest eigenvalues.
\end{proof}

\subsection{\texorpdfstring{Proof of Lemma~\ref{lem:chains}}{Proof of Lemma 12}: the second certificate}

Let $d(c,c')=cc'+\tfrac12(c-c')-1$, as in Ref.~\cite[Eq.~(4)]{Pauwels}. For a real symmetric
tridiagonal $m\times m$ matrix $T$ put $\delta_1=\eta-T_{11}$ and
$\delta_{r+1}=\eta-T_{r+1,r+1}-T_{r,r+1}^2/\delta_r$. If $\delta_1,\dots,\delta_{m-1}>0$ and
$\delta_m\ge0$, then for every real vector $y$
\begin{equation*}
 y^{\mathsf T}(\eta-T)\,y=\sum_{r=1}^{m-1}\delta_r\Bigl(y_r-\frac{T_{r,r+1}}{\delta_r}\,
 y_{r+1}\Bigr)^2+\delta_m\,y_m^2\;\ge\;0,
\end{equation*}
so that all eigenvalues of $T$ are at most $\eta$. For the matrix \eqref{eq:T} with $m\ge2$,
\begin{equation}\label{eq:pivots}
 \delta_1=\eta-d(c_0,c_1)-\tfrac12[c_0=0],\qquad
 \delta_{r+1}=\eta-d(c_r,c_{r+1})-\frac{1-c_r^2}{4\delta_r}-\tfrac12[r+1=m,\,c_m=0].
\end{equation}
The file \file{chains\_n11.json} contains, for each $c_0\in\{1,0,-1\}$ and each
$r=1,\dots,10$, positive rational numbers $L_r(g_k)$ with denominator $2^{32}$ at the grid
points $g_k=-1+k/64$, $k=0,\dots,128$. Let $\ell_r$ be the continuous function on $[-1,1]$
that is affine on every interval $[g_k,g_{k+1}]$ and takes the values $L_r(g_k)$ at the grid
points; it is positive and depends on $c_0$. The program \file{verify\_chain\_cert.py}
checks that the numbers are positive and, for each $c_0$, the following four statements. It
uses only integers and rational numbers.
\begin{itemize}
\item[(C1)] $L_1(g_k)\le\eta-d(c_0,g_k)-\tfrac12[c_0=0]$ for all $k$.
\item[(C2)] For $r=1,\dots,9$, all $k$ and all $c\in[-1,1]$:
 \begin{equation*}
 \eta-d(c,g_k)-\frac{1-c^2}{4\ell_r(c)}\;\ge\;L_{r+1}(g_k).
 \end{equation*}
\item[(C3)] For $r=1,\dots,10$, each $c'\in\{1,0,-1\}$ and all $c\in[-1,1]$:
 \begin{equation*}
 \eta-d(c,c')-\tfrac12[c'=0]-\frac{1-c^2}{4\ell_r(c)}\;\ge\;0.
 \end{equation*}
\item[(C4)] $d(c_0,c_1)+\tfrac12[c_0=0]+\tfrac12[c_1=0]\le\eta$ for each
 $c_1\in\{1,0,-1\}$.
\end{itemize}
Lemma~\ref{lem:chains} follows from these statements. For $m=1$ it is (C4). Let $m\ge2$. We
show $\delta_r\ge\ell_r(c_r)>0$ for $1\le r\le m-1$ by induction. By \eqref{eq:pivots},
$\delta_1$ is an affine function of $c_1$ which by (C1) is at least $L_1$ at the grid points,
hence at least $\ell_1$ on $[-1,1]$. If $r\le m-2$ and $\delta_r\ge\ell_r(c_r)>0$, then by
\eqref{eq:pivots}
\begin{equation*}
 \delta_{r+1}\;\ge\;\eta-d(c_r,c_{r+1})-\frac{1-c_r^2}{4\ell_r(c_r)} .
\end{equation*}
The right-hand side is affine in $c_{r+1}$ and, by (C2), at least $L_{r+1}$ at the grid
points, hence at least $\ell_{r+1}(c_{r+1})$. In the same way
\begin{equation*}
 \delta_m\;\ge\;\eta-d(c_{m-1},c_m)-\tfrac12[c_m=0]-\frac{1-c_{m-1}^2}{4\ell_{m-1}(c_{m-1})}\;\ge\;0
\end{equation*}
by (C3) with $r=m-1\le10$.

The statements (C2) and (C3) concern all $c\in[-1,1]$ and are checked interval by interval.
On $[g_j,g_{j+1}]$ write $c=g_j+\xi/64$ with $0\le\xi\le1$. There $\ell_r$ is a positive
affine function of $\xi$, and the inequality multiplied by $4\ell_r(c)$ takes the form
$q_0+q_1\xi+q_2\xi^2\ge0$ with rational $q_0,q_1,q_2$. The program clears the denominators
and accepts if $q_0\ge0$, $q_0+q_1+q_2\ge0$ and, when $q_2>0$ and $0<-q_1<2q_2$, so that the
parabola has its minimum inside the interval, also $4q_0q_2\ge q_1^2$.

\emph{Result.} All $3870$ numbers of the certificate are positive, and the $387$
inequalities of (C1), the $445\,824$ and $11\,520$ quadratic inequalities that make up (C2)
and (C3), and the nine inequalities of (C4) hold. The check takes about one second. The
SHA-256 digest of the certificate file ($42\,691$ bytes) is
\begin{equation*}
\texttt{d2bedc4a36fd57b2544576a5b5a25d3be85ee4107fcd247eb7968e1daf9b08e8}.
\end{equation*}
The certificate was produced by a separate program, \file{gen\_chain\_cert.py}, which runs
the recursion behind (C1) and (C2) in floating point and rounds the results down; it shares
no code with the verifier. As an indication of how much room is left, a local optimisation
of the parameters in floating point (program \file{sanity\_numeric.py}) finds an open chain
with eleven vertices and value $\tfrac14-1.45\times10^{-4}$, with $c_0=1$ and $c_{11}=0$.

\subsection{A strategy with twelve Schmidt coefficients}

For part~(b) of Theorem~\ref{thm:chains} take the local spaces $\mathbb{C}^{12}$ with the
basis vectors $\ket1,\dots,\ket{12}$, the state proportional to
$\sum_k\lambda_k\ket k\ket k$ with
\begin{equation*}
 (\lambda_1,\dots,\lambda_{12})
 =(196,\,300,\,396,\,488,\,579,\,668,\,757,\,846,\,931,\,1000,\,998,\,891),
\end{equation*}
and the numbers $c_r=(1-\kappa_r^2)/(1+\kappa_r^2)$, $r=1,\dots,11$, with
\begin{equation*}
 (\kappa_1,\dots,\kappa_{11})=\Bigl(\tfrac6{31},\,\tfrac9{41},\,\tfrac3{13},\,\tfrac5{21},\,
 \tfrac8{33},\,\tfrac{15}{61},\,\tfrac14,\,\tfrac14,\,\tfrac6{23},\,\tfrac{16}{53},\,
 \tfrac9{19}\Bigr),
\end{equation*}
so that $\sqrt{1-c_r^2}=2\kappa_r/(1+\kappa_r^2)$ is rational. For odd $r$ the vectors
$\ket r$ and $\ket{r+1}$ form a pair of Bob with $Z_B\ket r=c_r\ket r$; for even $r$ they
form a pair of Alice with $Z_A\ket{r+1}=c_r\ket{r+1}$; the vectors $\ket1$ and $\ket{12}$
are singletons of Alice with the labels $1$ and $0$, and $X_A\ket{12}=\ket{12}$. By
Lemma~\ref{lem:basis}, with $X$ exchanging the two vectors of each pair up to the factor
$\sqrt{1-c_r^2}$, this fixes $A_1,A_2,B_1,B_2$. The observable $W_A$ exchanges the two
vectors of each pair of Bob, and $W_B$ those of each pair of Alice, with $W_B\ket1=\ket1$
and $W_B\ket{12}=\ket{12}$. In the notation of \eqref{eq:T} this is the chain with $m=12$,
$c_0=1$ and $c_{12}=0$, the family with $c_n=0$ of Ref.~\cite{PV10} (for even $n$ both ends
are singletons of Alice there as well; for odd $n$ the end with label $0$ is a singleton of
Bob), at a rational point
close to its numerical optimum $\tfrac14+6.44\times10^{-5}$ (program
\file{sanity\_numeric.py}). The six projectors have rational entries. The file
\file{lower\_bound\_strategy\_d12.json} lists them, and \file{verify\_strategy.py} checks
that they are projectors and evaluates \eqref{eq:I} in exact arithmetic: the value is
$\tfrac14+6.14\times10^{-5}$ after rounding, and it is larger than $\tfrac14+6\times10^{-5}$.

\emph{Closed chains.} Theorem~\ref{thm:chains}(a) does not cover the aligned states whose
graph contains a cycle or two vertices joined by two edges. A bound below $1/4$ cannot hold
for them, because some of them belong to strategies whose value is exactly $1/4$. The
strategy \eqref{eq:strategy} is of this kind: its two vertices are joined by two edges. For
a cycle, the edges alternate between the parties, so the number $n$ of vertices is even.
Take $n$ pairwise distinct indices for each party, give all pairs the parameter
$a_*=\sqrt3/2$, with the labels $(u,v)=(a_*,a_*)$ and $(-a_*,-a_*)$ alternating along the
cycle, and take the coefficients $\lambda_k=n^{-1/2}$. Let $W_B$ exchange $f_{j_k}$ and
$f_{j_l}$ whenever the vertices $k$ and $l$ are joined by an edge of Alice, and let $W_A$
exchange $e_{i_k}$ and $e_{i_l}$ whenever they are joined by an edge of Bob. These are
Hermitian operators with square $\one$, and $2X_A$ and $2X_B$ exchange the two vectors of
each pair, so $\ket\psi\in\mathcal K$ and both operators in \eqref{eq:equality} permute the
$n$ terms of $\ket\psi$. Each party has a single Jordan angle. By
Proposition~\ref{prop:equality} this strategy on $\mathbb{C}^n\otimes\mathbb{C}^n$, with the
six projectors $A_1,A_2,\tfrac12(\one+W_A)$, $B_1,B_2,\tfrac12(\one+W_B)$, has the value
$1/4$ exactly; it is a value of $\Ibell$, and not only of the bound $\Phi-1$. For
aligned states with cycles and fewer than twelve Schmidt coefficients the bound $1/4$ is
Theorem~\ref{thm:dimeleven}(b). A local search in floating point for the largest eigenvalue of the matrix
that replaces $T$ for a cycle, which is the bound $\Phi-1$ of
Proposition~\ref{prop:bound}, found no value above $1/4$ for cycles with up to ten vertices
(program \file{sanity\_numeric.py}). Theorem~\ref{thm:gap} in the next section proves the
bound $1/4$ for the cycles, of any length, whose parameters are not too small.

\section{Strategies with a spectral gap}\label{sec:gap}

Theorem~\ref{thm:single} allows one Jordan angle per party, of any size, and the example of
Section~\ref{sec:discussion} shows that Proposition~\ref{prop:bound} does not give the bound
$1/4$ for two arbitrary angles. It does give it for any number of angles, provided that
they are not too large. For a Hermitian operator $Z$ let $\operatorname{gap}(Z)$ be the
smallest absolute value of an eigenvalue of $Z$, and define the angles
$\vartheta_0<\vartheta_1$ in $(0,\pi/2)$ by
\begin{equation}\label{eq:thetas}
 \cos\vartheta_0=\Bigl(\frac{\sqrt3}{2}-\frac14\Bigr)^{1/2}\approx0.7849,\qquad
 \cos\vartheta_1=\frac{3^{1/4}}{2}\approx0.6580,
\end{equation}
so that $\vartheta_0\approx38.29^\circ$ and $\vartheta_1\approx48.85^\circ$. For projectors
$A_1,A_2$ and an angle $\vartheta$, the condition $\operatorname{gap}(Z_A)\ge\cos\vartheta$
says that every Jordan angle of the pair $(A_1,A_2)$ is at most $\vartheta$ and that $Z_A$
has no eigenvalue $0$. Since $(A_2-A_1)^2=\one-Z_A^2$ by \eqref{eq:anticomm}, it is
equivalent to $\|A_1-A_2\|\le\sin\vartheta$ in operator norm. Here
$\sin\vartheta_0=(5/4-\sqrt3/2)^{1/2}\approx0.6197$ and
$\sin\vartheta_1=(1-\sqrt3/4)^{1/2}\approx0.7530$, while the strategy \eqref{eq:strategy} has
$\|A_1-A_2\|=\|B_1-B_2\|=1/2$.

\begin{theorem}\label{thm:gap}
Consider a strategy in arbitrary finite dimensions in which $A_1,A_2,B_1,B_2$ are
projectors, while $A_3$, $B_3$ and the state are arbitrary. Then $\Ibell\le1/4$ in each of
the following cases:
\begin{itemize}
\item[(a)] $\operatorname{gap}(Z_A)+\operatorname{gap}(Z_B)\ge3^{1/4}$; in particular, if
$\operatorname{gap}(Z_A)\ge\cos\vartheta_1$ and $\operatorname{gap}(Z_B)\ge\cos\vartheta_1$;
\item[(b)] every non-zero eigenvalue of $Z_A$ and of $Z_B$ has absolute value at least
$\cos\vartheta_0$;
\item[(c)] $\operatorname{gap}(Z_B)\ge\cos\vartheta_0$, with no condition on $A_1,A_2$; or
$\operatorname{gap}(Z_A)\ge\cos\vartheta_0$, with no condition on $B_1,B_2$.
\end{itemize}
\end{theorem}

\begin{corollary}\label{cor:gap}
In every strategy with value $\Ibell>1/4$ in which $A_1,A_2,B_1,B_2$ are projectors, in any
finite dimension,
\begin{equation*}
 \|A_1-A_2\|>\sin\vartheta_0\qquad\text{and}\qquad\|B_1-B_2\|>\sin\vartheta_0 .
\end{equation*}
Equivalently, each of $Z_A$ and $Z_B$ has an eigenvalue in the open interval
$(-\cos\vartheta_0,\cos\vartheta_0)$.
\end{corollary}

There is no assumption on the number of Jordan angles, on the state or on the dimension.
In part~(c) only one party is restricted. Part~(b) restricts both parties but allows the
eigenvalue $0$, and part~(a) has a smaller constant. The corollary is part~(c) applied to
each party.

\begin{proof}[Proof of Theorem~\ref{thm:gap}]
For real $u\neq0$ put
\begin{equation}\label{eq:H}
 H(u)=\frac58-\frac{u^2}{2}-\frac u2+\frac{\sqrt3}{4}\operatorname{sgn}(u).
\end{equation}
For $0<a\le1$ we have $H(a)=H(1)+\tfrac12(1-a)(a+2)$ with
$H(1)=\tfrac{\sqrt3}{4}-\tfrac38>0$, and $H(-a)=\tfrac58-\tfrac{\sqrt3}{4}+\tfrac12a(1-a)>0$.
Expanding both sides one finds, for $u,v\neq0$ and for $0<a<1$,
\begin{align}
 w(u,v)+H(u)+H(-v)&=\frac54-\frac{(u-v)^2}{2}
    +\frac{\sqrt3}{4}\bigl(\operatorname{sgn}u-\operatorname{sgn}v\bigr),\label{eq:I1}\\
 H(a)H(-a)-\frac{1-a^2}{4}&=\frac14\,(a-a_*)^2\bigl((a+a_*)^2-1\bigr),\label{eq:I2}
\end{align}
where $a_*=\sqrt3/2$. By \eqref{eq:I2}, $H(a)H(-a)\ge s_a^2/4$ whenever $a\ge1-a_*$, and
$1-a_*<0.134$.

The value is linear in the state and the hypotheses concern only the measurements, so we
may assume that the state is pure and use Proposition~\ref{prop:bound}. If $a\ge1-a_*$ is
the parameter of a pair of Alice, the multiplier $t=2H(a)/s_a$ gives in \eqref{eq:weights}
the weight $H(a)$ at the label $a$ and the weight $s_a^2/(4H(a))\le H(-a)$ at the label
$-a$. If $b\ge1-a_*$ is the parameter of a pair of Bob, the multiplier $r=2H(-b)/s_b$ gives
the weight $H(-b)$ at the label $b$ and the weight $s_b^2/(4H(-b))\le H(b)$ at the label
$-b$. The singletons with the labels $\pm1$ have the weight $0<H(\pm1)$. Hence, for all
non-zero labels whose pairs have parameters at least $1-a_*$,
\begin{equation}\label{eq:wH}
 \alpha_i\le H(u_i),\qquad\gamma_j\le H(-v_j),
\end{equation}
and by \eqref{eq:I1} the cell $w(u_i,v_j)+\alpha_i+\gamma_j$ of \eqref{eq:dual} is at most
the right-hand side of \eqref{eq:I1} with $u=u_i$, $v=v_j$.

(a) Put $g_A=\operatorname{gap}(Z_A)$ and $g_B=\operatorname{gap}(Z_B)$. Since
$g_A,g_B\le1$ and $g_A+g_B\ge3^{1/4}$, both are at least $3^{1/4}-1>1-a_*$. So no label is
$0$ and \eqref{eq:wH} holds for all labels. If $u_i$ and $v_j$ have the same sign, the
right-hand side of \eqref{eq:I1} is at most $5/4$. If $u_i<0<v_j$, it is at most
$5/4-\sqrt3/2$. If $v_j<0<u_i$, then $u_i-v_j\ge g_A+g_B\ge3^{1/4}$, so
$\tfrac12(u_i-v_j)^2\ge\sqrt3/2$ and it is at most $5/4$.

(b) Since $\cos^2\vartheta_0=\sqrt3/2-1/4>\sqrt3/4=\cos^2\vartheta_1$, the cells with two
non-zero labels are covered by the argument of~(a): the non-zero labels have absolute value
at least $\cos\vartheta_0>1-a_*$, and $u_i-v_j\ge2\cos\vartheta_0>3^{1/4}$ when
$v_j<0<u_i$. A label $0$ belongs to a singleton, whose weight is $1/2$. The remaining
cells are therefore at most
\begin{align*}
 w(0,v)+\tfrac12+H(-v)&=\tfrac98-\tfrac12v^2-\tfrac{\sqrt3}{4}\operatorname{sgn}v,\\
 w(u,0)+H(u)+\tfrac12&=\tfrac98-\tfrac12u^2+\tfrac{\sqrt3}{4}\operatorname{sgn}u,\\
 w(0,0)+\tfrac12+\tfrac12&=1 .
\end{align*}
The first expression is at most $5/4$ if $v>0$, and for $v<0$ exactly when
$v^2\ge\sqrt3/2-1/4=\cos^2\vartheta_0$; the second is at most $5/4$ if $u<0$, and for
$u>0$ exactly when $u^2\ge\cos^2\vartheta_0$.

(c) Write $\nu=\cos\vartheta_0$, so that $\nu^2=\sqrt3/2-1/4$, and suppose
$\operatorname{gap}(Z_B)\ge\nu$. Then every label of Bob satisfies $\nu\le|v_j|\le1$, and
$\gamma_j\le H(-v_j)$ by \eqref{eq:wH}. For $-1\le u\le1$ put
\begin{equation}\label{eq:alphastar}
 \alpha^*(u)=\min_{\nu\le|v|\le1}\Bigl[\frac54-w(u,v)-H(-v)\Bigr]
  =\frac58-\frac u2-\frac{u^2}{2}
   +\min_{\nu\le|v|\le1}\Bigl[\frac{(v-u)^2}{2}+\frac{\sqrt3}{4}\operatorname{sgn}v\Bigr].
\end{equation}
If $\alpha_i\le\alpha^*(u_i)$ for every label of Alice, then every cell of \eqref{eq:dual}
is at most $5/4$. On each of the intervals $[\nu,1]$ and $[-1,-\nu]$ the minimum in
\eqref{eq:alphastar} is attained at the point nearest to $u$. For $|u|\ge\nu$ this gives
$\alpha^*(u)=H(u)$: the nearest point of the interval that contains $u$ is $u$ itself, and
the other interval gives a larger value, trivially for $u\le-\nu$, and for $u\ge\nu$ because
$(u+\nu)^2\ge4\nu^2>\sqrt3$. For $0\le a<\nu$ the nearest points are $\pm\nu$, and with
$\tfrac58-\tfrac{\sqrt3}{4}+\tfrac12\nu^2=\tfrac12$ one finds
\begin{equation}\label{eq:alphasmall}
 \alpha^*(-a)=\tfrac12-a\bigl(\nu-\tfrac12\bigr),\qquad
 \alpha^*(a)=\min\Bigl\{\tfrac12+a\bigl(\nu-\tfrac12\bigr),\
   \tfrac12+\tfrac{\sqrt3}{2}-a\bigl(\nu+\tfrac12\bigr)\Bigr\}.
\end{equation}
In $\alpha^*(-a)$ and in the first entry of the minimum the point is $-\nu$; in the second
entry it is $\nu$. (For $u=-a$ the point $\nu$ gives more than the point $-\nu$, by
$\sqrt3/2+2a\nu$.) All these numbers are positive, because $\nu(\nu-\tfrac12)<\tfrac12$ and
$\nu(\nu+\tfrac12)<\tfrac12+\tfrac{\sqrt3}{2}$.

It remains to see that the weights of Alice can be chosen below $\alpha^*$. A singleton
with the label $0$ has the weight $\tfrac12=\alpha^*(0)$, and the singletons with the labels
$\pm1$ have the weight $0<H(\pm1)=\alpha^*(\pm1)$. For a pair with parameter $a$ it is enough
that $\alpha^*(a)\,\alpha^*(-a)\ge s_a^2/4$, because then the multiplier
$t=2\alpha^*(a)/s_a$ gives the weights $\alpha^*(a)$ and
$s_a^2/(4\alpha^*(a))\le\alpha^*(-a)$. For $a\ge\nu$ this is \eqref{eq:I2}. For $a<\nu$ put
$\delta=\nu-\tfrac12\in(0,\tfrac12)$; then
\begin{align*}
 \bigl(\tfrac12+a\delta\bigr)\bigl(\tfrac12-a\delta\bigr)-\tfrac14(1-a^2)
   &=a^2\bigl(\tfrac14-\delta^2\bigr)\ \ge0,\\
 \bigl(\tfrac12+\tfrac{\sqrt3}{2}-a(\nu+\tfrac12)\bigr)\bigl(\tfrac12-a\delta\bigr)
   -\tfrac14(1-a^2)
   &=\nu^2a^2-\Bigl[\nu\bigl(1+\tfrac{\sqrt3}{2}\bigr)-\tfrac{\sqrt3}{4}\Bigr]a
     +\tfrac{\sqrt3}{4}.
\end{align*}
The quadratic polynomial in $a$ on the last right-hand side has the discriminant
$\tfrac78\sqrt3-\tfrac14-\bigl(\tfrac{\sqrt3}{2}+\tfrac34\bigr)\nu$, which is negative because
$\bigl(\tfrac{\sqrt3}{2}+\tfrac34\bigr)^2\nu^2-\bigl(\tfrac78\sqrt3-\tfrac14\bigr)^2
=(29\sqrt3-50)/32>0$. So this polynomial is positive for all $a$. Since
$1/2-a\delta>0$, the product $\alpha^*(a)\,\alpha^*(-a)$, in which $\alpha^*(a)$ is the
smaller of the two first factors, is at least $s_a^2/4$. This proves the first statement
of~(c). The second one follows by exchanging the roles of the parties: because
$w(u,v)=w(-v,-u)$, if $\alpha_i\le H(u_i)$ for all labels of Alice, then every cell is at
most $5/4$ as soon as $\gamma_j\le\alpha^*(-v_j)$ for all labels of Bob, and the conditions
on Bob's singletons and pairs are the ones just verified.

In each case Proposition~\ref{prop:bound} gives $1+\Ibell\le5/4$.
\end{proof}

\begin{proof}[Proof of Corollary~\ref{cor:gap}]
If $\|B_1-B_2\|\le\sin\vartheta_0$, then $Z_B^2=\one-(B_2-B_1)^2\ge\cos^2\vartheta_0$, that
is, $\operatorname{gap}(Z_B)\ge\cos\vartheta_0$, and Theorem~\ref{thm:gap}(c) gives
$\Ibell\le1/4$. The same holds for Alice.
\end{proof}

\emph{Verification.} The proof uses identities between polynomials with coefficients in
$\mathbb{Q}(\sqrt3)$ and $\mathbb{Q}(\sqrt3,\nu)$, and the signs of a few numbers of these
fields. All of them, and the decimal values quoted so far in this section, are recomputed in
exact arithmetic by the program \file{verify\_gap\_theorem.py}. With the option
\file{-{}-selftest} it confirms that its checks fail when the constants $\sqrt3/4$ and $\nu^2$
are replaced by nearby numbers. It does not check the logic of the proof. The program
\file{gap\_theorem\_check.py} tests the theorem in floating point. For $60$ random pairs
$B_1,B_2$ with $\operatorname{gap}(Z_B)\ge\cos\vartheta_0$ on spaces of dimension at most
seven, a see-saw iteration over $A_1,A_2,A_3,B_3$ and the state finds no value above
$1/4+10^{-15}$; in these dimensions the value is at most $1/4$ for all measurements, by Theorem~\ref{thm:dimeleven}, so
this tests the proof only weakly. With the projectors $B_1,B_2$ of the strategy of
Section~\ref{sec:chains} in dimension twelve, which violate the hypothesis, the same
iteration returns $1/4+6.4\times10^{-5}$. A sharper test is described at the end of this
section.

\emph{Relation to the scalar certificate.} The weights \eqref{eq:wH} are values of one
function, $H(u)$ for Alice and $H(-v)$ for Bob, with $H(a)H(-a)\ge(1-a^2)/4$. This is the
form of the certificate of Ref.~\cite[Theorems~7.1 and~7.2]{Coladangelo}, where a concave
function
on the whole interval $[-1,1]$ gives the optimal bound for all strategies. Here the
function \eqref{eq:H} is explicit, has a jump at $0$ and is used only for labels that stay
away from $0$. The label $0$ has the weight $1/2$ in part~(b), and in part~(c) the
unrestricted party has the weights $\alpha^*$ of \eqref{eq:alphastar}, which are defined on
$[-1,1]$ and agree with $H$ for $|u|\ge\nu$. The bound is the value $1/4$ of two qubits.
With the bound $5/4$ a function with the two properties above cannot exist on all of
$[-1,1]$, since strategies with value above $1/4$ exist.
For chains with a constant label, Ref.~\cite[Sec.~II\,B]{Pauwels} notes the bound $1/4$ and
that a larger value requires the labels to vary along the chain;
Corollary~\ref{cor:gap} says how far from $\pm1$ the labels of each party have to reach, in
any strategy.

\emph{Which labels are needed.} In \eqref{eq:dual} only the cells with $p_{ij}\neq0$
enter. For a pure state the proof therefore gives Theorem~\ref{thm:gap} also when its
hypotheses are imposed only on the labels $u_i$ with $R_i>0$ and $v_j$ with $C_j>0$; the
multipliers of the other pairs do not matter. For the aligned states of
Section~\ref{sec:chains} these are the labels at the vertices of the graph. In particular,
consider an aligned state whose graph has no component that is a path: it consists of
cycles and of pairs of vertices joined by two edges, with any number of vertices. All its
labels belong to pairs, so its value is at most $1/4$ if the parameters of all edges of
one party are at least $\cos\vartheta_0$, by part~(c), or if the parameters of all edges
are at least $\cos\vartheta_1$, by part~(a). This covers a neighbourhood of the closed
chains with value $1/4$ described at the end of Section~\ref{sec:chains}, whose parameters
are all equal to $a_*>\cos\vartheta_0$, and the neighbourhood does not shrink as the number
of vertices grows. Cycles whose parameters satisfy neither~(a) nor~(c) are not covered by
Theorem~\ref{thm:gap}; Theorem~\ref{thm:labels} covers some of them, and for those with at most ten
vertices the bound $1/4$ is Theorem~\ref{thm:dimeleven}(b).

\emph{On the constants.} In the strategy of Section~\ref{sec:chains} with value above
$1/4$ the operators $Z_A$ and $Z_B$ are diagonal with rational entries. The eigenvalues of
$Z_B$ are $\pm c_r$ with $r$ odd; none is $0$ and the smallest absolute value is
$c_{11}=140/221\approx0.6335$. The eigenvalues of $Z_A$ are $1$, $0$ and $\pm c_r$ with $r$
even, and the non-zero ones have absolute value at least
$c_{10}=2553/3065\approx0.8330>\cos\vartheta_0$ (program \file{verify\_gap\_theorem.py}).
In that strategy $\|B_1-B_2\|=171/221\approx0.7738$. Hence in parts~(b) and~(c) the
constant $\cos\vartheta_0$ cannot be replaced by $140/221$ or by a smaller number, and in
part~(c) it is not enough that the non-zero eigenvalues of the restricted party are large.

The room is smaller than this. The file \file{lower\_bound\_strategy\_d30.json} contains a
rational strategy of the same family with $30$ vertices, built by the same rules, whose
value is above $1/4+4\times10^{-5}$ (program \file{verify\_strategy.py}). Its $Z_B$ has no
eigenvalue $0$ and its eigenvalues have absolute value at least $21/29\approx0.7241$; the
non-zero eigenvalues of its $Z_A$ have absolute value at least $440/521\approx0.8445$; and
$\|B_1-B_2\|=20/29\approx0.6897$ (program \file{verify\_gap\_theorem.py}). Hence in
parts~(b) and~(c) the constant $\cos\vartheta_0\approx0.7849$ cannot be replaced by $21/29$
or by a smaller number, and in Corollary~\ref{cor:gap} the number
$\sin\vartheta_0\approx0.6197$ cannot be replaced by $20/29$ or by a larger number.

We do not know the best constants. The rest of this paragraph, except its last sentence, is
floating point. Longer
chains of the same family leave less room in~(b) and~(c). Consider the chains with an even
number $m$ of vertices, $c_0=1$ and $c_m=0$, in which all parameters of Bob are at least a
number $b_0$; then $\operatorname{gap}(Z_B)\ge b_0$, and $Z_A$ has the eigenvalue $0$.
The program \file{gap\_theorem\_check.py}, with the argument \file{chains}, maximises the
value over the labels and evaluates \eqref{eq:I} for the resulting strategy. The largest
$b_0$ for which it finds a value above $1/4$ is about $0.655$ for $m=12$, $0.711$ for $m=20$
and $0.727$ for $m=30$. For $b_0=\cos\vartheta_0$ the values it finds are below $1/4$,
by $3.3\times10^{-3}$, $1.6\times10^{-3}$ and $8.4\times10^{-4}$, as Theorem~\ref{thm:gap}
requires. In the other direction, multipliers that depend only on the parameter of the
pair, optimised on grids of parameters (program \file{universal\_multipliers.py}), keep all
cells at most $5/4$ down to about $0.76$ in place of $\cos\vartheta_0$ in~(b) and~(c), and
down to about $0.52$ in place of $\cos\vartheta_1$ in the second statement of~(a). A grid
contains only finitely many labels, so these two numbers are indications and not bounds. For the second
statement of~(a) the next section proves the constant $0.518$, and shows that $0.517$ is not sufficient.

\section{Labels that a value above \texorpdfstring{$1/4$}{1/4} requires}\label{sec:labels}

\subsection{The result}

In the strategy \eqref{eq:strategy} the labels of both parties are $\pm a_*$. The next theorem shows
that a value above $1/4$ requires more: both parties need labels close to $\pm a_*$, and at least one
of them needs also a label of absolute value below $0.518$.

\pagebreak[0]\begin{samepage}
\begin{theorem}\label{thm:labels}
Consider a strategy in arbitrary finite dimensions in which $A_1,A_2,B_1,B_2$ are projectors, while
$A_3$, $B_3$ and the state are arbitrary. Then $\Ibell\le1/4$ in each of the following cases:
\begin{itemize}
\item[(a)] $\operatorname{gap}(Z_A)\ge0.518$ and $\operatorname{gap}(Z_B)\ge0.518$;
\item[(b)] no eigenvalue of $Z_A$ has its absolute value in the open interval $(0.849,0.909)$, with no
condition on $B_1,B_2$; or no eigenvalue of $Z_B$ has, with no condition on $A_1,A_2$.
\end{itemize}
\end{theorem}
\end{samepage}

The interval in~(b) contains $a_*\approx0.866$. Hence in every strategy with value above $1/4$ in
which $A_1,A_2,B_1,B_2$ are projectors, Jordan's lemma gives for each party a two-dimensional block
whose angle is between $24.6^\circ$ and $32^\circ$, that is, close to the angle $\pi/6$ of the
two-qubit strategy. In~(b), and in Theorem~\ref{thm:gap}(c), the two operators without a condition need not
be projectors, because the value is affine in each of them.
Part~(a) of Theorem~\ref{thm:gap} follows from part~(a) of the present theorem and
from Theorem~\ref{thm:gap}(c), because $3^{1/4}-0.518>\cos\vartheta_0$. Parts~(b) and~(c) of
Theorem~\ref{thm:gap} are not contained in it: they allow both parties to have labels in the interval
of~(b), and in addition the label $0$ or, for one party, any other labels. The constants of
Theorem~\ref{thm:labels} are close to the best ones.

\begin{proposition}\label{prop:sharp}
There are three strategies in finite dimension, with projective measurements and with value above
$1/4$, that have the following properties:
\begin{itemize}
\item[(a)] in the first, $\operatorname{gap}(Z_A)\ge0.517$ and $\operatorname{gap}(Z_B)\ge0.517$;
\item[(b)] in the second, all eigenvalues of $Z_B$ have absolute value at most $0.8495$;
\item[(c)] in the third, no eigenvalue of $Z_B$ has its absolute value in the interval
$(0.848,0.9075)$.
\end{itemize}
\end{proposition}

So in Theorem~\ref{thm:labels}(a) the number $0.518$ cannot be lowered to $0.517$. In
Theorem~\ref{thm:labels}(b) the lower end of the interval cannot be raised to $0.8495$, and the upper
end cannot be lowered to $0.9075$.

For $0\le x\le1$ put
\begin{equation}\label{eq:Hpm}
 H_\pm(x)=\frac58\pm\frac{\sqrt3}4-\frac{x^2}2\mp\frac x2 .
\end{equation}
For $x>0$ these are the values $H(x)$ and $H(-x)$ of the function \eqref{eq:H}. So by \eqref{eq:I1}
and \eqref{eq:I2}, and by continuity where a variable is $0$ or $1$,
\begin{align}
 w(x,b)+H_+(x)+H_-(b)&=w(-x,-b)+H_-(x)+H_+(b)=\tfrac54-\tfrac12(x-b)^2,\label{eq:J1}\\
 H_+(b)\,H_-(b)-\tfrac14(1-b^2)&=g(b):=\tfrac14(b-a_*)^2\bigl((b+a_*)^2-1\bigr),\label{eq:J2}
\end{align}
and $g(b)\ge0$ for $b\ge1-a_*$, where $1-a_*<0.134$. As in the proof of Theorem~\ref{thm:gap} it is
enough to consider a pure state and to use Proposition~\ref{prop:bound}. We look for numbers $\alpha_i$
for the labels of Alice and $\gamma_j$ for those of Bob for which all the cells
$w(u_i,v_j)+\alpha_i+\gamma_j$ are at most $5/4$ and which satisfy the following conditions. For a pair
of Alice $\alpha_i$ and $\alpha_{i'}$ are positive and $\alpha_i\alpha_{i'}\ge\frac14(1-u_i^2)$. For a
singleton $\alpha_i\ge\frac12$ if its label is $0$, and $\alpha_i\ge0$ if its label is $1$ or $-1$. The
same holds for $\gamma_j$ and $v_j$. Such numbers prove $\Ibell\le1/4$, because there are multipliers
whose weights \eqref{eq:weights} are not larger.

\subsection{Both parties with labels of absolute value at least \texorpdfstring{$0.518$}{0.518}}

\begin{proof}[Proof of Theorem~\ref{thm:labels}(a)]
Let $a_0=0.518$, $x_1=0.7925$, $x_2=0.8582$, $\mu=0.0489$, and
\begin{equation*}
 t_0=H_-(a_0)+\mu,\qquad t_1=H_-(x_1)+\tfrac12(x_2-x_1)^2 .
\end{equation*}
We use three affine functions for the positive label of a pair,
\begin{gather*}
 L_0(a)=\tfrac58-\tfrac12a_0^2+\bigl(a_0-\tfrac12\bigr)a,\qquad
 L_1(a)=\tfrac54-t_0-w(a,a_0),\qquad L_2(a)=\tfrac54-t_1-w(a,x_1),
\end{gather*}
and two for the negative one: $T_1$, with $T_1(a_0)=t_0$ and $T_1(x_1)=t_1$, and the tangent
$T_2(a)=H_-(a)+\tfrac12(a-x_2)^2$ of $H_-$ at $x_2$, for which $T_2(x_1)=t_1$. For $a_0\le a\le1$ put
\begin{equation*}
 \alpha_+(a)=\begin{cases}\min\{L_0,L_1,L_2\}(a)&(a\le x_2),\\ H_+(a)&(a\ge x_2),\end{cases}\qquad
 \alpha_-(a)=\begin{cases}T_1(a)&(a\le x_1),\\ T_2(a)&(x_1\le a\le x_2),\\ H_-(a)&(a\ge x_2).\end{cases}
\end{equation*}
A pair of Alice with the parameter $a$ gets the numbers $\alpha_\pm(a)$ at the labels $\pm a$, a pair
of Bob with the parameter $b$ gets $\alpha_\pm(b)$ at the labels $\mp b$, and the singletons, whose
labels are $\pm1$, get $0$. The proof uses the following inequalities between numbers in
$\mathbb{Q}(\sqrt3)$:
\begin{gather}
 (2x_1-x_2-a_0)^2\le2\mu\le(x_2-a_0)^2,\qquad t_0\le\tfrac58,\qquad H_+(x_2)\le L_0(x_2),\notag\\
 L_1(x_1)\le L_0(x_1),\qquad L_1(x_1)\le L_2(x_1),\label{eq:condA}
\end{gather}
the inequalities $L_0,L_1,L_2>0$ at $a_0$ and $x_2$, $T_1(a_0)>T_1(x_1)$ and $H_\pm(1)>0$, and, with
$k_a=\frac14(1-a^2)$,
\begin{equation}\label{eq:prodA}
 L_0T_1\ge k_a,\ L_1T_1\ge k_a\ \text{ on }[a_0,x_1],\qquad
 L_1T_2\ge k_a,\ L_2T_2\ge k_a\ \text{ on }[x_1,x_2].
\end{equation}
The last four are inequalities between quadratic polynomials in $a$; the smallest values of the
differences are between $1.4\times10^{-6}$ and $3\times10^{-6}$. The program \file{verify\_labels.py} checks
all these inequalities in exact arithmetic; it reads $x_1$, $x_2$ and $\mu$ from the file
\file{label\_weights.json} of the next subsection.

\emph{The function $\alpha_+$ is at most $L_0$, $L_1$, $L_2$ and $H_+$ on $[a_0,1]$.} By \eqref{eq:J1},
\begin{equation*}
 L_1(a)=H_+(a)+\tfrac12(a-a_0)^2-\mu,\qquad L_2(a)=H_+(a)+\tfrac12(a-x_1)^2-\tfrac12(x_2-x_1)^2 .
\end{equation*}
On $[a_0,x_2]$ only $\alpha_+\le H_+$ is to be proved. If $a\ge2x_1-x_2$, then $|a-x_1|\le x_2-x_1$ and
$L_2(a)\le H_+(a)$. If $a<2x_1-x_2$, then $(a-a_0)^2\le(2x_1-x_2-a_0)^2\le2\mu$ and $L_1(a)\le H_+(a)$.
On $[x_2,1]$, where $\alpha_+=H_+$, we have $H_+\le L_2$ because $a-x_1\ge x_2-x_1$, and $H_+\le L_1$
because $(a-a_0)^2\ge(x_2-a_0)^2\ge2\mu$; and $H_+\le L_0$ because this holds at $x_2$, while $H_+$ is
decreasing and $L_0$ increasing.

\emph{The pairs.} The functions $L_2-L_1$ and $L_1-L_0$ are affine with the negative slopes $a_0-x_1$
and $-2a_0$. So by \eqref{eq:condA} $\alpha_+$ is $L_0$ or $L_1$ at each point of $[a_0,x_1]$ and $L_1$
or $L_2$ at each point of $[x_1,x_2]$, and $\alpha_+(a)\,\alpha_-(a)\ge k_a$ follows from
\eqref{eq:prodA}, and from \eqref{eq:J2} for $a\ge x_2$. All the numbers are positive: $\alpha_-$ is
decreasing, because $T_1$ is, and because $H_-$ and its tangent at $x_2$ are decreasing on
$[\frac12,1]$; and $H_-(1)>0$. For $\alpha_+$ this is clear from the inequalities listed above.

\emph{The cells.} Let $a,b\in[a_0,1]$. For the labels $a$ of Alice and $-b$ of Bob
\begin{equation*}
 w(a,-b)+\alpha_+(a)+\alpha_+(b)\;\le\;w(a,-b)+L_0(a)+L_0(b)=\tfrac54-(a-a_0)(b-a_0)\;\le\;\tfrac54 .
\end{equation*}
For the labels $a$ and $b$ the cell is $w(a,b)+\alpha_+(a)+\alpha_-(b)$. If $b\ge x_2$, use
$\alpha_+\le H_+$ and \eqref{eq:J1}. On $[a_0,x_1]$ and on $[x_1,x_2]$ the cell is affine in $b$, so it
is enough to take $b=a_0$, $b=x_1$ and $b=x_2$; there the claim is $\alpha_+(a)\le L_1(a)$,
$\alpha_+(a)\le L_2(a)$, and the case just treated. The cells of $-a$ and $-b$ are those of $b$ and $a$,
because $w(-a,-b)=w(b,a)$. For the labels $-a$ and $b$ we have $w(-a,b)<0$ and
$\alpha_-(a)+\alpha_-(b)\le2t_0\le\frac54$. Finally, the number $0$ of a singleton with the label
$\pm1$ is smaller than $H_\pm(1)$ and than $H_\mp(1)$, so its cells are smaller than those of a pair
with the parameter $1$, which were included above.
\end{proof}

At $a=a_*$ the products in \eqref{eq:J2} and the cells $(a_*,a_*)$ and $(-a_*,-a_*)$ are equal to their
bounds. Near this point the proof uses no numerical inequality, but only the squares in \eqref{eq:J1} and
\eqref{eq:J2}; this is possible because $x_2<a_*$.

\subsection{One party without labels close to \texorpdfstring{$a_*$}{a*}}

\begin{proof}[Proof of Theorem~\ref{thm:labels}(b)]
Because $w(u,v)=w(-v,-u)$, it is enough to consider the condition on $Z_A$. The file
\file{label\_weights.json} contains positive rational numbers for finitely many points of the intervals
$[0,0.849]$ and $[0.909,1]$, which include the ends of these intervals: $\alpha(-a)$ at $22$ and $2$
points, $\alpha(a)$ at $33$ and $2$ points. They are listed as pairs $[a,\alpha]$ under the names
\file{minus} and \file{plus}. Between two consecutive points of an interval we define
$\alpha(-a)$ and $\alpha(a)$ to be affine in $a$. These are the numbers for the pairs of Alice; her
singletons get $\frac12$ for the label $0$ and $0$ for the labels $\pm1$. Let $(u_i,\alpha_i)$ be the
finite list of the $59$ points of the file, with $u_i=\pm a$, and of the three points $(0,\frac12)$,
$(1,0)$, $(-1,0)$, and let
\begin{equation*}
 D_i(v)=\tfrac54-\alpha_i-w(u_i,v),\qquad \gamma(v)=\min_iD_i(v)\qquad(-1\le v\le1).
\end{equation*}
A label $v$ of Bob gets the number $\gamma(v)$. The program \file{verify\_labels.py} checks in rational
arithmetic that
\begin{itemize}
\item[(i)] $\alpha(a)\,\alpha(-a)\ge\frac14(1-a^2)$ on $[0,0.849]$ and on $[0.909,1]$;
\item[(ii)] $D_i>0$ on $[-1,1]$ for all $i$;
\item[(iii)] $D_i(b)\,D_j(-b)\ge\frac14(1-b^2)$ on $[0,1]$ for all $i$ and $j$.
\end{itemize}
These are inequalities for polynomials of degree at most two in one variable, on finitely many
intervals. By (ii) $\gamma$ is positive, and by (iii) $\gamma(b)\,\gamma(-b)\ge\frac14(1-b^2)$, because
each of the two minima is attained by one $D_i$. For $b=0$ and $i=j$ (iii) gives $\gamma(0)\ge\frac12$.
So the conditions on the numbers of both parties are satisfied. The cells $w(u_i,v)+\alpha_i+\gamma(v)$
are at most $5/4$ by the definition of $\gamma$. If the label $u=a$ or $u=-a$ of a pair of Alice is not
in the list, it lies between two consecutive points of the file with the same sign and in the same
interval. There $w(u,v)+\alpha(u)$ is affine in $u$, so the cell of $u$ and $v$ is at most the larger one
of the cells of these two points.
\end{proof}

The points for $\alpha(a)$ are densest just below $0.849$. The numbers were found by linear programming,
which plays no role in the proof. The SHA-256 digest of the file ($2747$ bytes) is
\begin{center}
\texttt{573904858b77b8a952fc882c53d8c78be55eb0b1135188b4078c778c1c46d969}.
\end{center}

\subsection{\texorpdfstring{Proof of Proposition~\ref{prop:sharp}}{Proof of Proposition 16}: long chains}\label{sec:longchains}

Let $m\ge2$, $c_0=1$, $c_m=-1$ and $c_1,\dots,c_{m-1}\in(-1,1)$. The construction of
Section~\ref{sec:chains} for $m=12$ gives in the same way a strategy on $\mathbb{C}^m\otimes\mathbb{C}^m$.
For odd $r$ the vectors $\ket r$ and $\ket{r+1}$ have the labels $c_r$ and $-c_r$ of Bob and are
exchanged by $X_B$, up to the factor $\sqrt{1-c_r^2}$. For even $r$ they have the labels $-c_r$ and
$c_r$ of Alice and are exchanged in the same way by $X_A$. The vector $\ket1$ has the label $1$ of
Alice, and $\ket m$ has the label $1$ of Alice if $m$ is even and the label $-1$ of Bob if $m$ is odd.
The observable $W_A$ exchanges $\ket r$ and $\ket{r+1}$ for odd $r$, and $W_B$ does so for even $r$; the
vectors that are left over are mapped to themselves. In the state $\sum_ky_k\ket k\ket k$ with a real
unit vector $y$ the value is, by \eqref{eq:identity}, $y^{\mathsf T}Ty$, with the matrix $T$ of
\eqref{eq:T}. So the largest eigenvalue of $T$ is the value of a strategy with projective measurements.
Consider the numbers $\delta_r$ of \eqref{eq:pivots} with $\frac14$ in place of $\eta$. If
$\delta_1,\dots,\delta_{r-1}>0$ and $\delta_r<0$, then the vector $y$ with $y_r=1$,
$y_j=T_{j,j+1}\,y_{j+1}/\delta_j$ for $j<r$ and $y_j=0$ for $j>r$ satisfies
$y^{\mathsf T}(\frac14-T)y=\delta_r<0$, and $T$ has an eigenvalue above $\frac14$.

The file \file{label\_weights.json} contains the labels $c_1,\dots,c_{m-1}$ of four such chains, with at
most six decimals; the fourth one is used in Section~\ref{sec:fivepairs}. A chain is given by three
lists: \file{left}, repeated \file{repeat} times, then \file{middle}, then \file{right}, repeated as often.
The first chain has $m=8011$, and all $|c_r|$ are at least $0.517$. The second has $m=208$, and
$|c_r|\le0.8495$ for all odd $r$. The third has $m=92$, and for odd $r$ no $|c_r|$ lies in
$(0.848,0.9075)$. In the last two $m$ is even, so that all the labels of Bob are numbers $\pm c_r$ with odd
$r$. For each of the chains
\file{verify\_labels.py} finds an index $r$ as above, with a slightly larger number in place of
$\frac14$ and in rational arithmetic that is rounded to the safe side. This shows that
the values of the three strategies are larger than $\frac14+4\times10^{-8}$,
$\frac14+10^{-5}$ and $\frac14+3\times10^{-5}$, respectively. This proves Proposition~\ref{prop:sharp}.

\emph{A second verifier.} The program \file{verify\_labels\_second.py} was written from the text alone,
without the first program, and it does not use the inequalities of the proofs of
Theorem~\ref{thm:labels}. It treats the numbers of both parties as piecewise polynomial functions of the
labels and checks on all their pieces, in exact arithmetic, that the cells are at most $5/4$ and that the
other conditions for these numbers hold. It obtains the value of each chain from the definition \eqref{eq:I}, in
a state with explicit integer coefficients. Each of the two programs takes a few seconds at most.

\section{At most five pairs for one party, and local dimension eleven}\label{sec:fivepairs}

\subsection{The results}

\begin{theorem}\label{thm:fivepairs}
Consider a strategy in arbitrary finite dimensions. Then $\Ibell\le1/4$ in each of the following cases:
\begin{itemize}
\item[(a)] $A_1,A_2$ are projectors, and $Z_A$ has at most four eigenvalues in $(0,1)$, counted with
multiplicity;
\item[(b)] $A_1,A_2,B_1,B_2$ are projectors, $Z_A$ has at most five eigenvalues in $(0,1)$, counted with
multiplicity, and no eigenvalue of $Z_B$ in $(0,1)$ is smaller than all of them.
\end{itemize}
The same holds with the parties exchanged.
\end{theorem}

By Lemma~\ref{lem:basis} these eigenvalues are the parameters of the pairs. So~(a) says that Jordan's lemma
gives at most four two-dimensional blocks for the first two projectors of one of the parties. In~(b) there may
be five, if the smallest of all the parameters, that is, the largest Jordan angle, occurs for this party. The
number of singletons, and with it the dimension, is arbitrary. There is no condition on the third operators and
on the state, and in~(a) there is none on the other party.

\begin{theorem}\label{thm:dimeleven}
\begin{itemize}
\item[(a)] $\beta_k=1/4$ for $2\le k\le11$, and $\beta_k>1/4$ for $k\ge12$.
\item[(b)] Let $\rho$ be a state of Schmidt number at most eleven on $\HA\otimes\HB$, with $\HA$ and
$\HB$ of arbitrary finite dimension. Then $\Ibell\le1/4$ for all choices of the six measurements.
Consequently a value $\Ibell>1/4$ certifies that the state has Schmidt number at least twelve, and in
particular that both local dimensions are at least twelve. Here twelve cannot be replaced by a larger number.
\end{itemize}
\end{theorem}

\begin{proof}[Proof of Theorem~\ref{thm:dimeleven} from Theorem~\ref{thm:fivepairs}]
(a) By Section~\ref{sec:lower}, $\beta_k\ge\beta_2\ge1/4$ for $k\ge2$. For the upper bound it is enough, by
Section~\ref{sec:reductions}, to consider projectors on spaces of dimension at most eleven. There each party
has at most five pairs. If there are pairs, the smallest of all the parameters belongs to one of the parties, and
Theorem~\ref{thm:fivepairs}(b) applies, with this party in the role of Alice; if there are none,
Theorem~\ref{thm:fivepairs}(a) applies. Hence $\beta_k\le1/4$ for $k\le11$. Theorem~\ref{thm:chains}(b) says that
$\beta_{12}>1/4$, and $\beta_k$ does not decrease with $k$.

(b) As in the proof of Corollary~\ref{cor:schmidt} it is enough to consider a pure state of Schmidt rank at most
eleven, and the compressions of the six operators to the supports of its reduced states, whose dimensions are at
most eleven, form a strategy with the same value. This value is at most $\beta_{11}=1/4$. The strategy of
Theorem~\ref{thm:chains}(b) has a state of Schmidt number twelve and a value above $1/4$.
\end{proof}

\emph{The numbers in the theorems.} In the strategy of Section~\ref{sec:chains} in dimension twelve, whose value
is above $1/4$, the parameters are the numbers $c_r$, for Alice with even $r$ and for Bob with odd $r$. Rounded,
Alice has the five parameters $0.833$, $0.882$, $0.886$, $0.893$, $0.908$ and two singletons, with the labels $0$ and
$1$; Bob has the six parameters $0.633$, $0.873$, $0.882$, $0.889$, $0.899$, $0.928$ and no singletons. So in
Theorem~\ref{thm:fivepairs}(a) four cannot be replaced by five. In Theorem~\ref{thm:fivepairs}(b) the condition on
the smallest parameter cannot be omitted, because of Alice, and five cannot be replaced by six, because of Bob.

Theorem~\ref{thm:fivepairs} is a statement about the number of the pairs of one party, and not about
the number of different values of their parameters. The fourth chain of Section~\ref{sec:longchains}, with
$m=46$, has $|c_r|=0.868$ for all odd $r$ except one, for which $c_r=0$. Since $m$ is even, $Z_B$ has only
the eigenvalues $0$ and $\pm0.868$. The value of this strategy is larger than $\frac14+2\times10^{-4}$
(programs \file{verify\_labels.py} and \file{verify\_labels\_second.py}). In
Theorem~\ref{thm:single}, which allows any number of pairs with the same parameter, both parties have to
satisfy the hypothesis.

The previous version of this note proved $\beta_k=1/4$ for $k\le6$, with a different matrix weight and a different
certificate; the proof given here replaces that one.

Proposition~\ref{prop:bound} is not sufficient for these theorems. There are labels, with two different
parameters for one party, for which every choice of the multipliers leaves a cell above $5/4$; an
example is in Section~\ref{sec:discussion}. The information that Proposition~\ref{prop:bound} loses is
in the operators $W_A$ and $W_B$, which it replaces by their norms. In this section we keep the operator
$W$ of one party, and in place of one weight for each vector of the canonical basis we use a matrix.

\emph{Plan of the proof.} Lemma~\ref{lem:onesided} reduces the bound to the inequalities $K_b\ge0$ for operators that
contain the parameters $b$ of Bob one at a time, but the whole of $W_A$ and a matrix $\Lambda$ that we can choose.
Section~\ref{sec:weight} defines $\Lambda$ as an explicit function of $W_A$, with the exception of certain operators $W_A$
that are limits of the others. Sections~\ref{sec:twoineq} and~\ref{sec:criteria} give two sets of conditions that imply
$K_b\ge0$ whenever $\Lambda$ is defined. These are inequalities between numbers. Each of them contains, besides $b$, the parameter of at most one pair of Alice; the number of her pairs enters only
through the condition that the sum of certain numbers, one for each pair, is at most a constant~$\Sigma$.
At one point some of the inequalities are equalities, and Section~\ref{sec:tight} treats its neighbourhood.
Section~\ref{sec:families} reduces the theorem to a statement about finitely many functions of $z$ and of $b$, and a
certificate proves this statement (Section~\ref{sec:certeleven}).

\subsection{A bound that keeps the third observable of one party}

Let $A_1,A_2$ be projectors on a finite-dimensional space $\HA$. We call a Hermitian operator
$\Lambda$ on $\HA$ a \emph{matrix weight} of Alice if
\begin{equation}\label{eq:weightop}
 -\Lambda\;\le\;\tfrac12X_A\;\le\;\Lambda .
\end{equation}
For $-1\le v\le1$ and $0\le b\le1$ put, with $s_b=\sqrt{1-b^2}$ as before,
\begin{equation}\label{eq:Dop}
 D(v)=\tfrac54-\Lambda-\tfrac12Z_A-v\bigl(Z_A-\tfrac12\bigr),\qquad
 K_b=\begin{pmatrix}D(b)&-\tfrac12s_b\,W_A\\[3pt]-\tfrac12s_b\,W_A&D(-b)\end{pmatrix};
\end{equation}
$D(v)$ acts on $\HA$ and $K_b$ on $\HA\oplus\HA$.

\begin{lemma}\label{lem:onesided}
Let $A_1,A_2,B_1,B_2$ be projectors, $0\le A_3,B_3\le\one$, and let $\Lambda$ be a matrix weight of
Alice. If $K_b\ge0$ for every $b\ge0$ such that $b$ or $-b$ is an eigenvalue of $Z_B$, then
$\Ibell\le1/4$ for every state on $\HA\otimes\HB$.
\end{lemma}

\begin{proof}
The value is linear in the state, so it is enough to consider a unit vector $\ket\psi$. Since
$B_3\ge0$ and $\one-B_3\ge0$, \eqref{eq:weightop} gives
\begin{equation*}
 \tfrac12X_A\otimes W_B=\tfrac12X_A\otimes B_3-\tfrac12X_A\otimes(\one-B_3)\;\le\;\Lambda\otimes\one ,
\end{equation*}
and with \eqref{eq:identity} it follows that
\begin{equation}\label{eq:F}
 \tfrac14-\Ibell\;\ge\;\bra\psi F\ket\psi,\qquad
 F=\bigl(\tfrac54-\Lambda-\tfrac12Z_A\bigr)\otimes\one-\bigl(Z_A-\tfrac12\bigr)\otimes Z_B
   -\tfrac12W_A\otimes X_B .
\end{equation}
Let $(f_j)$ and $(v_j)$ be the canonical basis and the labels of $(Z_B,X_B)$ and write
$\ket\psi=\sum_j\chi_j\otimes f_j$. Then $\bra\psi F\ket\psi$ is a sum of one term for each pair and
each singleton of Bob. A pair $\{j,j'\}$ with $v_j=b>0$ gives
\begin{equation*}
 \langle\chi_j|D(b)\chi_j\rangle+\langle\chi_{j'}|D(-b)\chi_{j'}\rangle
 -s_b\operatorname{Re}\langle\chi_j|W_A\chi_{j'}\rangle ,
\end{equation*}
the value of the quadratic form of $K_b$ on $(\chi_j,\chi_{j'})$. A singleton with the label $\pm1$
gives $\langle\chi_j|D(\pm1)\chi_j\rangle$, the value of the form of $K_1$ on $(\chi_j,0)$ or
$(0,\chi_j)$. A singleton with the label $0$ and $X_Bf_j=x_jf_j$, $x_j=\pm1$, gives
$\langle\chi_j|D(0)\chi_j\rangle-\tfrac12x_j\langle\chi_j|W_A\chi_j\rangle$, the value of the form
of $K_0$ on $(\chi_j,x_j\chi_j)/\sqrt2$. All these terms are non-negative.
\end{proof}

The matrix weight has to be the same for all $b$, but it may depend on all that belongs to Alice,
including $A_3$. The lemma holds also with the roles of the parties exchanged. Indeed the value
\eqref{eq:I} does not change if the two parties are exchanged and $(A_1,A_2,A_3)$, $(B_1,B_2,B_3)$
become $(\one-B_2,\one-B_1,B_3)$, $(\one-A_2,\one-A_1,A_3)$: this replaces $(Z_A,X_A,W_A)$ by
$(-Z_B,X_B,W_B)$ and $(Z_B,X_B,W_B)$ by $(-Z_A,X_A,W_A)$, and the right-hand side of
\eqref{eq:identity} is invariant. The change of sign of $Z_A$ and $Z_B$ does not change the
parameters of the pairs.

\emph{Relation to the literature.} The principle of Lemma~\ref{lem:onesided} is known. For binary
measurements, Proposition~4.1 of Ref.~\cite{YangQian} splits the settings of one party into two
groups and expresses the maximal value of a Bell operator $F_S+F_T$ in the commuting-operator model
as the infimum, over the self-adjoint polynomials $Y$ in the operators of the other party, of the
sum of the maximal values of $F_S+Y$ and $F_T-Y$. Lemma~\ref{lem:onesided} is the easy inequality of
this duality for the groups $\{B_3\}$ and $\{B_1,B_2\}$ and with $Y=-\Lambda$, in one given
representation of the operators of Alice. What we add is an explicit $\Lambda$ for few pairs.

\emph{Diagonal matrix weights.} If $\Lambda e_i=\alpha_ie_i$ for the vectors of the canonical basis,
then \eqref{eq:weightop} says that $\alpha_i,\alpha_{i'}\ge0$ and
$\alpha_i\alpha_{i'}\ge\tfrac14(1-u_i^2)$ for a pair, and that $\alpha_i\ge\tfrac12(1-|u_i|)$ for a
singleton. So the numbers \eqref{eq:weights} define a matrix weight for every choice of the
multipliers, and these are the minimal diagonal ones. In this case $D(v)e_i=D_i(v)e_i$ with
\begin{equation}\label{eq:Di}
 D_i(v)=\tfrac54-\alpha_i-w(u_i,v)
       =\tfrac54-\alpha_i-\tfrac12u_i-v\bigl(u_i-\tfrac12\bigr).
\end{equation}
With a diagonal $\Lambda$ the inequality $\tfrac12X_A\otimes W_B\le\Lambda\otimes\one$ treats the pairs
of Alice separately, as if each of them had its own $W_B$. Off-diagonal elements between the pairs take
into account that $W_B$ is the same for all. Diagonal matrix weights are not always sufficient, even if
they are chosen with full knowledge of $W_A$.

\begin{proposition}\label{prop:diagonal}
Let Alice have on $\mathbb{C}^4$ two pairs, with the parameters $a_1=0.65157$ and $a_2=0.87338$.
There is a projector $A_3$ such that for every matrix weight $\Lambda$ that is diagonal in the
canonical basis at least one of the operators $K_b$ with $b=0.8683$ and $b=0$ has a negative
eigenvalue.
\end{proposition}

\begin{proof}
Let $e_{\pm1}$ and $e_{\pm2}$ be the vectors of the canonical basis with the labels $\pm a_1$ and
$\pm a_2$. Let $p$ be the probability matrix of the example in Section~\ref{sec:discussion}, divided by
the sum of its entries, and let $b=0.8683$. Bob has the vectors $f_b,f_{-b}$ of one pair and a
singleton $f_0$ with the label $0$ and $X_Bf_0=f_0$. Let
$\ket\psi=\sum_{i,j}\sqrt{p_{ij}}\,e_i\otimes f_j=\sum_j\chi_j\otimes f_j$. The vectors
\begin{gather*}
 \chi_b=\sqrt{p(a_2,b)}\,e_{+2},\qquad
 \chi_{-b}=\sqrt{p(-a_2,-b)}\,e_{-2}+\sqrt{p(-a_1,-b)}\,e_{-1},\qquad
 \chi_0=\sqrt{p(a_1,0)}\,e_{+1}
\end{gather*}
are pairwise orthogonal. Let $W_A$ exchange the unit vectors in the directions of $\chi_b$ and
$\chi_{-b}$ and be the identity on their orthogonal complement; it is Hermitian and unitary, so
$A_3=\tfrac12(\one+W_A)$ is a projector. With $C_j=\|\chi_j\|^2$,
\begin{equation*}
 \tfrac12\bra\psi W_A\otimes X_B\ket\psi=s_b\sqrt{C_bC_{-b}}+\tfrac12C_0 ,
\end{equation*}
which are the terms of Bob in \eqref{eq:Phi}. Let $\Lambda$ be a diagonal matrix weight with the
elements $\alpha_i$. Then $\bra\psi\Lambda\otimes\one\ket\psi=\sum_i\alpha_iR_i$, and
$\alpha_iR_i+\alpha_{i'}R_{i'}\ge2\sqrt{\alpha_i\alpha_{i'}R_iR_{i'}}\ge s_{u_i}\sqrt{R_iR_{i'}}$
for each of the two pairs. So this is at least the sum of the terms of Alice in \eqref{eq:Phi}.
Hence the operator $F$ of \eqref{eq:F} satisfies $\bra\psi F\ket\psi\le\tfrac54-\Phi$, and
$\Phi>5/4$ by Section~\ref{sec:discussion}. As in the proof of Lemma~\ref{lem:onesided}, $\bra\psi
F\ket\psi$ is the sum of the values of the form of $K_b$ on $(\chi_b,\chi_{-b})$ and of the form of
$K_0$ on $(\chi_0,\chi_0)/\sqrt2$. One of them is negative.
\end{proof}

The proofs of the theorems do not use the proposition. For the projector $A_3$ of its proof, the
program \file{check\_weights.py} finds in floating point that with the best diagonal $\Lambda$ the
smallest eigenvalue of $K_0$ and $K_{0.8683}$ is $-4.80\times10^{-4}$. With the matrix weight of
Section~\ref{sec:weight} and the numbers of the family \file{f1} of the certificate
(Section~\ref{sec:certeleven}) the smallest eigenvalue of $K_b$ over all $b$ is $9.7\times10^{-4}$.

\subsection{The matrix weight}\label{sec:weight}

From now on $A_3$ is a projector, so that $W=W_A$ is Hermitian and unitary, and Alice has finitely many
pairs and any singletons. We denote a pair by its parameter, also when two pairs have the same one, and
write $e_z,e_{-z}$ for the vectors of the canonical basis that belong to the pair $z$; so $Z_Ae_{\pm
z}=\pm z\,e_{\pm z}$ and $X_Ae_{\pm z}=s_ze_{\mp z}$. We select some of the pairs and call them
\emph{active}; the other ones are \emph{passive}. Let $E_+$ be the span of the vectors $e_z$ and $E_-$
the span of the vectors $e_{-z}$ with $z$ active, let $E_0$ be the span of all the other vectors of the canonical
basis, which are those of the passive pairs and the singletons, and let $P_+$ and $P_-$ be the projectors onto $E_+$ and
$E_-$. We identify $E_-$ with $E_+$ by $e_{-z}\mapsto e_z$,
so that an operator on one of the two spaces is also an operator on the other one. Multiples of the identity are
written as numbers. If a number $n_z$ is given for each active pair, then $n$ without an index is the
diagonal operator on $E_+$ with $n\,e_z=n_ze_z$, unless $n$ has been introduced as a number, like $p$, $\lambda$, $\mu$ and $m$
in Lemma~\ref{lem:first}.

Let $R$ be the operator $P_-W$ restricted to $E_+$. It is an operator on $E_+$ with the matrix elements
$\langle e_z|Re_{z'}\rangle=\langle e_{-z}|We_{z'}\rangle$, and $\|R\|\le1$. Since $W$ is Hermitian, $P_+W$
restricted to $E_-$ is $R^\dagger$, and $W^2=\one$ gives
\begin{equation}\label{eq:RR}
 P_+W(\one-P_-)WP_+=1-R^\dagger R\qquad\text{on }E_+ .
\end{equation}

The weight depends on a number $\gamma>0$ and, for each active pair, on numbers $f_z>0$, $a_z\ge0$ and
$0\le\kappa_z\le1$ such that
\begin{equation}\label{eq:dz}
 d_z:=\gamma+a_z-\frac1{f_z}>0 .
\end{equation}
Let $\tau_z=s_z/(2f_z)$ and $V=\kappa^{1/2}R$, which is a contraction on $E_+$. We call $W$ \emph{regular} if $V$
has no eigenvalue of modulus $1$. Then the spectral radius of $V$ is smaller than $1$, and the linear equation
\begin{equation}\label{eq:Xi}
 \Xi=a+V\,\Xi\,V^\dagger
\end{equation}
has the solution $\Xi=\sum_{j\ge0}V^ja\,V^{\dagger j}$, with $\Xi\ge a\ge0$. For a regular $W$ we define
\begin{equation}\label{eq:Lambda}
 \Gamma=\gamma+\Xi,\qquad C=\Gamma^{-1},\qquad
 \Lambda=(f-C)\,\oplus\,\tfrac14\,s\,(f-C)^{-1}s\,\oplus\,\Lambda_0\qquad\text{on }E_+\oplus E_-\oplus E_0 .
\end{equation}
Here $\Lambda_0$ is diagonal. Its elements are $\tfrac12$ at the singletons with the label $0$, $0$ at those with the
labels $\pm1$ and, for each passive pair $z$, a number $\alpha_z>0$ at $e_z$ and $s_z^2/(4\alpha_z)$ at $e_{-z}$.

\begin{lemma}\label{lem:weight}
We have $0<C\le(\gamma+a)^{-1}<f$, and $\Lambda$ is a matrix weight of Alice. On $E_-$ it is equal to
$\frac{s^2}{4f}+\tau\,(\Gamma-\frac1f)^{-1}\tau$, where $\Gamma-\frac1f=d+V\,\Xi\,V^\dagger\ge d$.
\end{lemma}

\begin{proof}
By \eqref{eq:Xi} $\Gamma=\gamma+a+V\,\Xi\,V^\dagger\ge\gamma+a$, and $f_z(\gamma+a_z)=1+f_zd_z>1$. This gives the
chain of inequalities and the last statement. On $E_0$ the condition \eqref{eq:weightop} holds as for diagonal matrix
weights. On $E_+\oplus E_-$ the operator $\Lambda\pm\frac12X_A$ has the off-diagonal block $\pm\frac12s$. Since
$f-C>0$, it is non-negative if the Schur complement $\frac14s(f-C)^{-1}s-(\frac12s)(f-C)^{-1}(\frac12s)$ is, and this is zero. The
form of $\Lambda$ on $E_-$ follows from
$(f-\Gamma^{-1})^{-1}=\frac1f+\frac1f\bigl(\Gamma-\frac1f\bigr)^{-1}\frac1f$.
\end{proof}

The equation \eqref{eq:Xi} has the following purpose. The operator $C$ makes $D(v)$ larger on $E_+$ and smaller on
$E_-$. In the proof of Lemma~\ref{lem:first} the gain on $E_+$ is estimated with a trial vector, and this costs a term
with the operator $V\,\Xi\,V^\dagger$. The loss on $E_-$ is, up to the sign, the minimum of a quadratic form with the operator
$\Gamma-\frac1f$, which by \eqref{eq:Xi} contains the same operator. The two terms cancel, and what remains is a sum over the labels.

\begin{lemma}\label{lem:regular}
For given numbers $\kappa_z$, every Hermitian unitary operator $W$ on $\HA$ is a limit of regular ones.
\end{lemma}

\begin{proof}
There is an operator $W(0)$ that is diagonal in the canonical basis and has the eigenvalues of $W$. So $W=e^{iM}W(0)e^{-iM}$
with a Hermitian operator $M$. Let $W(t)=e^{itM}W(0)e^{-itM}$, and let $V(t)$ be the operator $V$ that belongs to $W(t)$. The function
$\det\bigl(\one-V(t)\otimes\overline{V(t)}\bigr)$ of $t\in\mathbb R$ is real-analytic, and it is $1$ at $t=0$, because $V(0)=0$. So its zeros
are isolated, and it is not zero if $t\neq1$ is close enough to $1$. If $V(t)\phi=\zeta\phi$ with $\phi\neq0$ and $|\zeta|=1$, then
$\phi\otimes\overline\phi$ is in the kernel of $\one-V(t)\otimes\overline{V(t)}$. Hence $W(t)$ is regular for these $t$, and
$W(t)\to W$ for $t\to1$.
\end{proof}

\subsection{\texorpdfstring{Two inequalities for the operator $C$}{Two inequalities for the operator C}}\label{sec:twoineq}

Let $W$ be regular. In this subsection the sums over $z$ run over the active pairs. For each active pair let $\omega_z$ be a number
with $\kappa_z\le\omega_z\le1$ and $\omega_z>0$, and put
\begin{equation}\label{eq:epsT}
 \varepsilon_z=1-\frac{\kappa_z}{\omega_z}\in[0,1],\qquad
 T=R^\dagger(1-\varepsilon)R=R^\dagger\,\frac\kappa\omega\,R,\qquad\text{so that}\quad0\le T\le R^\dagger R\le1 .
\end{equation}

\begin{lemma}\label{lem:duality}
Let $S$ be a Hermitian operator on $E_+$ and $\zeta\in E_+$. If $S-V^\dagger SV\ge\ket\zeta\bra\zeta$, then
$\langle\zeta|\Xi\zeta\rangle\le\operatorname{tr}(aS)$. In particular, if $t\ge0$ and
$t\,(\omega^{-1}-T)\ge\ket\zeta\bra\zeta$, then $\langle\zeta|\Xi\zeta\rangle\le t\sum_za_z/\omega_z$.
\end{lemma}

\begin{proof}
Since $a\ge0$ is diagonal and $V^j\to0$ for $j\to\infty$,
\begin{equation*}
 \langle\zeta|\Xi\zeta\rangle=\sum_{j\ge0}\operatorname{tr}\bigl(a\,V^{\dagger j}\ket\zeta\bra\zeta V^j\bigr)
 \le\sum_{j\ge0}\operatorname{tr}\bigl(a\,V^{\dagger j}(S-V^\dagger SV)V^j\bigr)=\operatorname{tr}(aS) .
\end{equation*}
For $S=t\,\omega^{-1}$ we have $V^\dagger SV=t\,R^\dagger\frac\kappa\omega R=t\,T$.
\end{proof}

Let $\Theta>0$ be a number with $\Theta\ge\sum_za_z/\omega_z$, and put
\begin{equation}\label{eq:cj}
 c_z=\frac1{\gamma+\omega_z\Theta},\qquad j_z=(\gamma+\Theta)\,\omega_z\,c_z ,
\end{equation}
so that $0<j_z\le1$. This is where the number of the pairs enters: every active pair contributes $a_z/\omega_z$ to the
lower bound for $\Theta$.

\begin{lemma}\label{lem:Cbound}
$C\ge c-(\gamma+\Theta)^{-1}\,j\,T\,j$.
\end{lemma}

\begin{proof}
Put $U=\omega^{-1}-T\ge0$ and $n=\gamma\,\omega^{-1}+\Theta$; the operator $n$ is diagonal. For $\phi\in E_+$ let
$\psi=n^{-1}\phi$, $\zeta=U\psi$ and $t=\langle\psi|U\psi\rangle$. By the Cauchy--Schwarz inequality for the form of
$U$ we have $\ket\zeta\bra\zeta\le t\,U$, so $\langle\zeta|\Xi\zeta\rangle\le t\,\Theta$ by
Lemma~\ref{lem:duality}. Since $C=(\gamma+\Xi)^{-1}$ and $\phi=n\psi$,
\begin{align*}
 \langle\phi|C\phi\rangle&\ge2\operatorname{Re}\langle\zeta|\phi\rangle-\langle\zeta|(\gamma+\Xi)\zeta\rangle\\
 &\ge\langle\psi|\bigl(Un+nU-\gamma\,U^2-\Theta\,U\bigr)\psi\rangle
 =\langle\psi|\bigl(\omega^{-1}n-\Theta\,T-\gamma\,T^2\bigr)\psi\rangle ,
\end{align*}
because $U\omega^{-1}+\omega^{-1}U-U^2=\omega^{-2}-T^2$. With $T^2\le T$ this gives
$C\ge(\omega n)^{-1}-(\gamma+\Theta)\,n^{-1}\,T\,n^{-1}$. Here $1/(\omega_zn_z)=c_z$ and
$1/n_z=\omega_zc_z=j_z/(\gamma+\Theta)$.
\end{proof}

\begin{corollary}\label{cor:Cdiag}
Let $x_z\ge\omega_z\Theta$ be numbers. Then $C\ge\hat c$, where $\hat c$ is the diagonal operator with the elements
\begin{equation}\label{eq:chat}
 \hat c_z=\frac{(1-\omega_z)\bigl(\gamma\,(1+\omega_z)+x_z\bigr)}{(\gamma+x_z)^2} .
\end{equation}
\end{corollary}

\begin{proof}
Since $T\le1$, we have $j\,T\,j\le j^2$. So by Lemma~\ref{lem:Cbound} $C$ is at least the diagonal operator with the elements
\begin{equation*}
 c_z-(\gamma+\Theta)\,\omega_z^2c_z^2=c_z^2\,(1-\omega_z)\bigl(\gamma\,(1+\omega_z)+\omega_z\Theta\bigr) .
\end{equation*}
This is the right-hand side of \eqref{eq:chat} with $x=\omega_z\Theta$ in place of $x_z$. It decreases for $x\ge0$, because the
derivative of $(\gamma(1+\omega_z)+x)/(\gamma+x)^2$ is $-(\gamma+x+2\gamma\omega_z)/(\gamma+x)^3$.
\end{proof}

Let $\mathcal E$ be the diagonal operator on $\HA$ with the element $\varepsilon_z$ at $e_{-z}$ for each active $z$ and
the element $1$ at all the other vectors of the canonical basis, that is, $\mathcal E=\one-P_-(1-\varepsilon)P_-$.

\begin{lemma}\label{lem:Wineq}
Let $\pi_z$ be a real number for each active $z$, let $\ell\ge0$ and $0<\delta<\varrho$, let $t$ be a real number, the
same for all $z$, and put $h=\ell\,t^2/\bigl((\gamma+\Theta)\,\delta\,(1-\delta/\varrho)\bigr)$. If $h<1$ and
\begin{equation}\label{eq:pic}
 \pi_z+\ell c_z-\delta\;\ge\;\frac{\ell\,(j_z-t)^2}{(\gamma+\Theta)(1-h)}\qquad\text{for each active }z,
\end{equation}
then
\begin{equation}\label{eq:Wineq}
 (\pi+\ell C)\oplus\varrho\oplus\varrho\;\ge\;\delta\,W\,\mathcal E\,W\qquad\text{on }E_+\oplus E_-\oplus E_0 .
\end{equation}
\end{lemma}

\begin{proof}
Let $\vartheta=\delta/\varrho<1$ and $R'=(1-\varepsilon)^{1/2}R$, so that $T=R'^\dagger R'$ and $\|R'\|\le1$.

(i) We show that on $E_+$
\begin{equation}\label{eq:Wstep}
 \pi+\ell C\;\ge\;\delta-\delta\,(1-\vartheta)\,T .
\end{equation}
By Lemma~\ref{lem:Cbound} the left-hand side is at least $\pi+\ell c-\ell(\gamma+\Theta)^{-1}j\,T\,j$. If $\ell t=0$, then $h=0$ and
$\ell\,j\,T\,j\le\ell j^2=\ell(j-t)^2$, so \eqref{eq:Wstep} follows from \eqref{eq:pic}. Let $\ell t\neq0$, so that $0<h<1$.
Then $\|u+v\|^2\le\|u\|^2/h+\|v\|^2/(1-h)$ for all vectors $u,v$, and therefore, for every $\phi\in E_+$,
\begin{equation*}
 \langle\phi|j\,T\,j\,\phi\rangle=\|t\,R'\phi+R'(j-t)\phi\|^2
 \le\frac{t^2}h\,\langle\phi|T\phi\rangle+\frac1{1-h}\,\|(j-t)\phi\|^2 .
\end{equation*}
Since $\ell t^2/((\gamma+\Theta)h)=\delta(1-\vartheta)$, \eqref{eq:Wstep} follows again from \eqref{eq:pic}.

(ii) Let $\phi\in E_+$ and $\psi\in E_-\oplus E_0$, and put $u=(1-\varepsilon)^{1/2}P_-W\psi$ and $v=R'\phi$, so that $\|u\|\le\|\psi\|$ and
$\|v\|^2=\langle\phi|T\phi\rangle$. We have $W\,\mathcal E\,W=\one-WP_-(1-\varepsilon)P_-W$ and
$P_-W(\phi+\psi)=R\phi+P_-W\psi$. So the value at $\phi+\psi$ of the form of the difference of the two sides of \eqref{eq:Wineq} is
\begin{equation*}
 \langle\phi|(\pi+\ell C-\delta)\phi\rangle+(\varrho-\delta)\|\psi\|^2+\delta\,\|u+v\|^2 .
\end{equation*}
Here $(\varrho-\delta)\|u\|^2+\delta\|u+v\|^2=\varrho\,\|u+\vartheta v\|^2+\delta(1-\vartheta)\|v\|^2$, which is at least
$\delta(1-\vartheta)\langle\phi|T\phi\rangle$. By \eqref{eq:Wstep} the sum is non-negative.
\end{proof}

\emph{How to remove the dependence on the other pairs.} The numbers $\Theta$, $c_z$ and $j_z$ depend on all the active pairs. We
choose $\Theta$ in such a way that the conditions for a pair $z$ contain only the numbers of this pair and numbers that are
common to all the pairs. Let $\Sigma>\Theta_0>0$ be numbers, and let every active pair have a number $\operatorname{cap}(z)>0$
with
\begin{equation}\label{eq:caps}
 a_z\le\omega_z\operatorname{cap}(z),\qquad\operatorname{cap}(z)+\Theta_0\le\Sigma,\qquad
 \sum_z\operatorname{cap}(z)\le\Sigma .
\end{equation}
Put
\begin{equation}\label{eq:xTheta}
 x_z=a_z+\omega_z\bigl(\Sigma-\operatorname{cap}(z)\bigr),\qquad\Theta=\min_z\frac{x_z}{\omega_z},
\end{equation}
and $\Theta=\Theta_0$ if no pair is active. Then $x_z\ge\omega_z\Theta$ and $\Theta\ge\Theta_0$. Moreover
\begin{equation*}
 \frac{x_z}{\omega_z}=\frac{a_z}{\omega_z}+\Sigma-\operatorname{cap}(z)\;\ge\;\frac{a_z}{\omega_z}
 +\sum_{z'\neq z}\operatorname{cap}(z')\;\ge\;\sum_{z'}\frac{a_{z'}}{\omega_{z'}} ,
\end{equation*}
so that $\Theta\ge\sum_za_z/\omega_z$. Hence $\Theta$ can be used in Lemmas~\ref{lem:Cbound} and~\ref{lem:Wineq} and $x_z$ in
Corollary~\ref{cor:Cdiag}, and $c_z\ge1/(\gamma+x_z)$. From \eqref{eq:caps} we also have $\sum_za_z/\omega_z\le\Sigma$.

In Lemma~\ref{lem:Wineq} we take $t=(\gamma+\Theta)\,\bar\omega/(\gamma+\bar\omega\Theta)$ with a number $0<\bar\omega\le1$. Then
\begin{equation*}
 \frac{(j_z-t)^2}{\gamma+\Theta}=\frac{(\gamma+\Theta)\,\gamma^2\,(\omega_z-\bar\omega)^2}
 {(\gamma+\omega_z\Theta)^2(\gamma+\bar\omega\Theta)^2},\qquad
 h=\frac{\ell\,(\gamma+\Theta)\,\bar\omega^2}{\delta\,(1-\delta/\varrho)\,(\gamma+\bar\omega\Theta)^2} .
\end{equation*}
If $\bar\omega\,(\Theta_0+2\gamma)\ge\gamma$, both decrease as functions of $\Theta\ge\Theta_0$, because the derivative of
$(\gamma+\Theta)/(\gamma+\bar\omega\Theta)^2$ has the sign of $\gamma-\bar\omega\,(\Theta+2\gamma)$. So they can be replaced by their
values at $\Theta_0$. With
\begin{equation}\label{eq:h0L}
\begin{aligned}
 h_0&=\frac{\ell\,(\gamma+\Theta_0)\,\bar\omega^2}{\delta\,(1-\delta/\varrho)\,(\gamma+\bar\omega\Theta_0)^2},\\
 L_z&=\frac{\ell\,(\gamma+\Theta_0)\,\gamma^2\,(\omega_z-\bar\omega)^2}
 {(\gamma+\omega_z\Theta_0)^2(\gamma+\bar\omega\Theta_0)^2(1-h_0)}
\end{aligned}
\end{equation}
the hypotheses $h<1$ and \eqref{eq:pic} of Lemma~\ref{lem:Wineq} follow from $h_0<1$ and
\begin{equation}\label{eq:local}
 \pi_z+\frac\ell{\gamma+x_z}-\delta-L_z\;\ge\;0\qquad\text{for each active }z .
\end{equation}

\subsection{\texorpdfstring{Two criteria for $K_b\ge0$}{Two criteria}}\label{sec:criteria}

Let $W$ be regular, let the numbers of the pairs satisfy the conditions of Sections~\ref{sec:weight}
and~\ref{sec:twoineq}, and let $0\le b<1$ and $k=\frac14(1-b^2)>0$. For a label $x$ with a weight $\alpha$ we
write $D(x;\alpha,v)=\frac54-\alpha-w(x,v)$, as in \eqref{eq:Di}. For each active $z$ put
\begin{equation}\label{eq:PNqm}
\begin{aligned}
 P_z&=D(z;\,f_z,\,b),&\qquad q_z&=D\Bigl(-z;\,\frac{s_z^2}{4f_z},\,-b\Bigr),\\
 N_z&=D(z;\,f_z,\,-b),&\qquad m_z&=D\Bigl(-z;\,\frac{s_z^2}{4f_z},\,b\Bigr)-\frac{\tau_z^2}{d_z} .
\end{aligned}
\end{equation}
The operators $D(b)$ and $D(-b)$ of \eqref{eq:Dop} do not couple $E_+$, $E_-$ and $E_0$. By
Lemma~\ref{lem:weight} they are
\begin{equation}\label{eq:Dblocks}
 D(b)=P+C,\qquad D(-b)=N+C\qquad\text{on }E_+,
\end{equation}
while on $E_-$ the first one is at least the diagonal operator with the elements $m_z$, and
\begin{equation}\label{eq:Dminus}
 D(-b)=q-\tau\Bigl(\Gamma-\frac1f\Bigr)^{-1}\tau\;\ge\;q-\frac{\tau^2}d\qquad\text{on }E_- .
\end{equation}
On $E_0$ both are diagonal. When we say that a condition on the elements of $D(b)$ and $D(-b)$ holds \emph{on $E_0$}, we mean that it
holds for each passive pair $z$ at the labels $z$ and $-z$, with the elements $D(z;\alpha_z,\pm b)$ and
$D(-z;s_z^2/(4\alpha_z),\pm b)$, and that it holds if both elements are replaced by $\frac34-\frac b2$. The last requirement covers
all singletons. Indeed, for the labels $0$, $1$, $-1$ the elements of $D(\pm b)$ are $\frac34\pm\frac b2$,
$\frac34\mp\frac b2$ and $\frac74\pm\frac{3b}2$, and none of them is smaller than $\frac34-\frac b2$.

\begin{lemma}[first criterion]\label{lem:first}
Let $p>0$, $0<\lambda\le1$, $\ell\ge0$, $\mu\ge0$, $\delta\ge0$ and $m$ be numbers with
\begin{equation*}
 \lambda+\ell\le1\qquad\text{and}\qquad g:=\frac{\mu^2p^2}{k\,\lambda}\le1 .
\end{equation*}
Let $\eta_0$ and, for each active $z$, $\eta_z$ be numbers with
\begin{equation}\label{eq:etas}
 0\le\eta_0\le\frac{1-g}{\gamma\,(1-g)+\Sigma},\qquad
 0\le\eta_z\le\frac{(1-g)\,\varepsilon_z}{\gamma\,(1-g)\,\varepsilon_z+\Sigma},
\end{equation}
and put
\begin{gather*}
 r=p+\delta+\lambda\eta_0,\qquad p_z=p+\delta\varepsilon_z+\lambda\eta_z,\qquad
 \lambda_z=\lambda\,(1-\gamma\eta_z)>0,\\
 \mu_z=\frac{\mu\,p\,\lambda_z\,\kappa_z^{1/2}}{\lambda\,p_z},\qquad
 B_z=d_z-\gamma\,g\,\kappa_z\,\frac{\lambda_z}\lambda-\frac{p_z\,\mu_z^2}k .
\end{gather*}
Then $K_b\ge0$ if the following five conditions are satisfied.
\begin{itemize}
\item[(1)] If $\delta=0$, then $P_z\ge p$ for each active $z$.
\item[(2)] $r\,(N_z+\hat c_z)\ge k$ for each active $z$, and $r\,D(-b)\ge k$ on $E_0$.
\item[(3)] $m_z\ge m$ for each active $z$, and $D(b)\ge m$ on $E_0$.
\item[(4)] Let $\varrho=m-p-\lambda/\gamma$. Either $\delta=\ell=0$ and $\varrho\ge0$; or $0<\delta<\varrho$, and there is a
number $\bar\omega\in(0,1]$, the same for all active $z$, with $\bar\omega\,(\Theta_0+2\gamma)\ge\gamma$, for which $h_0<1$ and
\eqref{eq:local} holds with $\pi_z=P_z-p$.
\item[(5)] For each active $z$
\begin{equation*}
 q_z-\frac k{p_z}\ge0,\qquad B_z\ge0\qquad\text{and}\qquad
 \Bigl(q_z-\frac k{p_z}\Bigr)B_z\;\ge\;(\mu_z-\tau_z)^2 .
\end{equation*}
\end{itemize}
\end{lemma}

\begin{proof}
Let $\xi,\psi\in\HA$ and $\chi=W\xi$, so that $\|\chi\|=\|\xi\|$. We denote the components of a vector in the canonical basis by an
index, for example $\chi_{-z}=\langle e_{-z}|\chi\rangle$, and write $\psi_-=P_-\psi$. The value of the form of $K_b$ at $(\xi,\psi)$ is
\begin{equation}\label{eq:formK}
 \langle\xi|D(b)\xi\rangle+\langle\psi|D(-b)\psi\rangle-2\sqrt k\,\operatorname{Re}\langle\chi|\psi\rangle .
\end{equation}

(i) Let $C_1=C\oplus\frac1\gamma\oplus\frac1\gamma$ on $E_+\oplus E_-\oplus E_0$. By \eqref{eq:Dblocks}, by condition~(3) and because
of $\ell\le1-\lambda$,
\begin{equation*}
 D(b)\;\ge\;p+\lambda C_1+\bigl[(\pi+\ell C)\oplus\varrho\oplus\varrho\bigr],\qquad\pi_z=P_z-p .
\end{equation*}
The bracket is at least $\delta\,W\,\mathcal E\,W$. If $\delta=\ell=0$, this is condition~(1) together with $\varrho\ge0$; otherwise it follows from condition~(4) and
Lemma~\ref{lem:Wineq}. Hence
\begin{equation}\label{eq:stepone}
 \langle\xi|D(b)\xi\rangle\;\ge\;p\,\|\chi\|^2+\delta\,\langle\chi|\mathcal E\chi\rangle+\lambda\,\langle\xi|C_1\xi\rangle .
\end{equation}

(ii) Since $C_1^{-1}$ is $\gamma+\Xi$ on $E_+$ and $\gamma$ on $E_-\oplus E_0$, we have for every vector $\theta\in\HA$, with
$\zeta=P_+W\theta$,
\begin{equation}\label{eq:steptwo}
 \langle\xi|C_1\xi\rangle\;\ge\;2\operatorname{Re}\langle W\theta|\xi\rangle-\langle W\theta|C_1^{-1}W\theta\rangle
 =2\operatorname{Re}\langle\theta|\chi\rangle-\gamma\,\|\theta\|^2-\langle\zeta|\Xi\zeta\rangle .
\end{equation}

(iii) By \eqref{eq:Dminus}
\begin{equation}\label{eq:stepthree}
 \langle\psi_-|D(-b)\psi_-\rangle=\sum_zq_z|\psi_{-z}|^2+\Bigl\langle y\Big|\Bigl(\Gamma-\frac1f\Bigr)y\Bigr\rangle
 -2\operatorname{Re}\langle y|\tau\psi_-\rangle
\end{equation}
for the vector $y=(\Gamma-\frac1f)^{-1}\tau\psi_-$ of $E_+$; here $\psi_-$ is regarded as a vector of $E_+$.

(iv) Let $\sigma=\mu p/(\lambda\sqrt k)$, so that $\lambda\sigma^2=g$. We choose $\theta=\theta'+\sigma\kappa^{1/2}y$, where
$\kappa^{1/2}y$ is regarded as a vector of $E_-$, and $\theta'$ is any vector if $g<1$ and $0$ if $g=1$. Then
$\zeta=\zeta'+\sigma V^\dagger y$ with $\zeta'=P_+W\theta'$. If $0<g<1$, the Cauchy--Schwarz inequality for the form of $\Xi$ gives
\begin{equation}\label{eq:stepfour}
 \lambda\,\langle\zeta|\Xi\zeta\rangle\;\le\;\frac\lambda{1-g}\,\langle\zeta'|\Xi\zeta'\rangle
 +\langle y|V\,\Xi\,V^\dagger y\rangle .
\end{equation}
This holds also for $g=0$ and, without the first term on the right, for $g=1$. By Lemma~\ref{lem:weight}
$\Gamma-\frac1f=d+V\,\Xi\,V^\dagger$, so that the last term of \eqref{eq:stepfour} cancels with the same term in \eqref{eq:stepthree}.

(v) Let $g<1$. We choose $\theta'$ with $\theta'_{-z}=0$ for all active $z$ with $\varepsilon_z=0$, and write
$\theta'=\theta'_++\theta'_-$ with $\theta'_-=P_-\theta'$ and $\theta'_+\in E_+\oplus E_0$. Then $\zeta'=J\theta'_++R^\dagger\theta'_-$ with $J=P_+W(\one-P_-)$, and
$JJ^\dagger=1-R^\dagger R$ by \eqref{eq:RR}. So $\omega^{-1}-T\ge1-T=JJ^\dagger+R^\dagger\varepsilon R$, and by the
Cauchy--Schwarz inequality
\begin{equation*}
 |\langle\zeta'|\phi\rangle|^2=|\langle\theta'_+|J^\dagger\phi\rangle+\langle\theta'_-|R\phi\rangle|^2
 \le t\,\langle\phi|(JJ^\dagger+R^\dagger\varepsilon R)\phi\rangle,\qquad
 t=\|\theta'_+\|^2+\sum_{\varepsilon_z>0}\frac{|\theta'_{-z}|^2}{\varepsilon_z},
\end{equation*}
for every $\phi\in E_+$. Hence $\langle\zeta'|\Xi\zeta'\rangle\le t\sum_za_z/\omega_z\le t\,\Sigma$ by Lemma~\ref{lem:duality}.

(vi) We insert \eqref{eq:stepone}--\eqref{eq:stepfour} and the last estimate into \eqref{eq:formK}. What we obtain is a sum over the labels.

Consider first a label $x$ of $E_+\oplus E_0$. The terms with $\theta'_x$ are
$\lambda\bigl(2\operatorname{Re}(\overline{\theta'_x}\,\chi_x)-(\gamma+\frac\Sigma{1-g})|\theta'_x|^2\bigr)$. The largest value of this
expression is $\lambda\eta_0|\chi_x|^2$ with the largest $\eta_0$ in \eqref{eq:etas}, and all values between this one and $0$ are attained; so we can choose
$\theta'_x$ such that it is $\lambda\eta_0|\chi_x|^2$ for the given $\eta_0$. For $g=1$ there is no such term, and $\eta_0=0$. With
Corollary~\ref{cor:Cdiag} the sum of all terms with the label $x$ is at least
\begin{equation*}
 r\,|\chi_x|^2-2\sqrt k\,\operatorname{Re}(\overline{\chi_x}\,\psi_x)+n\,|\psi_x|^2 ,
\end{equation*}
where $n=N_z+\hat c_z$ if $x=z$ is active, and $n$ is the element of $D(-b)$ at $x$ if $x$ belongs to $E_0$. By condition~(2) this is non-negative.

Consider now a label $-z$ with $z$ active, and let $v=\sigma\kappa_z^{1/2}y_z$. In the same way the terms with $\theta'_{-z}$ are
$\lambda\bigl(2\operatorname{Re}(\overline{\theta'_{-z}}\,(\chi_{-z}-\gamma v))-(\gamma+\frac\Sigma{(1-g)\varepsilon_z})|\theta'_{-z}|^2\bigr)$, and
$\theta'_{-z}$ can be chosen such that their sum is $\lambda\eta_z|\chi_{-z}-\gamma v|^2$; if $\varepsilon_z=0$ or $g=1$, there are no such terms, and $\eta_z=0$.
The other terms of \eqref{eq:steptwo} with this label give $2\lambda\operatorname{Re}(\overline v\,\chi_{-z})-\lambda\gamma|v|^2$. Together with the terms of
\eqref{eq:stepone}, \eqref{eq:stepthree} and \eqref{eq:formK} we obtain the value at $(\chi_{-z},\psi_{-z},y_z)$ of the form of the matrix
\begin{equation}\label{eq:threebythree}
 \begin{pmatrix}
  p_z&-\sqrt k&\lambda_z\sigma\kappa_z^{1/2}\\[2pt]
  -\sqrt k&q_z&-\tau_z\\[2pt]
  \lambda_z\sigma\kappa_z^{1/2}&-\tau_z&d_z-\gamma\lambda_z\sigma^2\kappa_z
 \end{pmatrix} .
\end{equation}
The Schur complement of the element $p_z>0$ has the diagonal elements $q_z-k/p_z$ and $B_z$ and the off-diagonal element $\mu_z-\tau_z$. By condition~(5) it is
non-negative.
\end{proof}

The second criterion is used for small $b$. It divides $K_b$ into two parts, and Lemma~\ref{lem:Wineq} is applied to each of them.

\begin{lemma}[second criterion]\label{lem:second}
$K_b\ge0$ if there are numbers $\hat P>0$, $0<\nu<1$, $0\le\ell_1,\ell_2\le1$, $p_1,p_2>0$ and $g_1,g_2$ with the following
properties. Put $\hat N=k/\hat P$ and
\begin{gather*}
 \delta_1=(1-\nu)\hat P-p_1,\qquad\delta_2=\nu\hat N-p_2,\qquad\varrho_1=g_1-p_1,\qquad\varrho_2=g_2-p_2,\\
 \tilde P_z=P_z+(1-\ell_1)\,\hat c_z,\qquad\tilde N_z=N_z+(1-\ell_2)\,\hat c_z .
\end{gather*}
\begin{itemize}
\item[(1)] For $i=1,2$ we have $0<\delta_i<\varrho_i$, and there is a number $\bar\omega_i\in(0,1]$, the same for all active $z$, with
$\bar\omega_i\,(\Theta_0+2\gamma)\ge\gamma$, for which $h_0<1$, where in \eqref{eq:h0L} the numbers $\ell_i,\delta_i,\varrho_i,\bar\omega_i$ take the place of
$\ell,\delta,\varrho,\bar\omega$. Let $L_z^{(i)}$ be the number $L_z$ for them.
\item[(2)] For each active $z$
\begin{equation*}
 \tilde P_z+\frac{\ell_1}{\gamma+x_z}-L_z^{(1)}\ge\hat P\qquad\text{and}\qquad
 \tilde N_z+\frac{\ell_2}{\gamma+x_z}-L_z^{(2)}\ge\hat N .
\end{equation*}
\item[(3)] For each active $z$
\begin{equation*}
 (p_1+\delta_1\varepsilon_z)\Bigl(q_z-\frac{\tau_z^2}{d_z}-g_2\Bigr)\ge(1-\nu)^2k\qquad\text{and}\qquad
 (p_2+\delta_2\varepsilon_z)(m_z-g_1)\ge\nu^2k .
\end{equation*}
\item[(4)] On $E_0$ we have $D(b)\ge g_1+\nu\hat P$ and $D(-b)\ge g_2+(1-\nu)\hat N$.
\end{itemize}
\end{lemma}

\begin{proof}
Define operators on $E_+\oplus E_-\oplus E_0$ by
\begin{equation*}
 S_1=(\tilde P-\nu\hat P+\ell_1C)\oplus g_1\oplus g_1,\qquad
 S_2=(\tilde N-(1-\nu)\hat N+\ell_2C)\oplus g_2\oplus g_2 .
\end{equation*}
Then $S_i=p_i+\bigl[(\pi^{(i)}+\ell_iC)\oplus\varrho_i\oplus\varrho_i\bigr]$ with $\pi^{(1)}_z=\tilde P_z-\nu\hat P-p_1$ and
$\pi^{(2)}_z=\tilde N_z-(1-\nu)\hat N-p_2$. Since $p_1+\delta_1=(1-\nu)\hat P$ and $p_2+\delta_2=\nu\hat N$, the conditions~(2) are
\eqref{eq:local} for these numbers. So Lemma~\ref{lem:Wineq} gives $S_i\ge p_i+\delta_i\,W\,\mathcal E\,W$, that is,
\begin{equation*}
 WS_iW\;\ge\;p_i+\delta_i\,\mathcal E .
\end{equation*}
The operator on the right is diagonal, with the elements $p_i+\delta_i\varepsilon_z$ at $e_{-z}$ for the active $z$, and with the element $(1-\nu)\hat P$ for
$i=1$ and $\nu\hat N$ for $i=2$ at all the other vectors of the canonical basis.

$K_b$ is the sum of the two operators
\begin{equation*}
 \begin{pmatrix}S_1&-(1-\nu)\sqrt k\,W\\[2pt]-(1-\nu)\sqrt k\,W&D(-b)-S_2\end{pmatrix}\qquad\text{and}\qquad
 \begin{pmatrix}D(b)-S_1&-\nu\sqrt k\,W\\[2pt]-\nu\sqrt k\,W&S_2\end{pmatrix} .
\end{equation*}
The first one is non-negative if $D(-b)-S_2>0$ and $WS_1W\ge(1-\nu)^2k\,(D(-b)-S_2)^{-1}$. By \eqref{eq:Dblocks} and
Corollary~\ref{cor:Cdiag}, $D(-b)-S_2=N+(1-\ell_2)C-\tilde N+(1-\nu)\hat N\ge(1-\nu)\hat N$ on $E_+$. On $E_0$ it is at least
$(1-\nu)\hat N$ by condition~(4), and on $E_-$ it is at least the diagonal operator with the elements $q_z-\tau_z^2/d_z-g_2$, which are positive by condition~(3). So
$(1-\nu)^2k\,(D(-b)-S_2)^{-1}\le p_1+\delta_1\,\mathcal E\le WS_1W$; the first inequality holds on $E_+\oplus E_0$ because
$(1-\nu)\hat P\,(1-\nu)\hat N=(1-\nu)^2k$, and on $E_-$ by the first inequality in condition~(3). In the same way
$D(b)-S_1$ is at least $\nu\hat P$ on $E_+\oplus E_0$ and at least the diagonal operator with the elements $m_z-g_1>0$ on $E_-$, and
$\nu\hat N\,\nu\hat P=\nu^2k$. So the second operator is non-negative too.
\end{proof}

We call $p,\lambda,\ell,\mu,\delta,m,\bar\omega,\eta_0,\eta_z$ in Lemma~\ref{lem:first} and
$\hat P,\nu,\ell_i,p_i,g_i,\bar\omega_i$ in Lemma~\ref{lem:second} the \emph{free numbers}. If no pair is active, the conditions for active pairs are empty, and
both lemmas hold with $E_+=E_-=0$.

\begin{corollary}\label{cor:criteria}
Let $A_1,A_2,B_1,B_2$ be projectors. Let each pair of Alice be either passive, with a number $\alpha_z$, or active, with numbers
$f_z,a_z,\kappa_z,\omega_z,\operatorname{cap}(z)$, and let $\gamma,\Sigma,\Theta_0$ be given, all as above. Let $0<b_-<1$ be a number such that no
parameter of Bob is smaller than $b_-$. Suppose that for $b=0$ and for each $b\in[b_-,1)$ the conditions of Lemma~\ref{lem:first} or those of
Lemma~\ref{lem:second} hold, with free numbers that may depend on $b$. Then $\Ibell\le1/4$ for all $0\le A_3,B_3\le\one$ and every state.
\end{corollary}

\begin{proof}
The value is affine in $A_3$, so we may assume that $A_3$ is a projector and $W=W_A$ is unitary. The conditions do not contain $W$. If $W$ is regular, the
matrix weight \eqref{eq:Lambda} therefore satisfies $K_b\ge0$ for $b=0$ and for all $b\in[b_-,1)$, and by continuity also for $b=1$; it
does not depend on $b$. The numbers $b\ge0$ for which $b$ or $-b$ is an eigenvalue of $Z_B$ are the parameters of Bob and possibly
$0$ and $1$. So Lemma~\ref{lem:onesided} gives the bound. The other operators $W$ are limits of regular ones by Lemma~\ref{lem:regular}, and the value is a
continuous function of $W$.
\end{proof}

\subsection{\texorpdfstring{The numbers near $b=a_*$}{The numbers near b=a*}}\label{sec:tight}

For $z=b=a_*$ and $W$ with $R=1$ no matrix weight makes $K_b$ positive definite, because the strategy \eqref{eq:strategy} has the value $1/4$. So near this point
the free numbers have to be chosen exactly. With the functions \eqref{eq:Hpm} and
\begin{equation}\label{eq:G}
 G(t)=\tfrac14\bigl((t+a_*)^2-1\bigr)
\end{equation}
the identities \eqref{eq:J1} and \eqref{eq:J2} say that, for $k=\frac14(1-b^2)$ and for all $z$ and $b$,
\begin{equation}\label{eq:Hident}
 D(z;H_+(z),b)=H_-(b)+\tfrac12(z-b)^2,\qquad H_+(b)\,H_-(b)=k+(b-a_*)^2\,G(b) .
\end{equation}
For $b$ near $a_*$ (in the certificate for $0.861\le b\le0.871$) we take in Lemma~\ref{lem:first}
\begin{equation}\label{eq:tightnumbers}
\begin{gathered}
 p=H_-(b),\qquad\lambda=1,\qquad\ell=\delta=\eta_0=\eta_z=0,\qquad m=p+\frac1\gamma,\\
 \mu=1\ \ (b\le a_*),\qquad\mu=\frac{\sqrt k}p\ \ (b\ge a_*).
\end{gathered}
\end{equation}
For all $\frac12\le b<1$ we have $p>0$ and $\mu^2p^2\le k$, so that these numbers are admissible. For $b\ge a_*$ there is equality. For $b\le a_*$ we use
$H_+(b)=H_-(b)+(a_*-b)$, and \eqref{eq:Hident} gives
\begin{equation*}
 k-p^2=(a_*-b)\bigl(p-(a_*-b)\,G(b)\bigr)\ge0 ,
\end{equation*}
because $p\ge H_-(a_*)=\frac14$, $0\le a_*-b<\frac12$ and $G(b)\le G(a_*)=\frac12$. With \eqref{eq:tightnumbers} we have $r=p_z=p$, $\lambda_z=1$,
$\mu_z=\mu\kappa_z^{1/2}$ and
\begin{equation*}
 B_z=d_z-\mu^2\kappa_z\,\frac{\gamma\,p^2+p}k .
\end{equation*}

For $f_z=H_+(z)$, $\kappa_z=1$ and $z=b=a_*$ there is equality in the conditions~(1) and~(5) of Lemma~\ref{lem:first}. For~(1) this is no
difficulty: if $f_z=H_+(z)-\varphi_z$ with $\varphi_z\ge0$, then $P_z-p=\frac12(z-b)^2+\varphi_z\ge0$ by \eqref{eq:Hident}. For~(5) we write the difference of the
two sides as a quadratic form in the distances from $a_*$.

\begin{samepage}
Let
\begin{equation*}
 x=z-a_*,\qquad y=b-a_*,\qquad f_z=H_+(z),\qquad\kappa_z^{1/2}=1+\varsigma x ,
\end{equation*}
and as before $s_z=\sqrt{1-z^2}$, $s_b=\sqrt{1-b^2}$. Then
\begin{gather}
 q_z-\frac kp=\frac{G(b)}p\,y^2+\frac12(x-y)^2+\frac{G(z)}{f_z}\,x^2,\label{eq:tightq}\\
 \tau_z-1=x\,\tau_1,\qquad\tau_1=\frac1{2f_z}\Bigl(z+a_*+1-\frac{z+a_*}{s_z+\frac12}\Bigr),\label{eq:tighttau}\\
 \mu-1=y\,\mu_1,\qquad\mu_1=0\ \ (b\le a_*),\qquad
 \mu_1=\frac1{2p}\Bigl(b+a_*-1-\frac{b+a_*}{s_b+\frac12}\Bigr)\ \ (b\ge a_*).\label{eq:tightmu}
\end{gather}
\end{samepage}%
So $\mu_z-\tau_z=x(\varsigma-\tau_1)+y\,\mu_1(1+\varsigma x)$, and
\begin{equation}\label{eq:tightform}
 \Bigl(q_z-\frac kp\Bigr)B_z-(\mu_z-\tau_z)^2=Q_{xx}\,x^2+2Q_{xy}\,xy+Q_{yy}\,y^2
\end{equation}
with
\begin{gather*}
 Q_{xx}=\Bigl(\frac12+\frac{G(z)}{f_z}\Bigr)B_z-(\varsigma-\tau_1)^2,\qquad
 Q_{yy}=\Bigl(\frac12+\frac{G(b)}p\Bigr)B_z-\mu_1^2(1+\varsigma x)^2,\\
 Q_{xy}=-\frac12B_z-(\varsigma-\tau_1)\,\mu_1\,(1+\varsigma x) .
\end{gather*}
By \eqref{eq:tightq} the first inequality in~(5) holds for $z,b\ge1-a_*$, because there $G\ge0$. For the last one it is enough that
$Q_{xx},Q_{yy}\ge0$ and that either $xy\,Q_{xy}\ge0$ or $Q_{xy}^2\le Q_{xx}Q_{yy}$. These are no longer equalities at $x=y=0$.

\begin{proof}[Proof of \eqref{eq:tightq}--\eqref{eq:tightmu}]
By \eqref{eq:J1} $w(-z,-b)+H_-(z)+H_+(b)=\frac54-\frac12(z-b)^2$, so that
\begin{equation*}
 q_z=\frac54-\frac{s_z^2}{4f_z}-w(-z,-b)=\frac12(z-b)^2+H_+(b)+H_-(z)-\frac{s_z^2}{4H_+(z)} .
\end{equation*}
By \eqref{eq:Hident} $H_+(b)-k/p=y^2G(b)/p$ and $H_-(z)-s_z^2/(4H_+(z))=x^2G(z)/H_+(z)$, which gives \eqref{eq:tightq}.
For \eqref{eq:tighttau} note that $2H_+(z)=\frac54+a_*-z^2-z$, hence $\frac12-2H_+(z)=x\,(z+a_*+1)$, and
$s_z-\frac12=(\frac34-z^2)/(s_z+\frac12)=-x\,(z+a_*)/(s_z+\frac12)$. The sum of the two is $s_z-2f_z=2f_z(\tau_z-1)$. For
$b\ge a_*$ we have $\mu=s_b/(2p)$, and \eqref{eq:tightmu} follows in the same way from $\frac12-2H_-(b)=y\,(b+a_*-1)$.
\end{proof}

\subsection{Families, and the proof of the theorem}\label{sec:families}

A \emph{family} consists of numbers $\gamma$, $\Sigma$, $\Theta_0$ and $0\le b_0<1$, of a finite list of classes, and of free numbers. A \emph{class} is a closed interval
of $z$ in $[0,1]$ together with its kind. An \emph{active} class has a number called its cap and functions $f_z,a_z,\kappa_z,\omega_z$ on its
interval; a \emph{passive} class has a function $\alpha_z$, and we say that its cap is $0$. The family has free numbers for $b=0$ and for each $b\in[b_0,1)$,
for one of the two criteria. They are the same for all $z$, except $\eta_z$.

We say that five numbers $z_1\le\dots\le z_5$ in $(0,1)$ \emph{fit} the family if $b_0\le z_1$ and if one can assign to each $z_i$ a class whose interval contains it, in
such a way that the sum of the five caps is at most $\Sigma$. A class that is assigned to several $z_i$ counts once for each of them.

\begin{lemma}\label{lem:families}
Let a family satisfy the conditions of Lemma~\ref{lem:certeleven}(a) below, and let the numbers $z_1\le\dots\le z_5$ fit it. Let $A_1,A_2,B_1,B_2$ be projectors. If the
parameters of Alice are some of the numbers $z_1,\dots,z_5$ (not necessarily all of them; a number that occurs twice counts as two), and if no
parameter of Bob is smaller than $z_1$, then the hypotheses of Corollary~\ref{cor:criteria} hold with $b_-=z_1$.
\end{lemma}

\begin{proof}
Each pair of Alice is active or passive according to the class assigned to its $z_i$, takes from this class the values of the functions at $z_i$ and, if it is active, the cap as
$\operatorname{cap}(z)$. Then \eqref{eq:caps} holds, the numbers $x_z$ of Lemma~\ref{lem:certeleven} are those of \eqref{eq:xTheta}, and $[z_1,1)$ is contained in $[b_0,1)$.
\end{proof}

The part of the proof that is done by computer is the following lemma.

\begin{lemma}\label{lem:certeleven}
The file \file{five\_pairs.json} describes $32$ families with the following two properties.
\begin{itemize}
\item[(a)] In each family $\gamma>0$ and $\Sigma>\Theta_0>0$. For all $z$ in an active class we have $\operatorname{cap}>0$, ${\operatorname{cap}}+\Theta_0\le\Sigma$, $f_z>0$, $d_z>0$,
$0\le\kappa_z\le\omega_z\le1$, $\omega_z>0$ and $0\le a_z\le\omega_z\operatorname{cap}$, where $\operatorname{cap}$ is the cap of the class; for all $z$ in a passive class $\alpha_z>0$. For $b=0$ and for every $b\in[b_0,1)$ the
conditions of Lemma~\ref{lem:second} or those of Lemma~\ref{lem:first} hold, for all $z$ in the active classes, with $x_z=a_z+\omega_z(\Sigma-\operatorname{cap})$, and on $E_0$ for all $z$ in the
passive classes and for the singletons.
\item[(b)] Every five numbers in $(0,1)$ fit one of the families.
\end{itemize}
\end{lemma}

\begin{proof}[Proof of Theorem~\ref{thm:fivepairs}]
Since the parties can be exchanged as described after Lemma~\ref{lem:onesided}, it is enough to prove~(a) and~(b) as they are stated. In~(a) the value is affine in $B_1$ and in $B_2$,
so we may assume, as in Section~\ref{sec:reductions}, that these are projectors too.

(b) If Alice has no pairs, (a) applies. Otherwise take her parameters and, if they are fewer than five, add copies of the smallest one. In this way we obtain numbers
$z_1\le\dots\le z_5$ such that $z_1$ is her smallest parameter. By hypothesis no parameter of Bob is smaller than $z_1$.

(a) Choose a number $z_1\in(0,1)$ that is not larger than any parameter of Alice and of Bob, and add copies of it to the parameters of Alice, at least one, until there are five
numbers $z_1\le\dots\le z_5$.

In both cases the five numbers fit a family by Lemma~\ref{lem:certeleven}(b), and Lemma~\ref{lem:families} and Corollary~\ref{cor:criteria} give $\Ibell\le1/4$.
\end{proof}

\subsection{\texorpdfstring{Proof of Lemma~\ref{lem:certeleven}}{Proof of Lemma 31}: the third certificate}\label{sec:certeleven}

\emph{The file.} The file \file{five\_pairs.json} is the list of the $32$ families of Table~\ref{tab:families}. Its numbers are integers in
units of $10^{-8}$. A function of $z$ or of $b$ is given by its values at finitely many nodes, and it is affine between two neighbouring nodes.
We call the interval between two neighbouring nodes, and also the product of such an interval of $z$ and one of $b$, a \emph{cell} (in this subsection the word has only this meaning).
The node \texttt{"a*"} is the number $a_*$.

The entries \texttt{beta}, \texttt{sigma}, \texttt{theta} and \texttt{from} of a family are $\gamma$, $\Sigma$, $\Theta_0$ and $b_0$. An
active class has its cap and, at its nodes, the numbers \texttt{phi}, \texttt{a}, \texttt{root} and \texttt{o}; they are $\varphi_z$, $a_z$,
$\kappa_z^{1/2}$ and $\omega_z$, with $f_z=H_+(z)-\varphi_z$. A passive class has the numbers \texttt{w}, which are the $\alpha_z$. If $a_*$
lies inside a class, this class is active and $a_*$ is one of its nodes, with $\kappa_z^{1/2}=1$ there and with $\varphi_z=0$ there and at the two
nodes next to it. The free numbers are functions of $b$ on four intervals, with ends $b_0\le b_1<b_2<a_*<b_3<1$.
\begin{itemize}
\item For $b=0$ (entry \texttt{zero}) and for $b_0\le b\le b_1$ (entry \texttt{low}) they are the numbers
$\hat P,\nu,\ell_1,\ell_2,p_1,p_2,g_1,g_2,\bar\omega_1,\bar\omega_2$ of Lemma~\ref{lem:second}, called \texttt{Ph}, \texttt{nu}, \texttt{l1},
\texttt{l2}, \texttt{p1}, \texttt{p2}, \texttt{g1}, \texttt{g2}, \texttt{o1}, \texttt{o2}. If $b_0=0$, there is no entry \texttt{zero}, and the numbers
for $b=0$ are those at the first node. If $b_1=b_0$, there is no entry \texttt{low}.
\item For $b_1\le b\le b_2$ (entry \texttt{mid}) they are the numbers $p,\lambda,\ell,\mu,\delta,m,\bar\omega$ of Lemma~\ref{lem:first}, called
\texttt{p}, \texttt{lambda}, \texttt{l}, \texttt{mu}, \texttt{delta}, \texttt{m}, \texttt{ot}. Here $\delta>0$, and $\eta_0$ and $\eta_z$ are the
largest numbers allowed by \eqref{eq:etas}.
\item For $b_2\le b\le b_3$ they are the numbers \eqref{eq:tightnumbers}, and the file contains nothing; here the cells of $b$ are
$[b_2,a_*]$ and $[a_*,b_3]$.
\item For $b_3\le b\le1$ (entry \texttt{high}) the file has the numbers $p,\lambda,\mu$ of Lemma~\ref{lem:first}; the other ones are
$\ell=\delta=\eta_0=\eta_z=0$ and $m=p+\lambda/\gamma$. On the last cell $\mu=0$; at $b=1$ this is necessary, because $k=0$ there.
\end{itemize}
In all families $b_2=0.861$, $b_3=0.871$ and $b_1=\max\{b_0,\frac12\}$, with one exception: $b_1=0.6$ in the family \file{f5}.

\begin{table}[t]
\centering
\small
\setlength{\tabcolsep}{5.5pt}
\begin{tabular}{lllrrr}
\hline
\rule{0pt}{2.5ex}name & classes below $0.74$ & classes above $0.74$ & $\gamma$ & $\Sigma$ & $\Theta_0$\\
\hline
\file{f1} & $[0,0.22]^{\mathrm p}$, $[0.22,0.74]_{6}$ & $[0.74,1]_{9}$ & $16.33$ & $41.26$ & $27.51$\\
\file{f2} & $[0,0.22]^{\mathrm p}$ & $[0.74,1]_{12}$ & $16.43$ & $57.24$ & $42.93$\\
\file{f3} & $[0.22,0.74]_{7}$ & $[0.74,1]_{9}$ & $16.37$ & $42.03$ & $28.02$\\
\file{f4} & $[0.22,0.28]^{\mathrm p}$ & $[0.74,1]_{12}$ & $16.41$ & $56.05$ & $42.04$\\
\file{f5} & $[0.28,0.335]^{\mathrm p}$, $[0.335,0.5]_{2}$ & $[0.861,1]_{8}$ & $24.26$ & $58.56$ & $43.87$\\
\file{f6} & $[0.28,0.335]$ & $[0.74,1]_{12}$ & $16.39$ & $51.20$ & $37.32$\\
\file{f7} & $[0.335,0.5]_{2}$ & $[0.845,1]_{10}$ & $19.04$ & $56.76$ & $41.97$\\
\file{f8} & $[0.335,0.37]$ & $[0.74,1]_{12}$ & $16.33$ & $45.59$ & $31.72$\\
\file{f9} & $[0.335,0.42]$ & $[0.8,0.845]$, $[0.861,1]_{8}$ & $16.41$ & $49.66$ & $35.77$\\
\file{f10} & $[0.335,0.42]$ & $[0.74,0.8]$, $[0.861,1]_{8}$ & $16.41$ & $47.81$ & $33.82$\\
\file{f11} & $[0.37,0.42]$ & $[0.74,1]_{12}$ & $16.40$ & $45.86$ & $31.91$\\
\file{f12} & $[0.42,0.5]$ & $[0.74,1]_{12}$ & $16.41$ & $56.87$ & $42.65$\\
\file{f13} & $[0.5,0.55]$ & $[0.74,1]_{12}$ & $16.92$ & $58.22$ & $43.65$\\
\file{f14} & $[0.55,0.6]$ & $[0.74,1]_{12}$ & $16.37$ & $59.65$ & $45.64$\\
\file{f15} & $[0.6,0.62]$ & $[0.74,1]_{12}$ & $16.32$ & $57.70$ & $43.81$\\
\file{f16} & $[0.6,0.62]$ & $[0.871,0.95]_{6}$ & $16.36$ & $60.95$ & $46.70$\\
\file{f17} & $[0.6,0.62]$ & $[0.861,0.871]$, $[0.89,0.93]_{3}$ & $16.38$ & $57.49$ & $43.44$\\
\file{f18} & $[0.62,0.64]$ & $[0.74,1]_{14}$ & $16.34$ & $57.53$ & $43.59$\\
\file{f19} & $[0.62,0.64]$ & $[0.871,0.95]_{6}$ & $16.35$ & $60.63$ & $46.55$\\
\file{f20} & $[0.62,0.64]$ & $[0.861,0.871]$, $[0.88,0.93]_{4}$ & $16.30$ & $58.00$ & $43.93$\\
\file{f21} & $[0.62,0.64]$ & $[0.8635,0.8685]$, $[0.89,0.93]_{3}$ & $16.35$ & $58.00$ & $44.00$\\
\file{f22} & $[0.62,0.64]$ & $[0.8685,0.871]$, $[0.89,0.93]_{3}$ & $16.39$ & $58.78$ & $44.63$\\
\file{f23} & $[0.62,0.64]$ & $[0.89,0.93]_{3}$ & $16.63$ & $70.19$ & $53.29$\\
\file{f24} & $[0.62,0.64]$ & $[0.861,0.871]$, $[0.88,0.89]$, $[0.9,0.915]$ & $16.38$ & $57.59$ & $43.63$\\
\file{f25} & $[0.64,0.68]$ & $[0.74,1]_{14}$ & $16.32$ & $57.99$ & $44.06$\\
\file{f26} & $[0.64,0.68]$ & $[0.871,0.95]_{6}$ & $16.35$ & $61.77$ & $47.51$\\
\file{f27} & $[0.64,0.68]$ & $[0.8635,0.871]_{2}$, $[0.88,0.93]_{4}$ & $16.33$ & $58.22$ & $44.16$\\
\file{f28} & $[0.64,0.68]$ & $[0.8685,0.88]_{2}$, $[0.89,0.93]_{3}$ & $16.39$ & $60.23$ & $46.12$\\
\file{f29} & $[0.64,0.68]$ & $[0.8635,0.8685]$, $[0.89,0.93]_{3}$ & $16.35$ & $58.12$ & $44.08$\\
\file{f30} & $[0.68,0.74]_{2}$ & $[0.74,1]_{12}$ & $18.20$ & $57.85$ & $43.33$\\
\file{f31} & $[0.71,0.74]$ & $[0.74,1]_{12}$ & $26.00$ & $71.95$ & $50.71$\\
\file{f32} & -- & $[0.74,1]_{12}$ & $26.00$ & $149.99$ & $108.23$\\
\hline
\end{tabular}
\caption{The families of the certificate of Lemma~\ref{lem:certeleven}. The letter p marks a passive class; the other classes are active. An index~$n$
at an interval means that it is divided into $n$ classes. The number $b_0$ is the lower end of the first interval. The numbers $\gamma$,
$\Sigma$, $\Theta_0$ are rounded.}
\label{tab:families}
\end{table}

\emph{How five numbers fit.} In the family \file{f2}, for example, the caps above $0.74$ are at most $\Sigma/4$, so any four numbers in
$[0.74,1)$ and one in $(0,0.22]$ fit it. In \file{f32} the caps are at most $\Sigma/5$, and any five numbers in $[0.74,1)$ fit it. The $15$ families
\file{f15} to \file{f29} are for one number in $[0.6,0.68]$, which is where the smallest parameter, $0.633$, of the strategy in dimension twelve lies, and
four numbers in $[0.74,1)$. If the smallest number is in $[0.6,0.68]$ and also a second one is below $0.74$, then \file{f3} fits.

\emph{The first verifier.} The program \file{verify\_five\_pairs.py} computes with intervals whose ends are integers in units of $2^{-60}$, rounded
outwards. It halves each cell until each condition has a non-negative lower bound on every box, and a positive one if the inequality is strict; the bounds come from the value at the
centre of the box and from bounds for the two partial derivatives. The conditions that contain only numbers of the file, such as $a_z\le\omega_z\operatorname{cap}$ and
$\kappa_z\le\omega_z$, are checked at the nodes; this is enough, because the functions are affine on a cell and $\kappa_z$ is the square of an affine function. For
$b_2\le b\le b_3$ condition~(1) of Lemma~\ref{lem:first} follows from \eqref{eq:Hident} on the cells with $\varphi_z\ge0$. On the cells that contain $(a_*,a_*)$
the program uses \eqref{eq:tightq} and, close to this point, the condition given after \eqref{eq:tightform}. Everywhere else it checks the last inequality in~(5) without
square roots. With
\begin{equation}\label{eq:noroots}
 E_z=\Bigl(q_z-\frac k{p_z}\Bigr)B_z-\mu_z^2-\tau_z^2
\end{equation}
this inequality says that $E_z+2\mu_z\tau_z\ge0$, and it holds if $E_z\ge0$ or $E_z^2\le4\mu_z^2\tau_z^2$.

For part~(b) the ends of all the classes divide $[0,1]$ into $29$ closed intervals. The program goes through the $237\,336$ multisets of five of
them. For each multiset it finds a family for which $b_0$ is not larger than the lower end of the lowest interval, each interval is
contained in a class, and the sum of the smallest caps of such classes is at most $\Sigma$.

\emph{Result.} All conditions are satisfied. The program examines $372\,164$ boxes, in about one minute with one process. The SHA-256 digest of the
certificate file ($169\,823$ bytes) is
\begin{center}
\texttt{0f19fdeecb1de687e0ae87cff54ccae433dedcafea929f40a38781984d71cb9c}.
\end{center}

\emph{The second verifier.} The program \file{verify\_five\_pairs\_second.py} was written from a text of this proof and from the description of the file, without
the first program. It multiplies each condition by its denominators, which are positive. On a cell the condition then says that a polynomial in $z$ and~$b$ with
exact coefficients in $\mathbb Q(\sqrt3)$ is non-negative, or positive if the inequality is strict, and the program proves this with lower bounds for the Bernstein coefficients, halving the cell where
necessary. Square roots remain only in the last inequality in~(5), namely $s_z$ and, for $a_*\le b\le b_3$, also $s_b$. They are replaced by lower bounds, by their chords
or, next to $(a_*,a_*)$, by Taylor polynomials; there the square of the distance from this point is divided out. The formulas
\eqref{eq:tightq}--\eqref{eq:noroots} are not used. The proofs are in the file \file{verify\_five\_pairs\_second.md}. The program proves
$275\,835$ conditions on cells, in about two minutes with one process.

Both programs use only the Python standard library. They also check the form of the file, and two groups of conditions that the lemmas do not
need: condition~(1) of Lemma~\ref{lem:first} also for $\delta>0$, and $\tilde P_z\ge p_1+\nu\hat P$ and $\tilde N_z\ge p_2+(1-\nu)\hat N$ in Lemma~\ref{lem:second}.

\emph{Origin of the certificate, and other checks.} The numbers were found by local optimisation in floating point, with the program
\file{gen\_five\_pairs.py}; the verifiers import nothing from it. As a check that plays no role in the proof, the program
\file{check\_weights.py} builds the matrix weight from the file in floating point and looks for an operator $W$ and a number $b$ for which $K_b$ has a negative
eigenvalue. In $1000$ local minimisations, for random parameters that fit a family, it finds none; the smallest eigenvalue that it reaches is
$2.9\times10^{-8}$. For the five parameters of Alice in the strategy in dimension twelve and for $b$ smaller than all of them, where nothing is claimed, the same
search finds $-4.4\times10^{-3}$. For $1000$ random strategies the program also compares the operator $F$ of \eqref{eq:F} with the definition \eqref{eq:I}.

\section{Discussion}\label{sec:discussion}

\emph{Two angles.} As soon as one party has two pairs with different parameters, which
requires local dimension four, Lemma~\ref{lem:D} has no analogue, even if the other party
has dimension three. Take for Alice two pairs with $a_1=0.65157$ and $a_2=0.87338$, and for
Bob one pair with $b=0.8683$ and one singleton with label $0$; these label sets fit
$\mathbb{C}^4\otimes\mathbb{C}^3$. For the probability matrix with the four non-zero entries
\begin{equation*}
 p(a_2,b)=0.44588,\quad p(-a_2,-b)=0.40016,\quad p(-a_1,-b)=0.08565,\quad p(a_1,0)=0.06832
\end{equation*}
(divided by their sum $1.00001$) the functional $\Phi$ of \eqref{eq:Phi} is larger than
$1.25047$; the program \file{two\_angle\_witness.py} evaluates a lower bound of $\Phi$ in
exact rational arithmetic. The chain \eqref{eq:dual} uses only the inequality between the arithmetic and the geometric
mean, so it holds for every probability matrix; hence for these labels every choice of the
multipliers leaves a cell above $5/4$. Nothing follows about the Bell value: by
Corollary~\ref{cor:schmidt} every strategy on $\mathbb{C}^4\otimes\mathbb{C}^3$ has value at
most $1/4$. What fails is the estimate, because \eqref{eq:Phi} keeps only the squared norms $R_i$
and $C_j$ of the vectors $\varphi_i$ and $\chi_j$. A floating-point maximisation of $\Phi$
over $p$ and the parameters (program \file{relax\_primal.py}) gave $1.25048$ with two pairs
per party, the generic case of $\mathbb{C}^4\otimes\mathbb{C}^4$ (the maximiser is the example
above, with a second pair of Bob at $b=0$), and $1.25085$ when Alice
has in addition a singleton with label $0$; for comparison, $1+I^*\approx1.25088$. The proof
of Theorem~\ref{thm:fivepairs} therefore keeps more than these norms, namely the
operator $W_A$ or $W_B$ of one party. By Proposition~\ref{prop:diagonal} this alone is not enough for the
labels of the example, and the matrix weights of Section~\ref{sec:weight} have elements between the pairs. Another route
would be an exact version of the dimension-constrained relaxations of Refs.~\cite{NdlTV,NV15}.

The example is consistent with Theorem~\ref{thm:gap}: Bob has a label $0$, which excludes
part~(a) and part~(c) with Bob as the restricted party, and $a_1<\cos\vartheta_0$, which
excludes part~(b) and part~(c) with Alice as the restricted party. It is consistent with
Theorem~\ref{thm:labels} too, because $a_2$ and $b$ lie in $(0.849,0.909)$ and Bob has the label $0$.

In floating point, the region where the estimate fails is small. For two pairs
per party we computed the smallest value of the maximum in \eqref{eq:dual} over the
multipliers, on the grid of parameters with step $1/16$ to which $\cos\vartheta_1$ and
$a_*$ are added (program \file{cs\_region\_d4.py}). It is at most $5/4$, up to rounding,
on $99.8\%$ of the $36\,100$ grid points, and at most $5/4+4.7\times10^{-4}$ on the others.
At all the other points one party has a parameter of at most $0.19$, the other party has a
parameter between $0.56$ and $0.69$, and the two remaining parameters are close to $a_*$.
These are the labels at the end of an open chain, as in the example above.

\emph{Open questions.} The first one is the value of $\beta_k$ for $k\ge12$. For $k=12$ we know the lower bound of
Ref.~\cite{MghirbiBounds}, which is larger than $1/4+6.4\times10^{-5}$, and the upper bound $I^*\approx1/4+8.8\times10^{-4}$. In floating point
the best strategy that we have found in dimension twelve is an open chain with the value $1/4+6.44\times10^{-5}$, which to these digits is
also the value of the strategy of that reference, and we do not know whether it is optimal. The second question concerns the strategies with
value $1/4$. They are known in dimension at most three (Theorem~\ref{thm:optimal}), for a single Jordan angle per party
(Proposition~\ref{prop:equality}) and, by \eqref{eq:corpart} and Ref.~\cite{Kaniewski}, if $\mean{Z_A}\le\mean{Z_B}$. The proof of
Section~\ref{sec:fivepairs} does not follow the cases of equality, so for the other strategies in the dimensions four to eleven the
question is open. The third one is a proof of the main theorem without a computer. For two other Bell
inequalities with binary outcomes the dependence of the maximal value on the Schmidt rank
was studied recently in Ref.~\cite{YangQian}.

\emph{A numerical check.} We also ran a see-saw iteration on
$\mathbb{C}^d\otimes\mathbb{C}^d$ for $d=4,\dots,11$ (program \file{seesaw\_dim.py},
floating point, complex states). One round replaces the three projectors of Alice by the
best ones for the current state and projectors of Bob, then those of Bob, then the state by
the top eigenvector of the Bell operator; no step decreases the value. None of the $394\,800$ runs from random
projectors and states, and none of the $19\,920$ runs that started near open and closed chains or near direct sums of two-qubit
strategies, ended above $1/4+10^{-9}$. With $d=12$ and starts near chains the same program
returns $1/4+6.44\times10^{-5}$.

\emph{Status of the proof.} Lemma~\ref{lem:basis}, Proposition~\ref{prop:bound} and
Lemma~\ref{lem:V} are proved by hand above. Lemma~\ref{lem:D} relies on Lemma~\ref{lem:V}
and on the first certificate, which anyone can check with its verifier or with a program of their
own, since the claim for each square is elementary. Proposition~\ref{prop:equality} and
Theorem~\ref{thm:optimal} are proved by hand; besides Lemma~\ref{lem:D} they use that the
bounds of the first certificate are strict. Theorem~\ref{thm:chains}(a) rests on
Lemma~\ref{lem:chains}, that is, on the second certificate, whose claims are inequalities
between quadratic polynomials with integer coefficients; Theorem~\ref{thm:chains}(b) rests
on the exact evaluation of one strategy with rational data. Theorem~\ref{thm:gap} and
Corollary~\ref{cor:gap} are proved by hand in Section~\ref{sec:gap} from
Proposition~\ref{prop:bound}; they use no certificate, and the program
\file{verify\_gap\_theorem.py} only rechecks the identities and the signs that occur in
the proof. Theorem~\ref{thm:labels} is proved by hand from Proposition~\ref{prop:bound} and from finitely many
inequalities between numbers of $\mathbb{Q}(\sqrt3)$ and between quadratic polynomials with coefficients
in this field. They are checked by the program \file{verify\_labels.py}, which uses the numbers of the file
\file{label\_weights.json}. A second program does not use these inequalities; it checks directly that the numbers
of the two parties satisfy the conditions stated in Section~\ref{sec:labels}. Both programs evaluate the chains
of Proposition~\ref{prop:sharp}. Theorems~\ref{thm:fivepairs} and~\ref{thm:dimeleven}
rest on hand proofs, those of Lemma~\ref{lem:basis}, of Lemma~\ref{lem:onesided}, of
Lemmas~\ref{lem:weight}--\ref{lem:families} and of the two corollaries among them, and those of Section~\ref{sec:tight} for $b$ close
to $a_*$, and on Lemma~\ref{lem:certeleven}, that is, on the third certificate. Its claims are inequalities between explicit functions of two
real variables, and the statement that every five numbers in $(0,1)$ fit one of its families. The two theorems use neither
Proposition~\ref{prop:bound} nor Lemma~\ref{lem:D} nor the first two certificates; the inequality $\beta_k>1/4$ for $k\ge12$ in
Theorem~\ref{thm:dimeleven}(a) is Theorem~\ref{thm:chains}(b). Proposition~\ref{prop:diagonal}, which no theorem uses, rests on the exact
lower bound for $\Phi$ that the program \file{two\_angle\_witness.py} gives. All statements that are
marked as floating point are numerical evidence, and no proof uses them. The argument has not been formalised
in a proof assistant; the Lean development of Ref.~\cite{Pauwels} suggests that this is
within reach.

\paragraph{Acknowledgments and use of AI.}
The author wrote the research brief and directed the research. Anthropic Claude was the tool for exploring the problem, developing
the proofs and the programs, searching the literature, comparing the citations with their sources and drafting the text. The tool is not
an author. The author checked by hand all the arguments of the paper, ran the verifiers of the three certificates, of the strategies, of
the algebra of Theorem~\ref{thm:gap} and of the numbers of Theorem~\ref{thm:labels}, and takes responsibility for the research, text,
proofs and code.

\end{document}